# Predictive Design of Chirality through Fluid-Flow-Induced Fiber Twisting

*River B. Carson*[*,1], *W. Cade Reinberger*[*,2], *Hantao Li*[1], *James Fang*[1], *Reilly P. Lynch*[1], *Thomas J. Ugras*[‡,3], *Kam C. Ng*[4], *Steven J. Weinstein*[†,2,4], *Richard D. Robinson*[†,1]

[1]Department of Materials Science and Engineering, Cornell University, Ithaca, NY 14853, United States

[2]School of Mathematics and Statistics, Rochester Institute of Technology, Rochester, New York 14623, USA

[3]School of Applied and Engineering Physics, Cornell University, Ithaca, NY 14853, United States

[4]Department of Chemical Engineering, Rochester Institute of Technology, Rochester, New York 14623, USA

‡Present address: National Laboratory of the Rockies, Golden, CO, 80401 USA

“*”: equal contribution, “†”: corresponding authors

**Abstract:**

Chiral materials with strong chiroptical and electronic responses are of considerable interest for applications in sensing, spintronics, photonics, quantum technologies, and asymmetric catalysis. Meniscus-guided deposition, a scalable coating process, produces chiral fiber assemblies across biological, polymer, and nanocrystal systems and has yielded exceptionally strong chiroptical responses in nanocrystal films, but no unifying theory explains how the chirality emerges, which limits rational design. Here, we develop a predictive model for controlling chirality formation during the meniscus-guided deposition of fibrous magic-size clusters. We establish a quantitative relationship linking the geometric chirality of the deposited film to fiber orientation, fluid vorticity, and deposition rate. The model is first validated against a previously established deposition process and is then used to design a modified blade-coating geometry that produces uniform homochiral domains as large as 70 $mm^2$, a record for bottom-up approaches, with g-factors up to 0.15. Because the underlying physical principles are general, we expect the framework to extend to a broad class of energetically degenerate chromophore systems composed of fiber-like building blocks or assemblies, providing a pathway toward the predictive and scalable manufacturing of highly chiral materials.

## Introduction:

Chiral materials have attracted substantial interest for applications in sensing, spintronics, photonics, quantum technologies, and asymmetric catalysis, all of which rely on the generation, detection, or manipulation of chiral optical and electronic states.[1–4] Despite their promise, the development of chiral technologies remains hindered by the lack of general strategies for predictably imparting chirality while simultaneously achieving strong chiroptical and spin-selective functionality. Chiroptical and chiral electronic properties originate from chiral organization across multiple length scales. Recent work has demonstrated that the long-range assembly of achiral chromophores into chiral suprastructures can produce chiral responses that significantly exceed those obtained from intrinsically chiral chromophores or from interactions with chiral molecules.[4–10] As a result, bottom-up assembly approaches that organize nanoscale building blocks into mesoscale chiral architectures, although historically challenging, have emerged as an attractive route for producing highly chiral materials.[5,9–13]

Meniscus-guided deposition has proven particularly effective for organizing building blocks into ordered structures.[14–20] Evaporation-driven flow and contact-line motion can align polymers, biological fibrils, nanocrystals, and other elongated objects into highly ordered patterns over large areas. While meniscus-guided deposition is widely used, it has had little study for the direct generation of chirality.[11,21–24]

Our previous work demonstrated that fibrous magic-size cluster (MSC) chromophores can self-assemble into exceptionally large homochiral domains through meniscus-guided deposition.[11,25] These structures display strong circular dichroism (CD) despite displaying no chirality in solution, indicating that chirality arises from the deposition process itself rather than the intrinsic properties of the chromophores. Drying these solutions between parallel plates produces films with g-factors (g-factor = CD/Absorption, the chiroptic figure of merit) as high as 1.3 (65% of the theoretical maximum of 2) and domains as large as 6 $mm^2$. Although large homochiral domains could be generated reproducibly, they were non-uniform and the underlying mechanism of chirality formation remained unresolved.[11] A mechanistic understanding would allow for the design of scalable methods, uniform domains or patterning, and identification of other suitable systems. Notably, multiple systems across biology, polymers, and nanocrystal literature display similar behaviors without a unifying theory.[21–23,26,27]

In this work, we establish a predictive method that describes chirality formation in meniscus-guided deposition of solvated fibers. The method proceeds in three steps: (1) simulation of the fluid flow field within the deposition geometry, (2) prediction of fiber orientation through Jeffery's equation, and (3) calculation of geometric chirality using a newly derived formula that describes how a fiber is twisted based on its orientation, fluid vorticity, and deposition rate. Using this approach, we explain previously unexplained spatial variations in chirality and identify the processing parameters necessary to generate and tune chirality. Guided by this method, we develop a modified blade-coating strategy that produces uniform homochiral domains as large as 70 $mm^2$, exceeding previous bottom-up approaches[11,21], with peak g-factors up to 0.15, establishing general design principles for scalable manufacturing of chiral materials.

# 2 Results

## 2.1 A Framework for Meniscus Guided Deposition of Films with Circular and Linear Dichroism

Through meniscus-guided processing in confined evaporative geometries, inorganic semiconductor nanocluster (chromophore) fibers can be assembled into hierarchically organized thin films that possess large linear anisotropies and large homochiral domains, as we have previously shown.[11,28] To generate these assemblies, a droplet of nanocluster fibers in solution is placed between two glass slides separated by spacers. In addition to controlling the gap distance, the spacers can also be arranged to restrict evaporation geometry or tilt the top plate relative to the bottom plate. This tilted geometry is defined here as ‘canting’ and is the primary director for the motion of the contact line during drying (**Fig. 1A,B**). By augmenting canting with evaporation barriers, our assembly technique enables control of the meniscus shape, drying speed, and drying direction. As solvent evaporates, fluid flows are generated in the bulk of the solution, pushing fibers towards the meniscus (in a frame of reference moving with the interface), leading to the deposition of organized fiber bundles (here on referred to as “bands”) along the glass slide, approximately aligned with the contact line. These bands first deposit at the center of the contact line (**Fig. 1B**, middle of dashed box in top view in), then grow outwards to the edges.[11] Fluid flows local to the meniscus generate vorticity in the fluid, twisting the free ends of a given band prior to deposition[11] (**Fig. 1C**). The initial location of deposition divides the band into two regions that experience mirror-symmetric twisting forces, producing chiral structures of opposite handedness separated by a central achiral node (**Fig. 1D**). This processing method has generated homochiral domains of record size (as large as 6 $mm^2$) and g-factors (CD/absorbance, the figure of merit for chiroptic interaction) up to 65% of the theoretical maximum.[11] In-situ cross polarized microscopy of the interface identifies a misalignment between the bands and the contact line, from here on referred to as the ‘skew angle’ ($\alpha$), which allows a portion of a deposited band to extend into the solution where it is still pliable and is twisted by the fluid flows (**Fig. 1E**, top left)[11].

We hypothesize that the skew angle is proportional to the geometric chirality in the dried films. A relationship between the skew angle and the chirality can be developed by examining how a fiber bundle is twisted during its deposition. Consider a segment of the forming band, length $dl$, extending into the meniscus (**Fig. 1E**, bottom right), and twisted some azimuthal angle $d\phi$ by the rotational motion in the fluid prior to deposition. The local pitch (geometric chirality) of the band is given by $d\phi/dl$, which depends on the length of the formed band segment ($dl$), its residence time ($dt$) in the fluid, and the rate at which the band is twisted ($d\phi/dt$) *as*

$$\frac{d\phi}{dl} = \frac{d\phi}{dt} \cdot \frac{dt}{dl} \, . \tag{1}$$

Assuming advection of the band with the flow, $d\phi/dt$ is equal to the projection of the fluid angular velocity, $\omega$ on the band parallel $\hat{e}_{||}$ (**Fig. 1E**, bottom left)[29]; i.e., the band twists freely with the rotation of the fluid. As the fluid flow is in a direction normal to the contact line, the fluid’s angular rotation axis (its vorticity; **SI 3**) is parallel to the contact line, and the twisting rate of the band is given:

$$\frac{\mathrm{d}\phi}{\mathrm{d}t} = \vec{\omega} \cdot \hat{e}_{\parallel} = \omega \cos \alpha \,, \tag{2}$$

where $\omega$ is the magnitude of $\vec{\omega}$ and $\alpha$ is the angle between the band and the contact line (i.e., the skew angle) (**Fig. 1E**, bottom right).

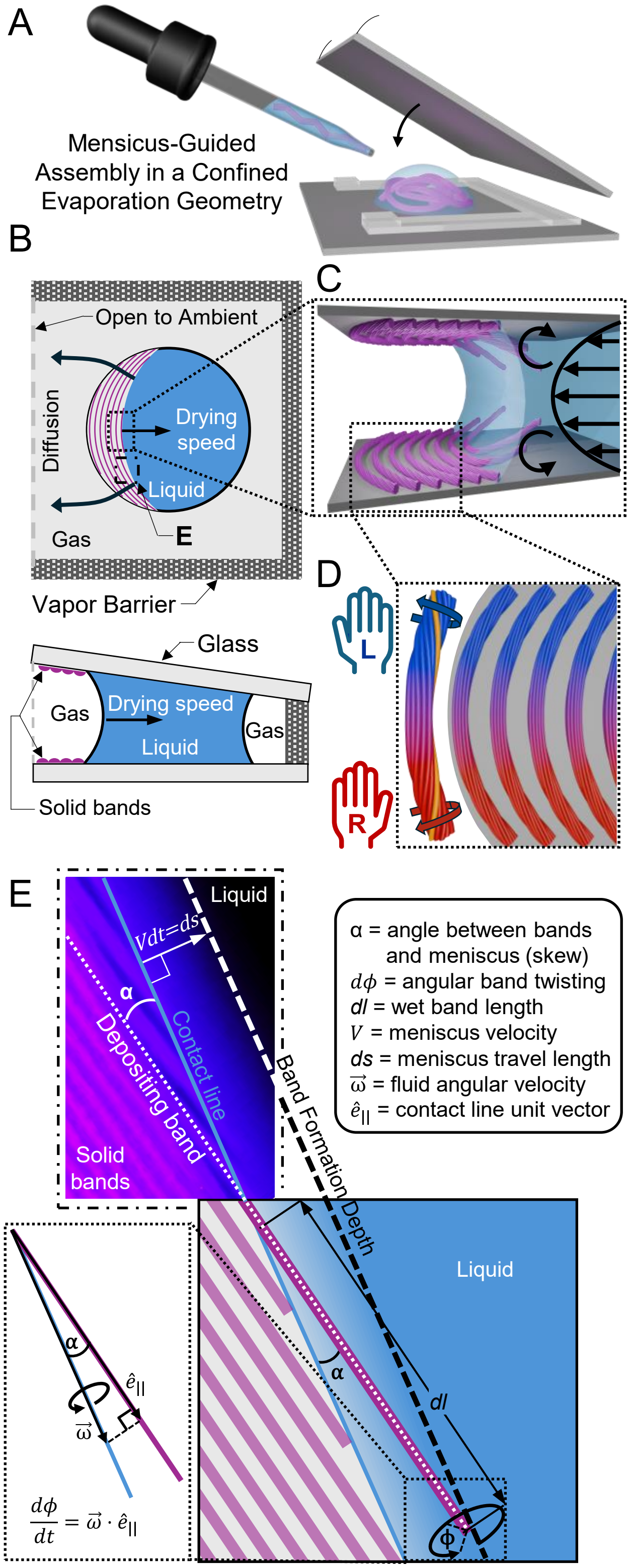

**Figure 1: Description and Modeling of Band Deposition process.** (**A**) Schematic of film production, displaying a droplet of solution being placed between two glass slides with spacers to control the gap and evaporation. (**B**) Top view and cross-sectional schematic of typical drying behavior of a droplet. (**C**) 3D perspective schematic of band (fiber bundle) deposition near the center of the drying front, displaying bands depositing. The bands deposit on the substrate at their midpoint first, followed by adjacent regions. The ends that remain in solution are twisted prior to deposition by vorticity of the fluid flow, leading to opposite handedness on either side of the initial deposition point. Opposite fluid vorticity also leads to deposition on the top slide that has opposite handedness to that of the bottom. (**D**) Schematic of a segment of deposited film displaying continuous bands arched from one side to the other with a chiral gradient between the two ends, where the maximum chirality of each handedness is reached, and a neutral region in the center. (**E**) Micrograph and schematics describing the formation of chirality in bands during deposition with relevant variables used in predicting the resultant chirality. (top left) In-situ cross polarized micrograph with quarter waveplate displaying the deposition of bands at an angle relative to the meniscus. (bottom right) Schematic representation of the cross polarized micrograph in E (top left) displaying additional variables used in predicting the chirality of the bands. (top right) Legend of variables. (bottom left) schematic describing the projection of the fluid angular velocity onto the end of a band generating a twisting rate.

To describe the deposition rate ($dl/dt$), we relate the length of the band segment to the local speed of the contact line ($V$) (**Fig. 1E**, left),

$$V = \frac{ds}{dt} \,, \tag{3}$$

where $ds$ is the distance the contact line moves in a differential time step $dt$. As the band is oriented at a skew angle $\alpha$ relative to the contact line (**Fig. 1E**, right), $ds$ may be expressed as

$$ds = dl \cdot \sin \alpha \,. \tag{4}$$

Consequently, the rate at which the band forms may be expressed as

$$\frac{dl}{dt} = \frac{dl}{ds}\frac{ds}{dt} = \frac{V}{\sin(\alpha)} \tag{5}$$

Substituting equations (2) and (5) into (1), we obtain

$$\frac{d\phi}{dl} = \frac{d\phi}{dt} \cdot \frac{dt}{dl} = \omega \cos \alpha \frac{\sin(\alpha)}{V} = \frac{\omega}{2V} \sin(2\alpha) \tag{6}$$

Equation (6) provides a correlation between the pitch of the band, $\frac{d\phi}{dl}$, the skew angle, $\alpha$, the magnitude of fluid angular velocity, $\omega$, and the local speed of the contact line, $V$.

The fluid angular velocity in equation (6) is related to cross-sectional fluid flows, normal to the wetting line (**Fig. 1C**). An examination of this region (**SI 3**) shows that the strength of the vorticity in the fluid is proportional to the local evaporative flux and thus the contact line speed, i.e., $\omega \propto V$. Then, using the small angle approximation, as $\alpha$ is typically $<4°$, we approximate (6) as

$$\frac{d\phi}{dl} \propto \frac{1}{2} \sin(2\alpha) \approx \alpha \tag{7}$$

Equation (7) shows that the pitch is directly proportional to the skew angle, directly relating chirality to an observable deposition parameter. To make use of this relationship, the origin of the skew angle must be understood. In particular, one needs to determine how the local orientation of the drying front evolves as the drop evaporates, and how bands move and reorient relative to the curved contact line during deposition. To describe the contact line movement during drying, we model the fluid flow across the droplet (section **2.2**). We then examine band alignment within this flow using a two-dimensional form of Jeffery’s equation, treating the band as an ellipsoid of effectively infinite aspect ratio advected in a viscous flow (section **2.3**).

## 2.2 Modeling Meniscus Movement

A comprehensive model of the evaporation-driven motion of the contact line and associated fluid flow in the liquid was developed (**Fig. 2A**); this model incorporates interfacial boundary conditions, contact line physics, and interfacial transport (**SI 1**). The contact line motion predicted from this model, in turn, is a key input into calculation of the skew angle, $\alpha$, used in equation (7) to predict chirality. The small vertical gap spacing between the glass slides relative to the lateral size of the drop enables significant simplification of the governing equations in the gas and liquid phases through small slope approximations. Lubrication theory[29,30] is used in the liquid phase, and a dilute diffusive transport model that accounts for canting was developed for the solvent in the gas phase. The gas phase may be further simplified as quasi-steady state since the time scale for gas diffusion is small relative to that of interfacial motion. Throughout this analysis, we assume the suspension is dilute, and thus particle loading does not significantly alter the fluid dynamics. Experimental observations and physical property measurements indicate that the characteristic capillary number for the interface motion is quite small (**SI 4-10**). When coupled with the small gap relative to the lateral dimensions of the drop, the small capillary number indicates that interface shape is essentially circular in its cross-section. Furthermore, the interfacial motion is governed by a static form of the Young-Laplace equation[31–33] that relates pressure drop to surface tension and interfacial curvature ($1/r_f$, $1/r_b$) (**Fig. 2B,D-G**), i.e. the capillary pressures at each interface.

Fluid and meniscus motion arise from changes in capillary pressure and contact angle ($\theta$), which are coupled through the Young-Laplace equation and driven by evaporative losses. Local motion only occurs when the contact angle falls below a critical value, $\theta_R$, known as the receding contact angle (**SI1-9**).[33,34] Evaporative losses continuously alter the meniscus shape, increasing the curvature and reducing the contact angle (**Fig. 2B**). If evaporation drives $\theta < \theta_R$, the contact line recedes normal to itself, away from the gas phase, and maintains a contact angle near $\theta_R$ during continued drying (**Fig. S1-3**). Differences in meniscus curvature generate Young-Laplace pressure gradients that drive fluid flow from low curvature to high curvature tending to reduce curvature differences between neighboring regions (**Fig. 2A** bottom, **SI 1-4.2, 1-7.2**)).

For parallel slides, pressure-driven flows maintain approximately uniform curvatures and thus contact angles around the meniscus, causing all sides to reach the receding contact angle and begin recession almost simultaneously (**Fig. 2B** left). In contrast, canted slides cause the wider-gap to have a smaller contact angle than the narrower-gap for a given curvature (**Fig. 2B** right), allowing it to reach the receding contact angle first. Once the wider-gap meniscus begins receding, its contact angle remains near the receding angle and its curvature varies slowly with the local gap height. Continued evaporation at the narrower-gap increases the meniscus curvature more rapidly, generating fluid flow from the wider-gap to the narrower-gap (**Fig S1-9**). If the canting surpasses some critical value, the curvature-induced fluid flows will become large enough to fully replenish solvent lost to evaporation at the narrow gap side before surpassing the receding contact angle, pinning the contact line in place at the narrower-gap for the entire dry. If the canting is smaller than some critical value, the narrow gap contact angle will instead reach the receding contact angle before fluid flow fully replenishes evaporation and the interface recedes at a reduced rate (**SI 1-7.3**).

The transition between a mobile contact line to a pinned contact line at the narrow gap may be characterized by a critical relative height difference

$$\eta = \frac{h_f - h_b}{\bar{h}}, \tag{8}$$

where $h_{f/b}$ is the height of the front/back and $\bar{h}$ is the average height (**Fig. 2A** bottom). The mobility transition is found to occur at very low height differences, $\eta < 3.5x10^{-3}$ (0.35%) and exclusively with canting, even when evaporation is only allowed at one side (**Fig. 2C, SI 1-7.3**). A simplified 1D model tracking contact line movement at the front and back interface was used to investigate this transition with a canting series for both free and restricted evaporation. Free evaporation and parallel plates lead to equal recession of both ends. Canting the plates biases the meniscus in the wider gap to recede more than the narrow gap, regardless of canting direction. With only a 0.35% relative height difference, the narrow gap meniscus pins entirely, despite continued evaporation, with all the contact-line movement occurring solely at the wider-gap side. Interestingly, turning off evaporation at one end does not cause pinning in the absence of canting. Instead, restricted evaporation shifts the curve, causing pinning to occur at very low relative height differences, $\eta = 5.0x10^{-4}$ (0.05%), when the narrow gap and closed evaporation are on the same end. When the narrow gap is at the end with evaporation, pinning occurs at the same height difference as the free evaporation case. These results indicate that contact line pinning is unique to canting, and that contact line motion is primarily governed by canting during evaporation rather than differential evaporation rates.

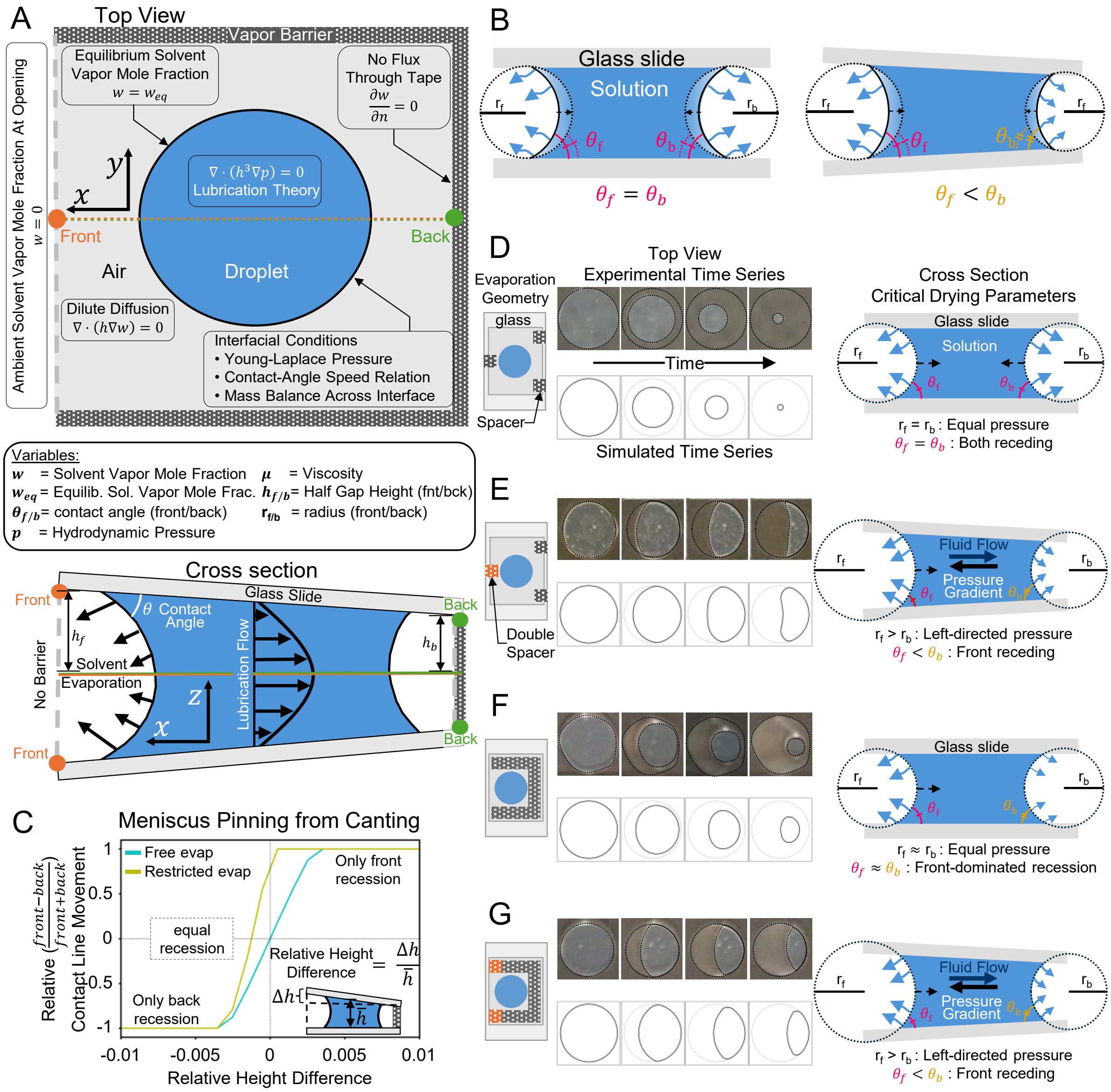

**Figure 2: Modeling drying behavior of droplets between glass slides.** (**A**) (top) Schematic showing top-down view of a droplet between two glass slides and computational domain with associated governing equations and boundary conditions. (middle) Legend of variables. (bottom) Cross-sectional schematic of a droplet between two glass slides displaying the internal fluid flow derived from lubrication theory as well as the key influences on the drying behavior, contact angle, and evaporation. (**B**) A pair of schematics displaying how meniscus curvature (=$\mathbf{1}/\boldsymbol{r_f}$, $\mathbf{1}/\boldsymbol{r_b}$) and contact angle are related. Evaporation leads to increased curvature, and decreased contact angle. (left) between the parallel plates symmetric curvature will result in symmetric contact angles. (right) Between canted plates, for a given meniscus curvature, a larger gap height produces a smaller contact angle than a smaller gap height. (**C**) A plot of relative difference between front and back contact line movement, defined as $\frac{\textit{front contact line movement (mm)} - \textit{back contact line movement (mm)}}{\textit{front contact line movement (mm)} + \textit{back contact line movement (mm)}}$, as a function of canting, defined by equation 8, predicted with 1D simulations. Here 1 indicates that all contact line motion occurs at the front contact line, -1 that all contact line motion occurs at the back contact line, and 0 that the front and back contact line move the same amount. (**D-G**) Comparisons between predicted and observed drying of droplets in four configurations: (**D**) Parallel glass slides and free evaporation; (**E**) Canted glass slides and free evaporation; (**F**) Parallel glass slides with evaporation restricted on three sides; (**G**) Canted glass slides with evaporation restricted on three sides. Each configuration is displayed in three parts. (left) a schematic of the spacers/evaporation barriers around a droplet displaying grey for spacers of the same height and orange for taller spacers. (middle) A time series of a droplet drying in the given configuration, with experimental photos (middle top), false colored to highlight the wet area and original outline of the droplet (**Fig S4-15** for true color), and simulated droplet shapes (middle bottom). (right) A cross-sectional schematic of the droplet during steady state drying, indicating the radii of curvature for the meniscus on opposite sides, which dictates pressure gradients and fluid flow, and contact angle, which dictates the motion on each side (dashed arrow). The relationship between the steady state meniscus curvature and contact angles is dictated by the difference in local heights and evaporation.

Five comparative drying experiments (**Fig. 2 D-G**, **SI 1-7,8**) demonstrate that our model accurately predicts the meniscus shape and movement throughout the drying process. The strong connection between theory and experiment over multiple configurations allows us to decouple the influences of evaporation and canting, showing that canting is the dominant influence on drying behavior. Each configuration is displayed with a schematic describing the arrangement of spacers/barriers, a time series showing the observed and predicted drying behavior, and a cross-sectional schematic of the pertinent physics.

**Case 1** (**Fig. 2D, Fig. S1-8, S4-15**)**:** Parallel glass slides with free evaporation allowed on all sides. As the solution evaporates, the meniscus curvature increases on all sides, decreasing the contact angle until the receding angle is reached on all sides at the same time. The symmetric evaporation and contact angle lead to symmetric recession of the contact line on all sides.

**Case 2** (**Fig. 2E, Fig. S1-9, S4-15**)**:** Canted glass slides, making the front gap larger than the back, with free evaporation allowed on all sides. As described above, because the canting exceeds the critical height difference, the wider-gap meniscus reaches the receding contact angle, while capillary flow fully compensates for evaporative losses at the narrower-gap side and prevents it from reaching the receding contact angle. Consequently, recession occurs exclusively from the wider-gap side while the narrower-gap contact line remains pinned.

**Case 3** (**Fig. 2F, Fig. S1-8, S4-15**)**:** Parallel glass slides, with evaporation limited by sealing three sides of the domain. Despite variable evaporation rates driving a meniscus curvature difference around the droplet, compensatory fluid flows prevent large differences. Because the plates are parallel, near-equal meniscus curvature leads to near-equal contact angles, and all sides will reach the receding angle nearly simultaneously (a difference of $<0.05\%$ of the total drying time) (**Fig. S1-8, Sec S1-7.2**). Once the receding contact angle is reached, drying will be largely governed by the local evaporation rate, which is highest at the front and lowest at the back. When evaporation drives the contact angle at the open end below $\theta_R$, its curvature will be slightly higher than the closed end at $\theta_R$. The resulting differences in meniscus curvature establish a pressure gradient, driving fluid from the closed end toward the open end. As a result, 1-D simulations in which evaporation one side of the drop is set to 0, liquid is still removed from the closed end through this fluid flow, causing the closed-end contact line to recede as well (**Fig. 2C, Fig. S1-8 SI Sec 1-7.3**).

**Case 4** (**Fig. 2G, Fig. S1-9, S4-15**)**:** Canted glass slides with asymmetric evaporation. As canting is the dominant effect, drying proceeds similarly to Case 2 with the distinction that the evaporation rate is reduced on the narrow-gap side, leading to reduced pressure gradients and slower overall drying time (**Fig. S1-9**).

**Case 5** (**SI Sec 1-7.3, 1-8, S4-15**): Evaporative restriction and canting, as in Case 4, but evaporation is restricted on the wide-gap side. Despite these opposing influences, canting drives a meniscus curvature difference that fully replenishes evaporation from the narrow-gap (open) side, and recession still occurs entirely at the wide gap demonstrating that canting dominates the drying dynamics. In all cases, the simulated meniscus movement from our model closely follows experimental results.

## 2.3 Predicting Chirality

Prepared with an accurate model for meniscus movement, we now determine the skew angle between the solid bands and the meniscus. We employ a two-dimensional form of Jeffery’s equation[35], which describes the motion of an ellipsoid advecting in a viscous flow,

$$\frac{d\psi}{dt} = \frac{1}{2}\left[\frac{\partial u_y}{\partial x} - \frac{\partial u_x}{\partial y} + \sin(2\psi)\left(\frac{\partial u_x}{\partial x} - \frac{\partial u_y}{\partial y}\right) - \cos(2\psi)\left(\frac{\partial u_y}{\partial x} + \frac{\partial u_x}{\partial y}\right)\right]. \tag{9}$$

Here $\psi$ is the in-plane orientation of the fiber relative to the fixed axis shown in (**Fig. 3A**), and $(u_x, u_y)$ is the local height averaged fluid velocity field (**SI2-3, Eq. S2.22**) in the respective directions x and y of Fig. 2a. The first two terms, $\frac{\partial u_y}{\partial x} - \frac{\partial u_x}{\partial y}$ , describe rotation due to fluid vorticity, and will continuously rotate the fiber with the local fluid rotation independent of the fiber’s current orientation. The remaining terms describe rotation induced by extensional and shear strain, which tend to align fibers along the principal directions of deformation. Near the contact line, fibers are observed to first accelerate, implying a tensile velocity field that pulls them out of the bulk solution parallel to the flow, and then slow down, implying a compressive velocity field that drives alignment of fibers with the interface (**Fig. 3A** bottom) (**SI 2-3, 4-11**).

Jeffery's equation predicts fiber orientation, $\psi$, while fluid flow kinematics relative to the contact line are used to determine the local contact-line orientation, $\chi$. The skew angle of the deposited bands, $\alpha$, is then obtained geometrically from these two quantities (**Fig. 3A**, top):

$$\alpha = \psi - \chi - \pi/2. \tag{10}$$

Under the assumption that flow travels normal to the contact line near the interface, we derive

$$\alpha \approx \frac{l_m}{V}\frac{\mathrm{d}\chi}{\mathrm{d}t}, \tag{11}$$

where $V$ is the normal contact line speed, and $l_m$ is the length scale into the fluid over which fiber rotation occurs; $l_m$ is assumed to have a magnitude on the same order as that of the local gap spacing (**SI 2-3, 4-12**). The term $d\chi/dt$ describes the instantaneous angular rate of change of the meniscus orientation. This expression shows that the skew angle is driven by the rate of change of the interface reorientation, $d\chi/dt$, multiplied by the residence time of the band within the meniscus, $l_m/V$.

Using the meniscus evolution calculated in section 2 and equation (11), we can predict the skew angle ($\alpha$) for various evaporation geometries and canting conditions to compare with experimentally measured optical chirality. Equation (7) indicates that $\alpha$ is proportional to the geometric chirality, which is expected to be linearly related to the optical chirality for a small fiber pitch based on prior simulations of this system.[36]

Chiroptic strength is measured through the g-factor, a figure of merit for the strength of dissymmetry. Spatial mapping of experimental films are measured with Mueller Matrix Polarimeter (MMP) at the Diamond light source synchrotron, with a 50 micron spot size[37,38] (**Fig. 3B**) (**SI 4-7,4-8**).

A comparison of a map of the predicted skew angle with an experimentally measured map of g-factors shows nearly identical features (**Fig. 3B,C**). Both g-factor and $\alpha$ display two mirrored domains on either side of the drying front, with a neutral node in the center, and increasing magnitude for points further from the center node. The g-factor and $\alpha$ values extracted from arced line scans following the path of a band (**Fig. 3B,C** curved colored lines) show strong agreement between experiment and theory, with both displaying an approximately linear increase in g-factor and $\alpha$ with positional distance from the center (y = 0) (**Fig. 3D**). Because g-factor and $\alpha$ values vary across the films, the slope provides a useful measure of chirality: with an approximately constant droplet diameter across all samples, steeper slopes of the g-factor (or $\alpha$) curves indicate stronger chirality. Comparing these line-scan slopes therefore enables a quantitative comparison between films prepared under different conditions (**Fig. 3E,F**). Experimentally, g-factor slopes are measured with a series of point measurements on a CD spectrometer (**SI 4-9**).

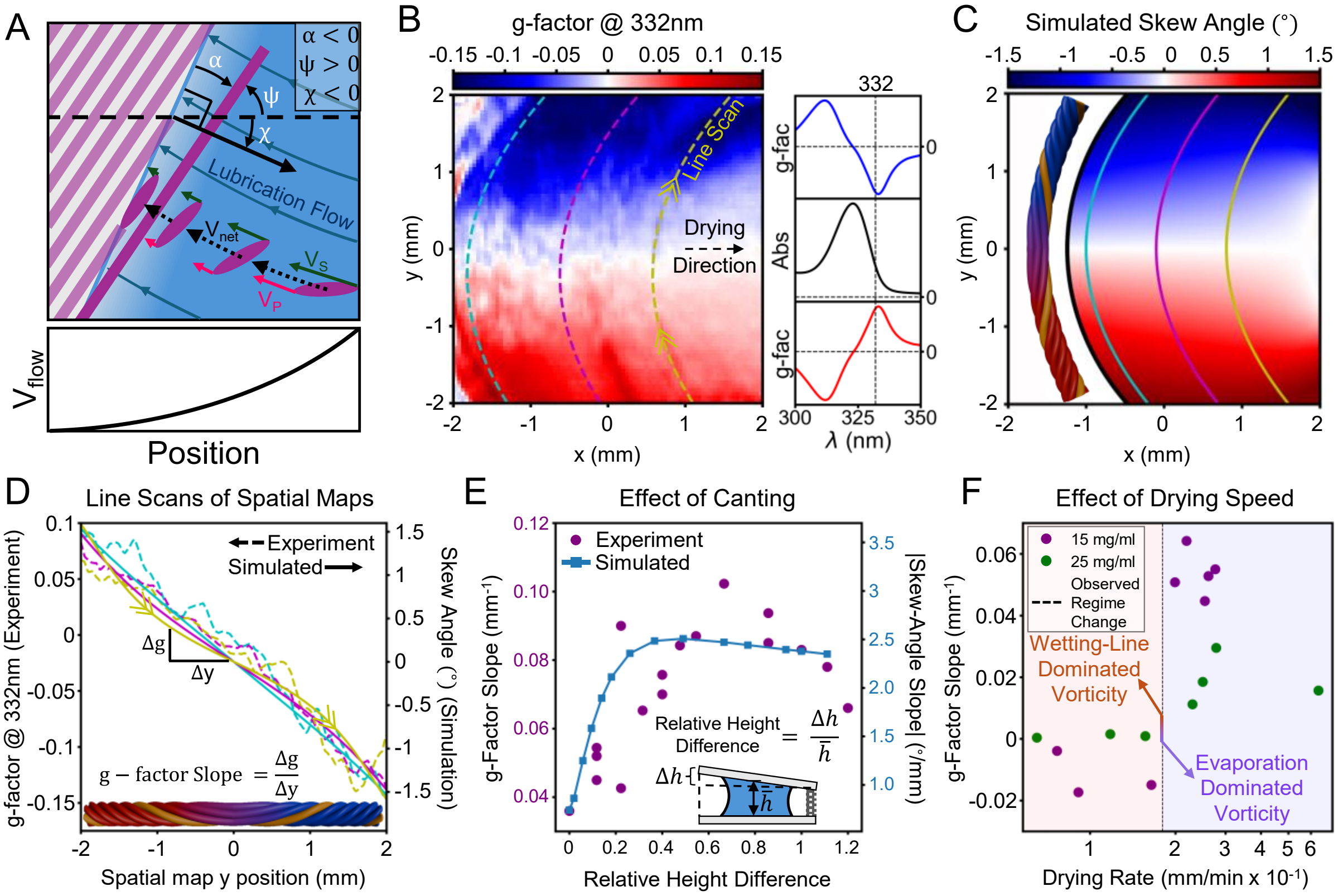

**Figure 3: Figure 3. Modeling of skew angle and comparison with experimental chiroptic results.** (**A**) Schematic showing modeling parameters used to compute skew angle for depositing fibers. Fiber bundles (bands; purple) are deposited from solution (blue, right-hand side) into solid films with periodic spacing (white and purple, left-hand side). Fibers become reoriented in the flow field, according to Jeffery’s equation, where the fluid velocity field determines their rotation through local velocity gradients. The in-plane velocity of the fibers decreases as they approach the contact line (bottom plot; schematic based on experimental measurement **SI 4-11**). The result of this position-dependent velocity profile is that a fiber that is initially not parallel to the contact line will undergo rotation towards parallel; the end nearer to the contact line ($V_P$) moves more slowly than the end further from the contact line ($V_S$), resulting in a rotation. The in-plane orientation of a fiber, $\boldsymbol{\psi}$ (positive direction indicated), and the local orientation of the contact-line normal, $\boldsymbol{\chi}$ (negative direction indicated), are defined relative to a stationary axis. The experimentally relevant quantity for chiroptic measurements is the skew angle, $\boldsymbol{\alpha}$, defined as the angle between the bands and the contact line (negative angle indicated). (**B-C**) Spatial map of experimentally measured chiroptic strength at $\lambda$ = 332 nm (B) and predicted skew angle (C) for films produced between parallel slides with tape limiting evaporation on three sides (case 3 of section 2.2). Both films are oriented with drying from left to right, as displayed in figure 2. An example set of chiroptical and absorbance spectra are displayed between B and C, with vertical dashed line indicating characterization wavelength used in B. A schematic of a band is provided in (C) to indicate how chirality changes across the film and how bands are oriented in the film. Dashed and solid lines represent the approximate path of bands within the film and the path used for line scans displayed in (D). (**D**) Line scans of the chiroptic strength and predicted skew angle taken from the paths displayed in B and C. (D, bottom) A schematic of a band, representing how geometric chirality is changing with position, along the line scan. (**E**) A plot of the measured g-factor slopes and predicted skew angle slopes, as shown in (D) for a series of films made with different degrees of canting and tape limiting evaporation on 3 sides (Case 4 of section 2.2). Note that slope is opposite in sign from what is shown in D as the measurements were made on the opposite peak of the bisignate g-factor (**SI 4-9**) (**F**) A plot of measured g-factor slopes for a series of films at two concentrations made with the same canting and dried under a controlled atmosphere to modulate drying rate. A cut-off is marked where there is a step like behavior in measured chirality.

Varying the canting directly affects the measured g-factor slopes in the films, and this change in drying conditions is captured by our model; we observe close agreement in the trends of measured g-factor slopes and the predicted skew angle slopes (**Fig. 3E**; cases 3 and 4 of section 2.2). As in section 2, the amount of canting is described by the relative height difference, $\eta$ (Eq. 8). Both the predicted skew angle slope and measured g-factor slope (**Fig. 3E**, blue and purple, respectively) show the smallest chiral signal in the limit of no canting, with an initial steep increase in chirality as canting increases, followed by a gradual reduction in chirality beyond a relative height difference of 0.4. The transition between these trends can be explained with equation (11) and the drying behaviors as canting increases (**Fig. 2D-G**). Parallel glass slides maintain the top view shape of the drying front as approximately circular throughout the dry. Canting drives an initially circular drying front (top view) towards a flattened arc, leading to a more rapid change in the interface orientation throughout drying. Excessive canting can drive the initial drying front shape (top view) towards a flatter arc as well, thus reducing the range of orientations the interface will traverse, and as a result the rate of change in orientation. A constant scaling factor of ~20 connects the value of the predicted slopes and measured slopes (**Fig. 3E**), supporting the prediction that the skew angle is proportional to the measured g-factor.

Varying the drying speed also affects the chirality and can be understood with our modeling. Films were prepared at two concentrations with a constant canting (constant $\eta$, Eq. 8) and dried in controlled atmospheres to modulate the drying rate. When plotted against g-factor slope, the experimental results show a step-like behavior at a drying rate of around 0.2 mm/min: films dried more slowly than this value display small or inverted g-factor slopes, implying inverted chirality, while films dried more quickly exhibit ~5 times larger g-factor slopes on average for a given concentration (**Fig. 3F**). This transition likely correlates to a change in vorticity; Stokes flow modeling of the cross-sectional fluid flow in the wedge shows that there are two competing influences on the fluid vorticity with opposite sense, one driven by evaporation and one driven by contact line motion (**SI3**). We hypothesize that evaporatively driven flows are dominant at high evaporation rates, while at low evaporation rates contact line motion driven flows become dominant, leading to flipped vorticity and thus chirality. Such flow reversals are common in evaporating systems, such as the switch between capillary and Marangoni flows in the coffee-ring or reverse coffee-ring effect.[39,40] Such a change in vorticity would be accounted for by a change in the sign of $\omega$, and ratio of $\omega/V$ in equation (6), leading to $d\phi/dl \sim -\alpha$ in equation (7).

## 2.4 Designing Chirality with Skew Angle

Motivated by the discovery that the skew angle coupled with fluid vorticity produces and tunes chirality (**Fig. 3**), we predicted that blade-coating could be used to generate these conditions. We hypothesized that angling the blade relative to the direction of coating could impose a skew angle in the bands, while the movement of the blade would produce shear flows and associated vorticity (**SI3**) to twist the bands (**Fig. 4A,B)**

To predict the skew angle in this configuration we again utilize lubrication theory to determine the fluid flow and apply Jeffery’s equation to determine the band orientation at deposition (**SI2-2**). We obtain an expression for the skew-angle $\alpha$ as a function of the blade-substrate offset angle $\beta$ (**Fig. 4B**),

$$\alpha = -\operatorname{arccot}\left(\frac{1}{2}\cot\left((a+1)\beta\right)\right) \tag{12}$$

which is used to predict the geometric chirality of the resulting bands according to equation (6) and the optical chirality under the assumption of proportionality to geometric chirality.[36] As the final orientation of the bands depends on an initial orientation induced by the blade before they enter the meniscus, we are left with an unknown scalar $a$ which is used as a fitting parameter. When $a = -1$, the angle of the fibers at the blade is exactly equal to that of the blade itself (**SI2, Fig. S2-1b**), and for $a = 0$, the fibers are aligned with their axes perpendicular to the substrate motion.

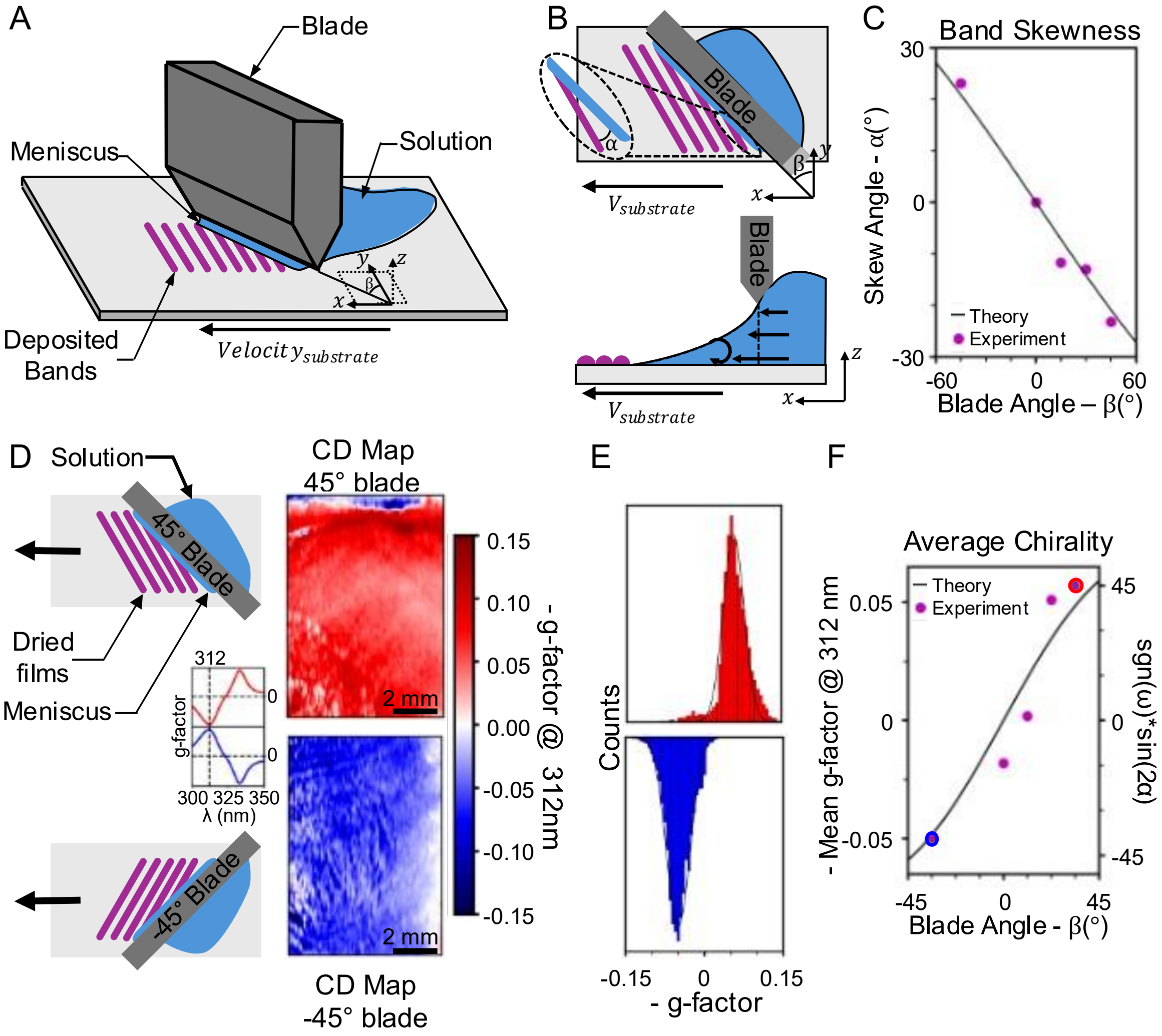

**Figure 4: Prediction and Testing of Chirality in Blade Coating Utilizing the Methods Developed in Sections 1-3.** (**A**) Perspective schematic of blade coating in which the blade is angled relative to the direction of coating. (**B**) Top view and cross-sectional schematic of the blade coating process, including anticipated fluid flows. (**C**) Comparison of the predicted and measured skew angle for different blade angles during deposition. (**D**) Examples of films produced with a blade angle of ±45° relative to the direction of coating, showing deterministic chirality over large areas. (left top and left bottom) Schematic representation of the coating angles for each sample. (right) Spatial map of experimentally measured chiroptic strength at $\lambda = 312$ nm. (left middle) Examples of chiroptical spectra from the two films, with vertical line indicating $\lambda = 312$ nm position. Note that since measurements were taken at the leftmost peak of the bisignate, negative g-factor is presented to reflect a consistent handedness with those shown in Fig. 3, where the values were taken from the rightmost peak. (**E**) Distribution of measured chiroptic strength from the maps presented in D. Each 50 µm x 50 µm pixel is taken as one count, with a total of 7171 pixels. (**F**) Comparison of the mean measured chiroptic strength and the predicted geometric chirality for a series of blade angles.

Predicted skew angles show good agreement with angled blade-coating experiments (**Fig. 4C**). To validate the model, films were prepared at blade-substrate offset angles of 0°, 15°, 30°, 45°, and -45° relative to the coating direction. In-situ imaging confirmed that the observed contact line was parallel to the blade, while the deposited band orientation was measured by optical microscopy (**SI 4-13**). The skew angle was then calculated as the difference between the blade and band orientations. We found $a = -0.76$ as the best fit to the measured skew angles, indicating that fibers leave the blade oriented at approximately $0.76\beta$, i.e., nearly aligned with the blade itself (**Fig. 4B,C, S2-4**). With this value of $a$, the model predicts a deposited skew angle of roughly half the blade offset angle (opposite in sign), increasing steadily with $\beta$ over the range tested without reaching a maximum.

Geometric chirality is then predicted using equation (6), and compared with experimental measurements, showing good agreement between theory and experiment (**Fig. 4DEF**). In this blade-coating geometry, the small angle approximation used for the drop problem is no longer valid because $\alpha$ can become large. In addition, the fluid vorticity is opposite in sign to that of the droplet case because the vorticity originates from contact line motion rather than evaporation, i.e., $\omega \propto -V$ in equation (6), and thus

$$\frac{d\phi}{dl} \propto -\frac{1}{2} \sin(2\alpha). \tag{13}$$

To examine the chiroptical properties of the experimental films, we measured spatially resolved CD maps[37,38] (**Fig. 4D**). Films produced with $\beta \neq 0$ display singular homochiral domains, as large as 70 $mm^2$, surpassing the previous record for bottom-up approaches by over an order of magnitude.[11,21] Each map displays a Gaussian distribution of g-factors, with a mean that depends on the blade angle (**Fig. 4E,F**). The largest mean g-factor measured was -0.057 produced from the largest blade angle (-45°). Due to substrate optical constraints this g-factor value was measured off the peak values (**Fig. 4D** middle). The largest peak values measured in spectra exceed 0.15 (**SI 4-14**), competitive with state-of-the-art inorganic semiconductor systems.[11,12] The standard deviation of each map showed no clear trend with blade angles (**SI 4-15**). Standard deviation being independent of the blade angle, skew angle, or mean chirality, implies that the standard deviation is tied to experimental imprecision rather than being inherent to the mechanism of chiral formation, and thus could be reduced with optimization.

Additional analysis of linear dichroism and birefringence show that the majority of the transition dipole moments, and birefringent slow axes remain aligned with the deposited bands, as previously demonstrated with the droplet format (**SI 4-16**).[11]

The agreement between predicted and measured skew angles, together with the successful prediction of chiroptical response, suggests that the combination of flow-field modeling and Jeffery's equation provides a robust general framework for predicting chirality in meniscus-guided deposition processes. More broadly, this approach reduces a complex coupled problem involving evaporation, fluid flow, deposition, and solidification to a tractable predictive methodology that may be useful for designing future chiral manufacturing processes.

## Conclusion:

In this work we developed a predictive framework for understanding and designing chirality during meniscus-guided deposition of fibrous chromophores. The framework consists of three steps: (1) predicting the fluid flow field near the meniscus, (2) determining the skew angle between depositing fibers and the contact line through Jeffery's equation, and (3) calculating the resulting geometric chirality using equation (6). Equation (6) provides the key link between processing conditions and chirality, relating the geometric chirality to the skew angle, fluid angular velocity, and meniscus recession rate. This relationship identifies practical design rules for maximizing chirality: increase the skew angle towards 45° and maximize the ratio of fluid angular velocity to meniscus recession rate.

The framework was first validated using a previously established evaporation-driven deposition method for fibrous MSCs between two glass slides[11,28]. Predicted spatial distributions of chirality and the dependence of chiral strength on canting showed strong agreement with experiment. Furthermore, the observed transition in chiral strength with drying rate revealed the central role of the relationship between fluid vorticity and meniscus recession rate in determining the final chirality.

To test the predictive power of the framework, we designed a blade-coating process in which the blade was oriented at an angle relative to the coating direction, producing a controlled skew angle between the deposited bands and the meniscus. Both the measured skew angle and resulting chiroptic responses followed the predicted trends. This approach enabled the production of homochiral domains as large as 70 $mm^2$, more than an order of magnitude larger than the previous record for bottom-up approaches, with peak g-factors exceeding 0.15.

More broadly, this work establishes a quantitative connection between fluid flow, deposition dynamics, and chirality, shifting chirality formation during meniscus-guided deposition from an empirical phenomenon to a predictable and engineerable process. Because the underlying physical principles are general, we expect this model to have broad relevance across biology, polymers, and nanocrystal sciences where other systems display similar behavior.[21–23,26,27] For optical properties, CdS MSC assemblies have previously exhibited g-factors as high as 1.3,[11] suggesting the principal fluid-dynamic and geometric variables identified in this study provide a roadmap for systematically approaching these limits. Future work can leverage these design rules to explain and develop chirality in other fibrous and anisotropic chromophores assembled through meniscus-guided processes, optimize chiroptical response, and engineer spatially patterned or gradient chirality. Beyond explaining chirality, the framework suggests a broader paradigm in which fluid flow is deliberately engineered to program supramolecular structure and functionality during manufacturing. Such capabilities could enable scalable production of highly chiral or other structured materials for next-generation photonic, spintronic, sensing, and quantum technologies.

**Acknowledgements:**

We thank Ying Diao for helpful discussion in blade coating.

Additionally, we thank the beamline scientists of the Diamond light source Beamline B23, Giuliano Siligardi, Tamás Jávorfi, Tiberiu-Marius Gianga, and Rohanah Hussain for their support during measurements.

**Funding:** This material is based upon work supported by the US. Department of Energy (DOE), Office of Science, Basic Energy Sciences (BES), under award number DE-SC0025318 (Synthesis and Processing Science) for material synthesis and processing. R.B.C., H.L., and T.J.U. acknowledge support from the National Science Foundation (NSF) under award number DMR-2344586. T.J.U was supported in part by the Cornell Founder’s Dissertation Fellowship. R.P.L. was supported in part by the U.S. Department of Energy (DOE), Office of Science, Office of Basic Energy Sciences (BES), Materials Sciences and Engineering Division under Award #DE-SC0019445. This work made use of the Cornell Center for Materials Research shared instrumentation facilities. Mueller matrix polarimetry data was collected at the Diamond Light Source B23 beamline under proposals SM32994; SM42008

**Competing interests:** The authors declare that they have no competing financial interest. **Data and Materials availability:** All data are available in the manuscript or in the supplementary materials.

# Supplemental Material 1
# Derivation of Governing Equations for Drop Dynamics

## S1-1 Asymptotic Structure of Analysis

We consider the fluid flow and gas vapor diffusion arising by the evaporation of a liquid drop confined between two closely spaced and nearly parallel plates as shown in Figure 1B (of the main text). As indicated in the figure, the gas domain may be partially enclosed by side walls that limits gas diffusion. Our goal is to predict the top-view shape of the drop shown in Figure 1B. In what follows, we describe the impact of the small slope and narrow spacing between the top and bottom walls of the domain on the analysis structure. More detailed analysis will be provided in subsequent sections S1-2 to S1-5, but this section provides the overarching structure of the analysis.

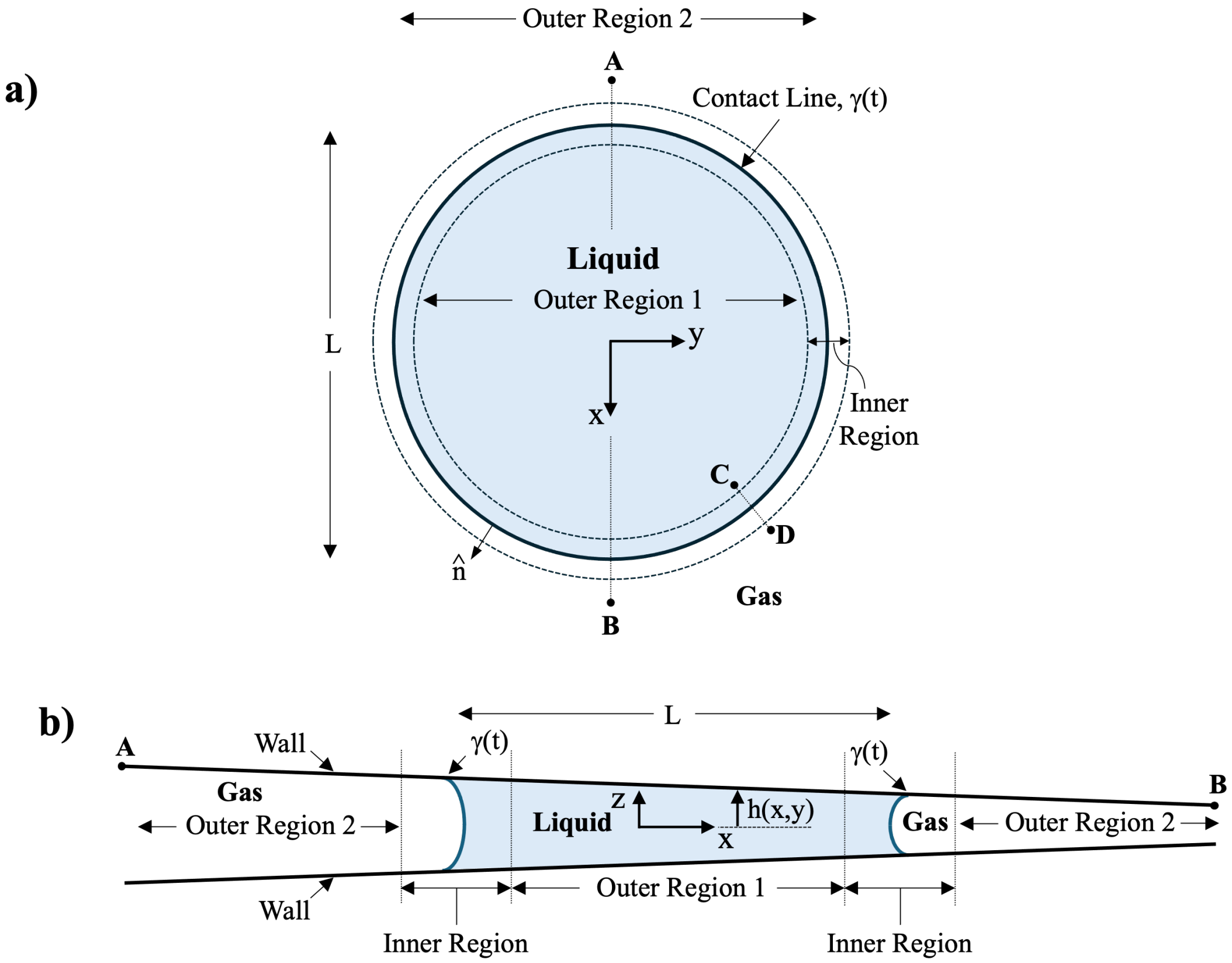

**FIG. S1-1:** Schematic of liquid drop showing the asymptotic regions of liquid flow and gas diffusion that arise in the limit of small wall slopes. a) Top view; b) Sectional view along the segment AB in the top view. The small slope is characterized by $h \ll L$, where $z = h(x, y)$ is the general location of the top wall; here, the sectional view geometry is symmetrical about the $z = 0$ plane. An inner region near the interface extends into both the liquid and gas phases, where the shape of the interface is observable. In the outer regions, the sectional view of the interface is not observable, but they do perceive the location of the contact line $\gamma(t)$. Along $\gamma(t)$, constraints for the outer region are applied. These incorporate the aggregate mass transport across the interface, the local pressure drop across the curved interface in the sectional view, and the solvent vapor pressure/mol fraction at the gas-liquid interface. The segment CD is referred to in Figure S1-2.

Figure S1-1 provides a detailed view of the domain in the vicinity of the drop, showing both a top (Figure S1-

1a) and sectional view (Figure S1-1b). As indicated in Figure S1-1b, a cartesian coordinate system is chosen and placed at the centerline between the two plates located at $z = \pm h(x, y)$, i.e. the walls are symmetrical about $z = 0$. For definiteness, the characteristic length scale of the drop, $L$, is taken to be its length in the $x$-direction at time $t = 0$ observed in the top view (Figure S1-1a). Figure S1-1 depicts three distinct regions of analysis that arise in the limit of small slope, $\|\nabla h\| \ll 1$, corresponding to $h \ll L$. There are two outer regions that encompass most of the computational domain. In the liquid region (Outer region 1; see Section S1-2 for mathematical details), the fluid flow satisfies the well-known hydrodynamic theory of lubrication. In this region, the velocity profile is approximately parabolic in the $z$ direction of Figure S1-1b, while the pressure field incorporates the effect of the slowly varying gap; note that the pressure field is two-dimensional, i.e. it is only a function of the top view coordinates $x$ and $y$ and time, $t$. The solution for this pressure field is a key component of the evaporative dynamics. Note that lubrication theory is a subset of creeping flows, so inertial effects are negligible, and time-dependence is incorporated solely through interfacial boundary conditions. The gas region (Outer Region 2; see Section 3 for mathematical details) consists of essentially stagnant air through which solvent vapor diffuses; it is assumed that the air is dilute in the solvent. In this region, the flow is approximately invariant with $z$, and again, the flow only depends on the top view coordinates $x$ and $y$ and time, $t$. Denoting $D$ as the diffusion coefficient of solvent in the gas phase, the time scale for diffusive transport is $\sim L^2/D$. In the top view of the drop the line of contact of the interface with the solid wall — referred to as the contact line and denoted as $\gamma(t)$ in Figure S1-1a — moves at a characteristic speed $U$; thus, the time scale for this motion is $\sim L/U$. We find that the time scale for diffusion is small relative to that of the interfacial motion ($LU/D \ll 1$) in our system, and thus the gas flow occurs as a pseudo-steady state, i.e., no time derivatives arise in the governing equation. Mass conservation, however, dictates that the small slope of the bounding walls be incorporated in a similar way to that of lubrication theory.

Boundary conditions that join the gas and liquid regions are required at the interface itself. To be consistent with the asymptotic nature of the outer regions as $h \ll L$, these boundary conditions may only be a function $x, y$, and $t$. Indeed in lubrication theory (Outer Region 1), velocity variations in the direction of flow are small compared with those across the gap in the $z$-direction. Consequently, the highest derivatives in the viscous terms in the $x$ and $y$ directions are lost in the limit, which does not allow all necessary boundary conditions to be applied. The same is true in the gas regarding diffusive gradients. As such, there is an inner region (See Section S1-4 and Figure S1-2) that is found in the vicinity of the contact line and envelopes the interface. This region extends a distance $\sim 5h$ into the liquid and gas phase and normal to the contact line. Whereas the dynamics of the interface itself lies in the inner region, key effects of the interface are incorporated by linking it to the liquid and gas outer regions. The outer regions cannot see the curvature of the interface in the sectional view shown in Figure S1-1b — they perceive the interface as a 2D shape as seen in the top view of Figure S1-1, i.e. the contact line $\gamma(t)$. Along $\gamma(t)$, the outer regions only experience the mass flow across it, the pressure induced by the interfacial curvature in the liquid phase, and the concentration of solvent in the gas phase.

Consistent with observations in our experiments, the interfacial motion in the inner region arises at low capillary number, $\mathrm{Ca} = U/\sigma \ll 1$, where $U$ is the local speed of the contact line normal to the interface, $\mu$ is the fluid viscosity, and $\sigma$ is the surface tension. In this limit, viscous effects do not distort the interface, and owing to $h \ll L$, the mean radius of curvature at the interface is dominated by its cross-sectional shape (Figure S1-1b): the small gap dictates that gravitational distortion of the interface is negligible. As a result, the interface is a segment of a circle, (Weinstein and Palmer, 1997 [2]), and the pressure drop is provided by the Young-Laplace equation (Weinstein and Palmer, 1997 [2]). Since $\mathrm{Ca} \ll 1$, the pressure variation across the inner region due to diffusion-induced flow is negligible, with the gas pressure being approximately atmospheric. Thus, the pressure at the two end of the inner region where it intersects with the outer gas and liquid regions appears to be the same in form as that for a static interface. At $\mathrm{Ca} \ll 1$, the contact line motion is governed by a contact angle vs. speed relationship $V = V(\theta)$ — see Figure S1-3 in section S1-4.3. Thus the circular interface changes its shape based on the local spacing of the gap, its angle of intersection with the solid, and the pressure drop across the interface. The dynamics of the contact angle vs. speed relationship is relevant to pinning and depinning of the contact line, and is essential to understanding the effect of canting reported in this paper. Note that the physics of the inner region with regards to pressure, contact line, and its linkage to the outer region closely follows analysis of viscous fingering in a Hele-Shaw cell (Weinstein, Dussan, and Ungar, 1990 [1]). In the inner region in the gas phase, similar reasoning suggests that the composition of the solvent does not vary across the inner region in the limit of $h \ll L$, so the composition at the interface is applied at the edge of the gas phase (Outer Region 2 in Figures S1-1 and S1-2).

So, in the inner region in the liquid, there are effectively two normal velocities that compete for dominance at each point along the interface—the contact line speed $V(\theta)$ due to the contact angle vs. speed relationship, and the speed of evaporation itself. If evaporation occurs quickly compared with the contact line motion, the interface shape itself will change significantly and will effectively hinge in place i.e., the area of section $C(\theta)$ in Figure S1-2b will change. On the other hand, if the contact line motion occurs quickly compared with evaporation, the interface will largely move without significant shape variation. Our inner region incorporates this hinging effect that arises directly in the mass balance that couples the gas and liquid regions.

In summary, then, an analysis of the inner region yields mass conservation and pressure boundary conditions to apply at the unknown location of the contact line $\gamma(t)$ in Figure S1-1a for the gas and liquid outer regions. The pressure at $\gamma(t)$ in the liquid relative to atmosphere is governed by the Young-Laplace equation for a circular interface shape based on its cross-sectional shape normal to the interface and the local contact angle — even though the outer regions cannot observe the cross-sectional shape itself. Similarly, the composition of the solvent in the gas phase is just that due to the solvent vapor pressure. Mass conservation across the inner region normal to the interface yields an additional boundary condition to be applied along $\gamma(t)$ in Figure S1-1a that links the liquid and gas phases. The coupled boundary value problem for the gas and liquid phases is then solved in a domain corresponding to the top view in Figure 1B and Figure S1-1a.

## S1-2 Outer Region 1: Liquid Phase

The outer region for the liquid phase makes use of a small slope approximation that leads to the well-known lubrication equations. Here, we briefly rederive the governing equations for our specific geometry. We consider the flow of a liquid of viscosity, $\mu$, and density, $\rho$, in a sloped domain bounded by nonmoving flat and solid walls located at $z = \pm h(x, y)$ as shown in Figure S1-1b (the walls are located symmetrically about $z = 0$); the $x$-$y$-$z$ coordinate system is indicated in the figure, were $u_x$, $u_y$, and $u_z$ are corresponding velocity components. Denoting $L$ as the characteristic length scale in the $x$ and $y$ directions (Figure S1-1a), we assume $\epsilon = h/L \ll 1$, which ensures that the slope of the domain is small for planar walls. We furthermore assume that the effect of gravity, $g$, is negligible since $\rho g h^3/(\mu U) \ll 1$, where $U$ is the a characteristic horizontal velocity in the $x$-$y$-plane ($U$ may be chosen to be the contact line speed, $V(\theta)$, or the average velocity of the evaporative flow in the liquid). Defining the Reynolds number as $\mathrm{Re} = \rho U h/\mu$, we note that $\epsilon \mathrm{Re} \ll 1$, and this eliminates inertial terms from the governing equations. In the limit as $\epsilon = h/L \ll 1$, velocity gradients in the horizontal direction $x, y$ are small compared with those across the gap $z$. The following equations and boundary conditions apply in this limit:

*Continuity (Mass conservation):*

$$\frac{\partial u_x}{\partial x} + \frac{\partial u_y}{\partial y} + \frac{\partial u_z}{\partial z} = 0 \tag{S1.1a}$$

*Navier Stokes Equations:*

$$0 = -\frac{\partial P}{\partial x} + \mu \frac{\partial^2 u_x}{\partial x^2} \tag{S1.1b}$$

$$0 = -\frac{\partial P}{\partial y} + \mu \frac{\partial^2 u_y}{\partial z^2} \tag{S1.1c}$$

$$0 = -\frac{\partial P}{\partial z} \tag{S1.1d}$$

*Boundary conditions:*

$$u_x = u_y = u_z = 0 \qquad \text{at } z = \pm h(x, y) \tag{S1.1e}$$

Additional boundary conditions in the $x$ and $y$ direction will be applied at the contact line $\gamma(t)$, as per comments in Section S1-1, but these are discussed in Section S1-4 below after consideration of the inner region.

Noting that (S1.1d) indicates that $P = P(x, y, t)$ at most, we integrate (S1.1b) and (S1.1c) and apply the boundary conditions (S1.1e) to yield:

$$u_x = \frac{1}{2\mu} \frac{\partial P}{\partial x} (z^2 - h^2), \qquad u_y = \frac{1}{2\mu} \frac{\partial P}{\partial y} (z^2 - h^2) \tag{S1.2a}$$

We next integrate the continuity equation in the $z$-direction, apply the boundary condition (S1.1e) on at each surface, and apply Leibniz rule to pull the $x$- and $y$-derivatives outside of the integrals to yield:

$$\nabla \cdot (h \langle u \rangle) = 0, \tag{S1.2b}$$

where

$$\nabla = \hat{x} \frac{\partial}{\partial x} + \hat{y} \frac{\partial}{\partial y}, \quad \langle \underset{\sim}{u} \rangle = \langle u_x \rangle \hat{x} + \langle u_y \rangle \hat{y}, \tag{S1.2c}$$

and

$$\langle u_x \rangle = \frac{1}{2h} \int\limits_{-h(x,y)}^{h(x,y)} u_x dz, \qquad \langle u_y \rangle = \frac{1}{2h} \int\limits_{-h(x,y)}^{h(x,y)} u_y dz. \tag{S1.2d}$$

In (S1.2d), $\langle u_x \rangle$ and $\langle u_y \rangle$ are the height-averaged velocities. Inserting equations (S1.2a) into (S1.2c), we see that

$$\langle \underset{\sim}{u} \rangle = -\frac{h^2}{3\mu} \nabla P, \tag{S1.2e}$$

and inserting (S1.2e) into (S1.2b) we obtain:

$$\frac{\partial}{\partial x} \left( h^3 \frac{\partial P}{\partial x} \right) + \frac{\partial}{\partial y} \left( h^3 \frac{\partial P}{\partial y} \right) = 0, \qquad \text{where } P = P(x, y, t). \tag{S1.3}$$

Equation (S1.3) is the governing equation for the liquid phase (Outer Region 1) in Figure S1-1a.

# S1-3 Outer Region 2: Gas Phase

We now consider the governing equations for the mol fraction of solvent in the gas phase, $w_s$, under conditions of dilute diffusive transport. The partial pressure of the solvent in the gas phase, $P_s$, is related to the total pressure in the gas (assumed to be atmospheric via the connection of the domain with atmosphere shown in Figure 1B of the main text), as:

$$w_s = \frac{P_s}{P_{\text{atm}}} \tag{S1.4}$$

where $P_{\text{atm}}$ is atmospheric pressure. Consider Figure S1-1b with the $x$-$y$-$z$ coordinate system as indicated. The coordinate system here is without reference to the inner region location, so we arbitrarily make its length in the $x$ and $y$ direction $L$ for purposes of scaling and analysis. To derive the governing equation for the gas region, only constraints along the solid walls are necessary. As discussed in Section S1-1, diffusive transport is fast on the time scale of motion of the contact line $\gamma(t)$ in Figure S1-1, and thus the diffusive outer region gas flow, although time dependent by virtue of the evolving shape of the drop, evolves as a sequence of steady state spatial fields.

The steady form of the diffusion equation for dilute transport of solvent in the gas phase is given by

$$\frac{\partial^2 w_s}{\partial x^2} + \frac{\partial^2 w_s}{\partial y^2} + \frac{\partial^2 w_s}{\partial z^2} = 0. \tag{S1.5a}$$

A symmetry boundary condition is applied at the centerline between the walls, i.e.

$$\frac{\partial w_s}{\partial z} = 0 \qquad @z = 0, \tag{S1.5b}$$

and solvent vapor cannot penetrate the top wall, i.e.

$$\nabla w_s \cdot \hat{n} = 0 \qquad @z = h(x, y),$$

where $\hat{n}$ is the unit normal to the top wall. This constraint can be written as:

$$\frac{\partial w_s}{\partial z} = \frac{\partial w_s}{\partial x}\frac{\partial h}{\partial x} + \frac{\partial w_s}{\partial y}\frac{\partial h}{\partial y} \qquad @z = h(x, y). \tag{S1.5c}$$

We choose scales as

$$x \sim L, \qquad y \sim L, \qquad z \sim h_s, \qquad \bar{x} = \frac{x}{L}, \qquad \bar{y} = \frac{y}{L}, \qquad \bar{z} = \frac{z}{h_s}, \qquad \bar{h} = \frac{h}{h_s}$$

where $h_s$ is the average height of the gap; no scale for $w_s$ is given as it is dimensionless by definition. Defining dimensionless variables with overbars, equation (S1.5a) becomes

$$\epsilon^2 \left( \frac{\partial^2 w_s}{\partial \bar{x}^2} + \frac{\partial^2 w_s}{\partial \bar{y}^2} \right) + \frac{\partial^2 w_s}{\partial \bar{z}^2} = 0 \tag{S1.6a}$$

where $\epsilon = \frac{h_s}{L}$. The boundary conditions (S1.5b) and (S1.5c) are expressed in dimensionless form as

$$\frac{\partial w_s}{\partial \bar{z}} = 0 \qquad @\bar{z} = 0, \qquad \frac{\partial w_s}{\partial \bar{z}} = \epsilon^2 \left( \frac{\partial w_s}{\partial \bar{x}} \frac{\partial \bar{h}}{\partial \bar{x}} + \frac{\partial w_s}{\partial \bar{y}} \frac{\partial \bar{h}}{\partial \bar{y}} \right) \qquad @\bar{z} = \bar{h}(\bar{x}, \bar{y}). \tag{S1.6b}$$

We now expand $w_s$ in an asymptotic series as

$$w_s \sim w_{s0} + \epsilon^2 w_{s2} + O(\epsilon^4) \quad \text{as } \epsilon \to 0. \tag{S1.7}$$

We substitute the expansion (S1.7) into equations (S1.6) and obtain

$$\frac{\partial^2 w_{s0}}{\partial \bar{z}^2} = 0 \tag{S1.8a}$$

$$\bar{z} = 0, \quad \bar{z} = \bar{h}, \qquad \frac{\partial w_{s0}}{\partial \bar{z}} = 0 \tag{S1.8b}$$

The solution of (S1.8) is

$$\frac{\partial w_{s0}}{\partial \bar{z}} = 0, \qquad 0 \leq \bar{z} \leq \bar{h} \tag{S1.9a}$$

and thus

$$w_{s0} = w_{s0}(x, y, t) \tag{S1.9b}$$

at most. At this stage, only the functionality for $w_{s0}$ is known — not its solution.

The $O(\epsilon^2)$ problem to solve is as follows:

$$\frac{\partial^2 w_{s2}}{\partial \bar{z}^2} = -\frac{\partial^2 w_{s0}}{\partial \bar{x}^2} \frac{\partial^2 w_{s0}}{\partial \bar{y}^2} \tag{S1.10a}$$

where

$$\frac{\partial w_{s2}}{\partial \bar{z}} = 0 \qquad @\bar{z} = 0, \qquad \frac{\partial w_{s2}}{\partial \bar{z}} = \frac{\partial w_{s0}}{\partial \bar{x}} \frac{\partial \bar{h}}{\partial \bar{x}} + \frac{\partial w_{s0}}{\partial \bar{y}} \frac{\partial \bar{h}}{\partial \bar{y}} \qquad @\bar{z} = \bar{h}(\bar{x}, \bar{y}). \tag{S1.10b}$$

Substituting (S1.9b) into equation (S1.10a), integrating (S1.10a) with respect to $\bar{z}$ and applying (S1.10b) at $\bar{z} = 0$, we obtain

$$\frac{\partial w_{s2}}{\partial \bar{z}} = -\left( \frac{\partial^2 w_{s0}}{\partial \bar{x}^2} + \frac{\partial^2 w_{s0}}{\partial \bar{y}^2} \right) \bar{z} \tag{S1.11a}$$

Next, applying the constraint (S1.10b) at $\bar{z} = \bar{h}$ to the result (S1.11a) we obtain

$$\frac{\partial w_{s0}}{\partial \bar{x}} \frac{\partial \bar{h}}{\partial \bar{x}} + \frac{\partial w_{s0}}{\partial \bar{y}} \frac{\partial \bar{h}}{\partial \bar{y}} = -\left( \frac{\partial^2 w_{s0}}{\partial \bar{x}^2} + \frac{\partial^2 w_{s0}}{\partial \bar{y}^2} \right) \bar{h} \tag{S1.11b}$$

which yields

$$\frac{\partial}{\partial \bar{x}} \left( \bar{h} \frac{\partial w_{s0}}{\partial \bar{x}} \right) + \frac{\partial}{\partial \bar{y}} \left( \bar{h} \frac{\partial w_{s0}}{\partial \bar{y}} \right) = 0. \tag{S1.11c}$$

Finally, equation (S1.11c) is written in dimensional form as

$$\frac{\partial}{\partial x} \left( h \frac{\partial w_s}{\partial x} \right) + \frac{\partial}{\partial y} \left( h \frac{\partial w_s}{\partial y} \right) = 0, \tag{S1.12}$$

where the subscript 0 has been dropped for notational clarity. Equation (S1.12) is the lowest order equation governing the mol fraction of solvent in the gas phase that accounts for canted boundaries.

# S1-4 Inner Region and Boundary Conditions for Outer Regions

We now examine the details of the inner region shown in Figure S1-1. Analysis of this region provides a linkage between the liquid flow in outer region 1 and the gas flow in outer region 2. Ultimately, this linkage provides boundary conditions to be applied at the contact line $\gamma(t)$ in the top view of Figure 1B in the main text. This is the consistent with the $x, y$, $t$ dependencies of the pressure field in the liquid and mol fraction in gas phase expressed in the governing equations (S1.3) (see Section S1-2) and (S1.12) (see Section S1-3), respectively.

## S1-4.1 Mass Balance Across Inner Region

We begin by considering the connection between the gas and liquid regions due to solvent diffusion by conserving mass. Figure S1-2 provides a top view (Figure S1-2a) and side view (Figure S1-2b) of the inner region. Note that the dashed segment CD in Figure S1-2a correspond to the same segment shown in the top view of Figure S1-1a. Figure S1-2a is thus a zoomed-in schematic of the interfacial region that extends a distance $\delta$ from the contact line $\gamma(t)$ in the direction normal to the contact line location, oriented along the $z = 0$ plane; the normals at the edges of the inner region are identical to those at the contact line from the top view in Figure S1-2 (note that $\hat{n}$ is in fact the normal to the contact line consistent with the lubrication approximation). The outer edges of the inner regions are assumed to overlap with the inner edges of the outer regions so equations and information shared in this region are consistent (this small overlap is not drawn in the figures for clarity). Mass conservation on the inner region in the direction $\hat{n}$ provides a condition for mass flow that links the gas and liquid outer regions for $\delta \ll L$, where $L$ is the outer region length scale (seen Figure S1-1a).

To proceed, consider the detailed side view of the inner region that encompasses the gas and liquid phases near the interface and contact line (Figure S1-2b). For purposes of clarity, the inner region is drawn with a constant spacing $2h$ between the plates, which is self-consistent with the limiting process taken in the limit of $\delta \ll L$ when connecting (or asymptotic matching) the inner and outer regions. For definiteness, the local gap spacing in that is evaluated at the location of the contact line $\gamma(t)$ in the normal direction. It is understood that this height can change depending on the direction of the normal and position of the wetting line. The distances $\delta$ are constant and move with the wetting line so the length of the inner region remains constant. We draw a control volume in the cross section as indicated by the dashed lines in Figure S1-2b and evaluate the mass balance across it. The general form of the solvent mass balance over the moving control volume is expressed as (Whitaker, 1968[3]):

$$\frac{d}{dt}\int_{V_c} c dV + \int_{\partial V_c} c(\underset{\sim}{u} - \underset{\sim}{w}) \cdot \hat{n} dA = 0. \tag{S1.13a}$$

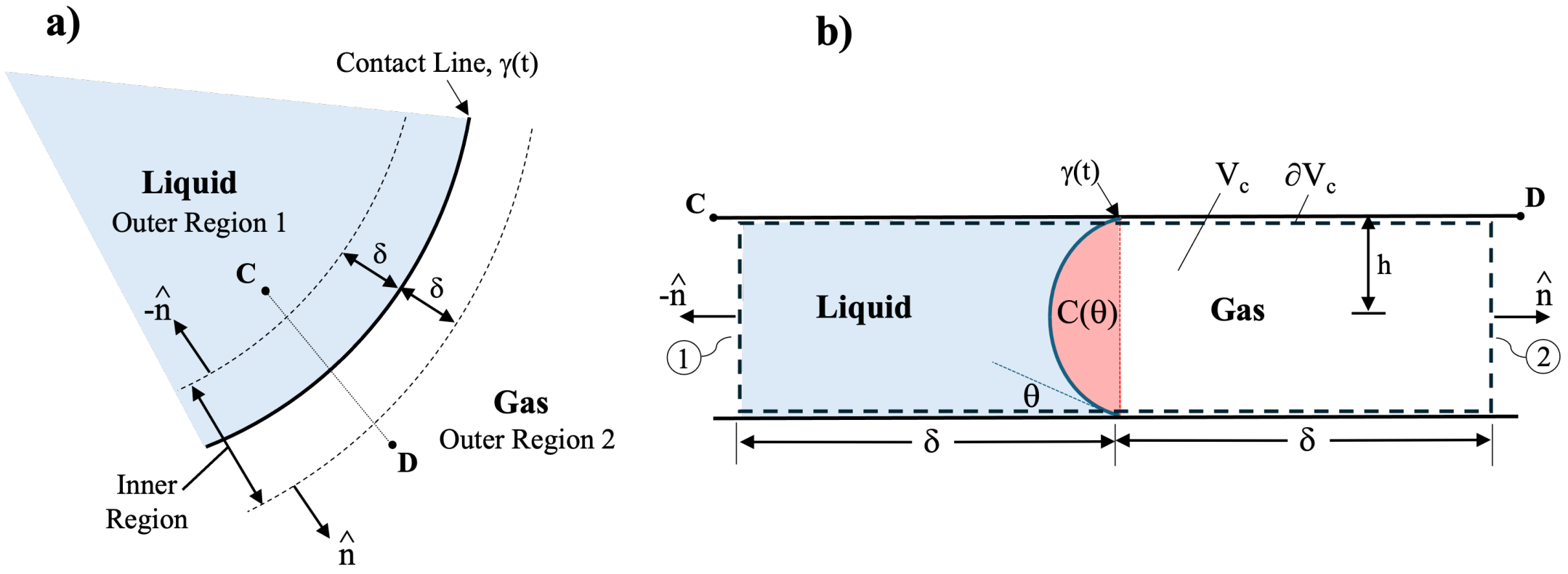

**FIG. S1-2:** Schematic of the inner region that extends a constant distance $\delta$ into the liquid and gas phases. The inner region moves along with the contact line, $\gamma(t)$. a) A zoom of the top view shown in Figure S1-1a in the vicinity of the line segment CD; b) Sectional view along the segment CD in Ba showing the inner region. The sectional view schematic is used to perform a mass balance across the inner region, and this yields a mass flow boundary condition that relates the outer gas and liquid region. Indicated is a control volume $V_c$ with bounding surface $\partial V_c$ that extends a distance $ds$ into the figure. The area of the indicated sector (red shading), $C(\theta)$, is referred to in the mass balance, as well as the boundaries 1 and 2 across which mass flow occurs. Since $\delta \ll L$ ($L$ is the characteristic length of the drop — see Figure S1-1), the mass balance linkage between the Outer Regions 1 and 2 appears to be applied at the contact line location $\gamma(t)$. When applying the mass balance on the scale of the inner region, the spacing between the plates may be taken as constant where the height $h$ for the region is evaluated at the contact line.

In (S1.13a), $c$ is the concentration of solvent (mole/volume), $V_c$ is the control volume, $\partial V_c$ is the surface of the control volume, $\underset{\sim}{u}$ is the fluid or gas velocity, $\underset{\sim}{w}$ is the velocity of the control volume boundaries, and $\hat{n}$ is the outward-facing unit normal to the contact line and control volume edges (Figure S1-2b). As the balance extends into both phases, $c$ may be viewed as a continuously varying function (albeit with a sharp change in value in the vicinity of the interface) that enables the equation (S1.13a) to bridge the gas and liquid regions. We identify

$$\underset{\sim}{w} \cdot \hat{n} = V(\theta) \tag{S1.13b}$$

where $V(\theta)$ is the speed of the contact line normal to the interface (and hence the speed of the boundaries a constant distance $\delta$ away from the interface by construction) that is a function of the contact angle, $\theta$ , shown in Figure S1-2b).

We will discuss this relationship in more detail in Section S1-4.3. We assume that there is no fluid or boundary motion into or out of the figure and into the top and bottom walls, and applying (S1.13a) and (S1.13b) to the control volume in Figure S1-2S1-4b we obtain:

$$\frac{d}{dt}\int\limits_{V_c} cdV + \int\limits_{\partial V_{c2}} c_g(\underset{\sim}{u} \cdot \hat{n} - V(\theta))dA - \int\limits_{\partial V_{c1}} c_\ell(\underset{\sim}{u} \cdot \hat{n} - V(\theta))dA = 0 \tag{S1.13c}$$

In (S1.13c), the locations 1 and 2 denote the left- and right-hand surfaces of the domain shown in Figure S1-2b. We note that since

$$c_g \ll c_\ell$$

we can write the volume integral in terms of the solvent in the liquid phase alone as

$$\int\limits_{V_c} cdV \approx c_l(h\delta - C(\theta))ds, \tag{S1.13d}$$

where we assume that $c_\ell$ is constant in the liquid phase (this is an excellent assumption as the liquid is dilute in the depositing solids in our work). In (S1.13d), $ds$ is a differential arc length into the figure, and $C(\theta)$ is the area of the sector shown in Figure S1-2b. Thus, we write:

$$\frac{d}{dt}\int\limits_{V_c} cdV \approx -c_l\frac{dC(\theta)}{dt}ds \tag{S1.13e}$$

Along boundary 2 the gas flow is diffusive, and thus using Fick's law, we write

$$c_g\underset{\sim}{u} \cdot \hat{n}dA = -Dh\nabla w_s \cdot \hat{n}ds. \tag{S1.13f}$$

Along boundary 1 the liquid flow extracted from lubrication theory, (section S1-2), and using (S1.2e) we have:

$$\underset{\sim}{u} \cdot \hat{n}dA = \langle\underset{\sim}{u}\rangle \cdot \hat{n}dA = -\frac{h^3}{3\mu}\nabla P \cdot \hat{n}ds. \tag{S1.13g}$$

Substituting expressions (S1.13e-g) into equation (S1.13c) dividing by $ds$, and noting that $c_g \ll c_\ell$, we obtain:

$$-c_\ell\frac{dC(\theta)}{dt} + \Phi_{\text{gas}} - \Phi_{\text{liquid}} + c_\ell hU(\theta) = 0 \qquad \text{along } \gamma(t) \tag{S1.14a}$$

where:

$$\Phi_{\text{gas}} = -Dh\nabla w_s \cdot \hat{n}, \qquad \Phi_{\text{liquid}} = -c_\ell\frac{h^3}{3\mu}\nabla P \cdot \hat{n} \tag{S1.14b}$$

Note that since $\delta \ll L$, we have applied equation (S1.14) at the contact line $\gamma(t)$ as the inner region cannot be observed on the outer length scale $L$. Equation (S1.14) provides a boundary condition for mass transport across the interface for the outer region. This constraint is defined in terms of the functions $C(\theta)$ and $V(\theta)$; these are provided in section S1-4.3.

## S1-4.2 Composition and Pressure Boundary Conditions

Two other constraints for the outer region are extracted from the inner region. The first is a constraint on mole fraction along the interface in the gas phase. In particular, the evaporative process that occurs is relatively slow, and the vapor touching the liquid is thus in local equilibrium with the liquid. The liquid phase is almost completely solvent (it is dilute in the solids that are deposited in our study), and the solvent itself has a vapor pressure, $P^*(T)$, where its dependence on temperature, $T$, is explicitly indicated. In dilute gas transport the gas phase is held at nearly atmospheric pressure, $P_{\text{atm}}$, so we may express the mole fraction of the solvent in the gas phase all along the curved interface, $w_s^*$, as $w_s^* = P^*(T)/P_{\text{atm}}$. The gas phase in the inner region is held at nearly this value, and from an outer region perspective (again using the argument that $\delta \ll L$) we obtain

$$w_s^* = \frac{P^*(T)}{P_{\text{atm}}} \qquad \text{along } \gamma(t) \tag{S1.15}$$

We may also view the result (S1.15) as the leading order term of the Taylor series of the outer region mol fraction in the gas phase expanded about the wetting line location.

The final constraint we require is that for the pressure field in the fluid. As stated in Section S1-1, the flow we observe arises at low capillary number, i.e. $Ca = \mu U/\sigma \ll 1$, and we justify its ramifications more fully here. Taking the equations (S1.1b,c) as the balance of forces incurred by flow between the solid walls, we see that in a coordinate, $n$, measured normal to the contact line we have

$$0 = -\frac{\partial P}{\partial n} + \mu \frac{\partial^2 u_n}{\partial z^2} \tag{S1.16a}$$

where $u_n$ is the speed in that normal direction. We assume that the pressure scales as $P \sim \sigma/h$ where $\sigma$ is surface tension, $u_n \sim U$ ($U$ is the contact line speed or average flow in the liquid), and $z, n \sim h$. Defining dimensionless variables with an overbar, we see that

$$\frac{\partial \bar{P}}{\partial \bar{n}} = \text{Ca} \frac{\partial^2 \bar{u}_n}{\partial \bar{z}^2} \tag{S1.16b}$$

Thus, for $\text{Ca} = \mu U/\sigma \ll 1$, we see that $\partial \bar{P}/\partial \bar{n}$ is negligible, which justifies the conclusion that the pressure is constant throughout the inner region. Thus, the pressure drop across the interface is directly felt by the outer region with no flow modifications. As for the pressure drop relationship itself, we note that in a similar way, the $\text{Ca} \ll 1$ assumption assures that viscous stresses do not distort the interface (Weinstein and Palmer, 1997 [2]). The maximum hydrostatic pressure drop in the $z$-direction scales as $P_{\text{gravity}} \sim \rho g h$, and relative to the pressure drop across the interface due to surface tension, $P_{\text{surface}} \sim \sigma/h$, we have $P_{\text{gravity}}/P_{\text{surface}} \sim \rho g h^2/\sigma$ (this is the characteristic Bond number for the flow); this ratio is small due to the narrow gap. As a result, the interface is not distorted away from its static shape through fluid flow or gravity. The pressure drop across the interface is thus provided by the static form of Young-Laplace equation given by

$$P = P_{\text{atm}} - \frac{\sigma}{R_m} \qquad \text{at the interface} \tag{S1.17a}$$

where $R_m$ is the mean radius of curvature of the interface. This is expressed in terms of its principle radii as

$$\frac{1}{R_m} = \frac{1}{R_{\text{gap}}} + \frac{1}{R_{\text{contactline}}}, \tag{S1.17b}$$

where $R_{\text{gap}}$ is the local radius of curvature in the sectional view of the interface (Figure S1-2b), and $R_{\text{contactline}}$ is the local radius of curvature in the top view of the interface (Figure S1-2a). Since $R_{\text{gap}} \sim h$ , $R_{\text{contactline}} \sim L$ and $h/L \ll 1$, we see that the curvature is governed by the interface shape in the sectional view shown in Figure S1-2b. Since the pressure drop relationship has a static form and $P$ is only a function of time as the interface changes shape, $R_{\text{gap}}$ corresponds to a circular shape. In aggregate, the above arguments indicate that the outer region boundary condition for the liquid at the contact line is given as

$$P = P_{\text{atm}} - \frac{\sigma}{R_{\text{gap}}}, \qquad \text{where } R_{\text{gap}} \text{ is circular, along } \gamma(t). \tag{S1.18}$$

Note that in keeping with the sense of pressure drop, when the gas side of the domain is convex (the center of the circle lies within the gas phase), $R_{\text{gap}} > 0$.

### S1-4.3 Additional Functions Needed to Utilize Derived Outer Region Boundary Conditions

The boundary conditions at the contact line $\gamma(t)$ were deduced in Sections S1-4.1 and S1-4.2; two of them — Eqns. (S1.14) and (S1.17) — require more detail so as to enable their usage. In particular, the mass balance across the interface (eqn (S1.14a)) requires specification of the speed of the contact line and area of the circular sector given by $V(\theta)$ and $C(\theta)$ respectively. Additionally, the radius of the interface shape, $R_{\text{gap}}$, needs to be expressed in terms of contact angle, $\theta$, and local spacing between the plates, $2h$.

The contact angle vs speed expression used in our work is shown in Figure S1-3 and is expressed as

$$V(\theta) = \left\{ \begin{array}{cc} K_A(\theta - \theta_A) & \theta \geq \theta_A \\ 0 & \theta_A \geq \theta \geq \theta_R \\ K_R(\theta - \theta_R) & \theta_R \geq \theta \end{array} \right. \tag{S1.19}$$

The function $V(\theta)$ (the speed of the contact line in the direction of its normal) incorporates contact angle hysteresis, i.e. a range of angles $\theta \in [\theta_R, \theta_A]$ for which there is no contact line motion, where $\theta_A$ and $\theta_R$ are the critical advancing and receding angles. By definition, the contact line speed is negative when gas displaces liquid (a receding contact line), and positive when liquid displaces gas (an advancing contact line). During the evaporative process in our study, the contact line motion is either receding or in the hysteresis region along the contact line $\gamma(t)$.

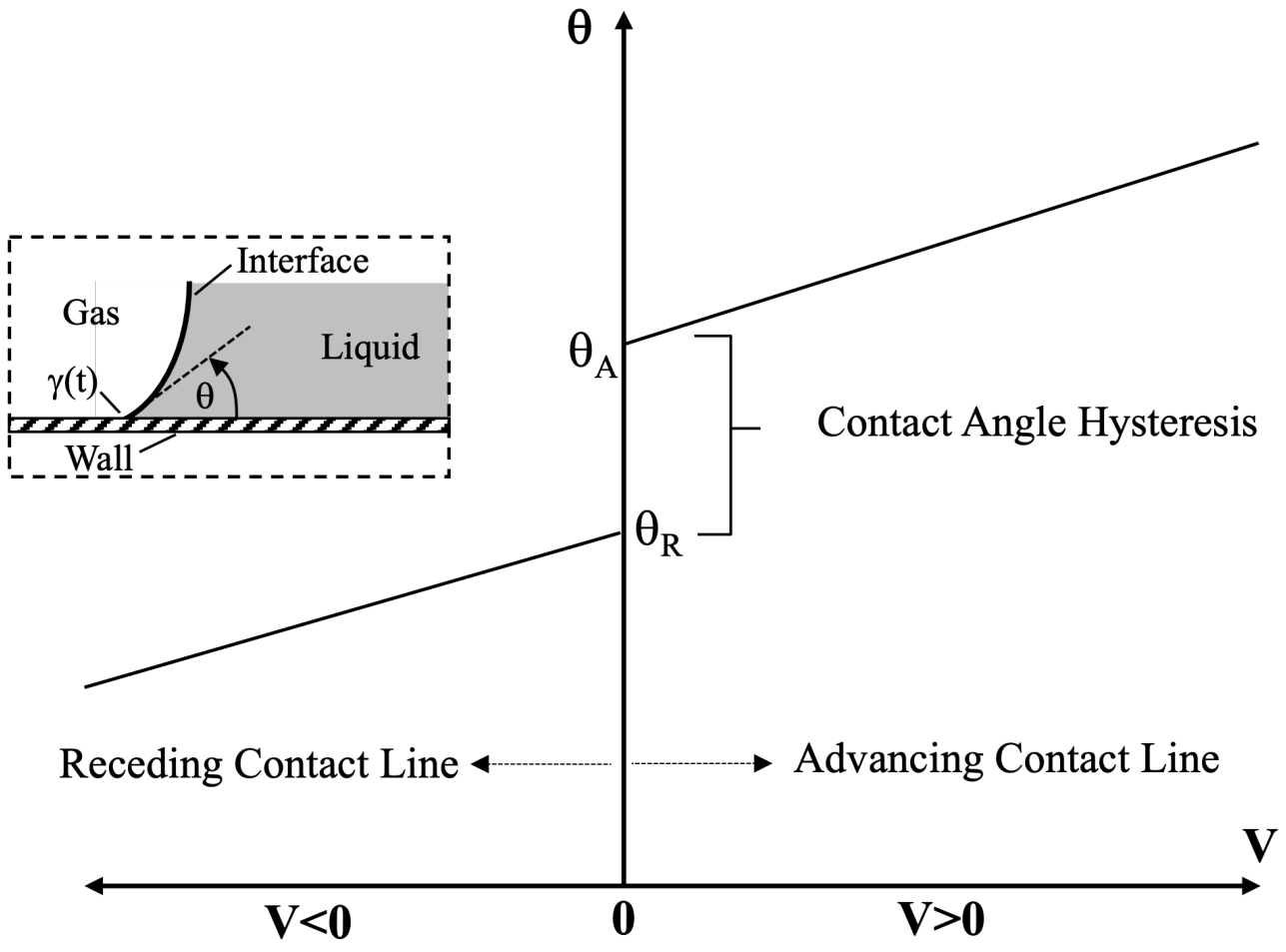

**FIG. S1-3:** The relationship between speed of the contact line, V, and contact angle, $\theta$, applied along the contact line, $\gamma(t)$, in Figure S1-2. Here, V is defined in a direction normal to the contact line and tangent to the wall. The inset indicates that the contact angle is measured through the liquid and is measured relative to the wall. When $V < 0$, the contact line moves so that gas displaces liquid (a receding contact line), while for $V > 0$, liquid displaces gas (an advancing contact line). There is a range of contact angles $\theta \in [\theta_R, \theta_A]$ in which there is no contact line motion (referred to as contact angle hysteresis), where $\theta_A$ and $\theta_R$ are defined as the critical advancing and receding contact angles, respectively. In our study of evaporative dynamics, the contact line recedes or is pinned in the hysteresis region.

The functions $R_{\text{gap}}$ and $C(\theta)$ are determined based on properties of a circle arc inscribed between nearly parallel plates inclined at a canting angle $\psi$ to the horizontal as shown in Figure S1-4. Using the property that $R_{\text{gap}}$ is perpendicular to the circular arc at all locations, we see from Figure S1-4 that the subtended angle $\phi$ is related to the contact angle $\theta$ and canting angle $\psi$ as

$$\phi = \frac{\pi}{2} - \theta - \psi \tag{S1.20}$$

Thus, we can express the radius of the circle, $R_{\text{gap}}$, as:

$$R_{\text{gap}} = \frac{h}{\sin(\phi)} = \frac{h}{\cos(\theta + \psi)}, \qquad \text{where } R_{\text{gap}} \text{ is circular, along } \gamma(t). \tag{S1.21a}$$

The canting angle $\psi$ changes along the contact line depending on the normal to the contact line, $\hat{n}$, which lies in the horizontal plane in the limit of small slope. Its value is expressed as:

$$\psi = \tan^{-1}(\nabla h \cdot \hat{n}) \tag{S1.21b}$$

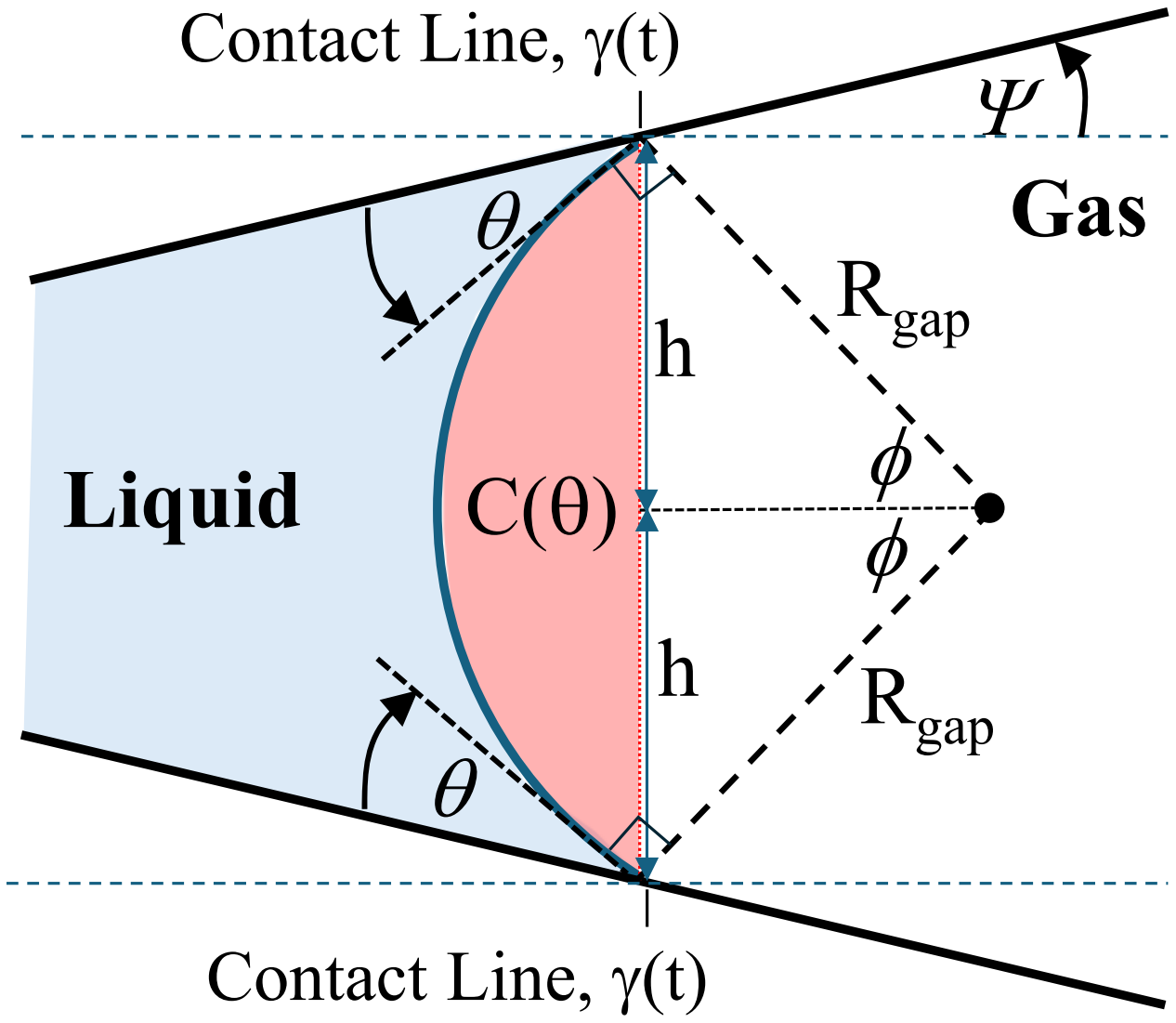

**FIG. S1-4:** : Definition sketch used to calculate the area of the circular region $C(\theta)$ shown in Figure S1-2 that is used in the mass balance across the inner region. The sketch is also used to determine the radius of curvature of the interface, $R_{\text{gap}}$, used in the Young-Laplace form of the interfacial balance based on the contact angle, $\theta$, and the top wall slope angle, $\psi$. The value of $\psi$ changes with the direction of the normal to the contact line relative to the $x$-direction in Figure S1-2 and can be positive or negative according to equation (S1.21b).

Note that this value may be positive or negative along $\gamma(t)$ and is equal to the arctangent of the projection of the normal to the top canting plane onto the symmetric plane.

The area of the region $C(\theta)$ is obtained by determining the area of the circle subtended by the angle $2\phi$ and substrating the area of he triangles shown in Figure S1-4. The area of the sector subtended by the angle $2\phi$ is $\phi R_{\text{gap}}^2$ and the area of the triangle is $\frac{h^2}{\tan(\phi)}$. Using equations (S1.20) and (S1.21a), we thus obtain

$$C(\theta) = h^2 \left( \frac{\frac{\pi}{2} - \theta - \psi}{\cos^2(\theta + \psi)} - \tan(\theta + \psi) \right) = h^2 \Lambda(\theta + \psi) \tag{S1.22a}$$

where

$$\Lambda(\phi) = \frac{\frac{\pi}{2} - \phi}{\cos^2(\phi)} - \tan(\phi) \tag{S1.22b}$$

We note here that $\theta$ itself is a function of time and position along the contact line, $\gamma(t)$, and its evolution is essential to the dynamics of drying and the effect of canting.

# S1-5 Complete 2D boundary value problem to solve for time-dependent shape of drop

We now summarize the complete problem to solve on the domain shown in Figure S1-5. The molar concentration in the gas phase, $w_s$, and the pressure in the liquid phase are functions of $x$, $y$, and $t$ from Sections S1-2 and S1-3.

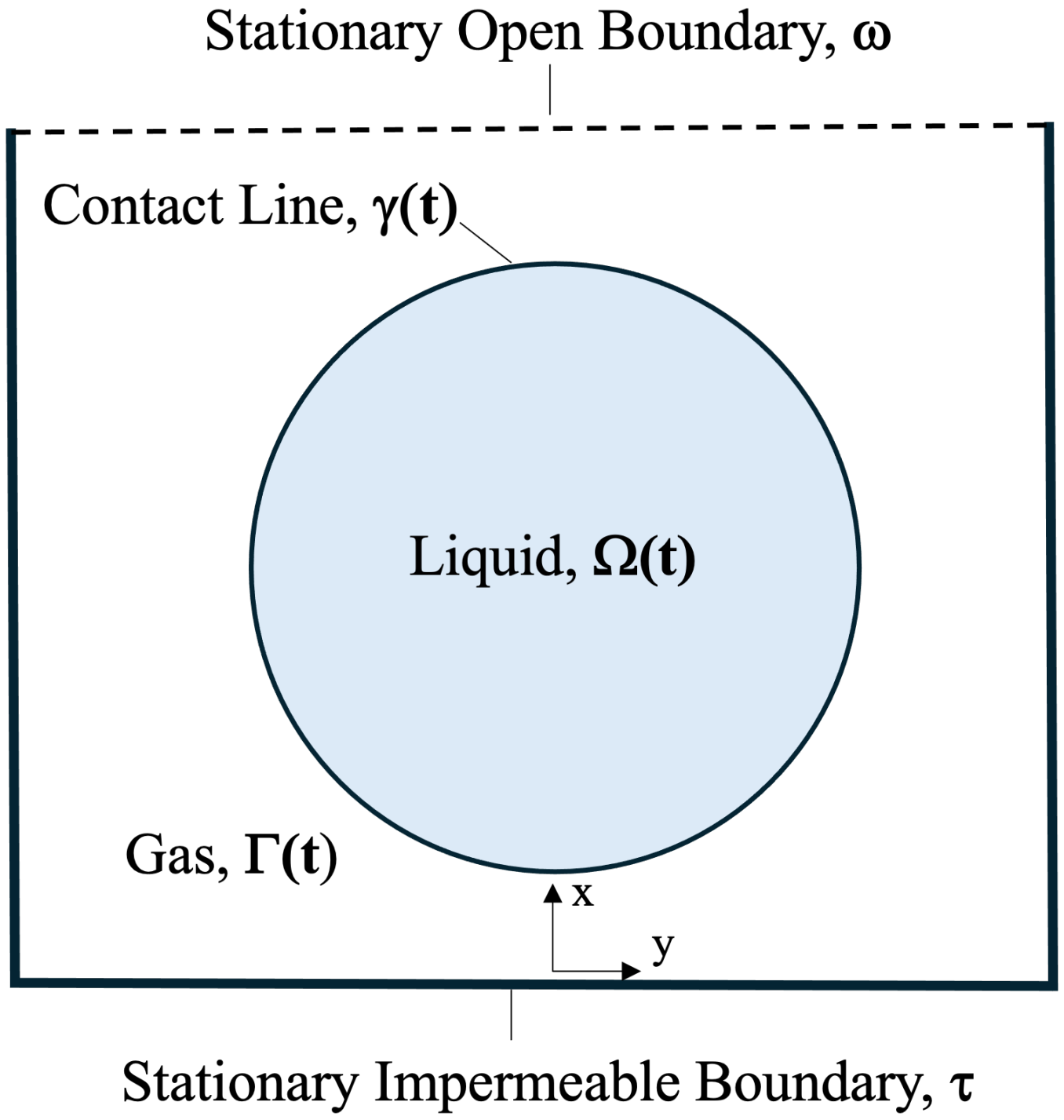

**FIG. S1-5:** Computational domain on which to solve the system (5.13) to determine 2-D top view shape the contact line, $\gamma(t)$, which is only a function of $x$, $y$, and $t$. Here, $\Omega(t)$ is the liquid domain, $\Gamma(t)$ is the gas domain, $\tau$ is the location of stationary impermeable boundaries, and $\omega$ is a stationary open boundary to the surrounding gas.

In the gas phase, we have

$$\frac{\partial}{\partial x}\left(hD\frac{\partial w}{\partial x}\right)+\frac{\partial}{\partial y}\left(hD\frac{\partial w}{\partial y}\right)=0 \qquad \text{on } \Gamma(t) \tag{S1.23a}$$

and in the liquid phase

$$\frac{\partial}{\partial x}\left(\frac{h^3}{3\mu}\frac{\partial p}{\partial x}\right)+\frac{\partial}{\partial y}\left(\frac{h^3}{3\mu}\frac{\partial p}{\partial y}\right)=0 \qquad \text{on } \Omega(t) \tag{S1.23b}$$

The boundary conditions for the gas phase are:

$$w=w^* \quad \text{on } \gamma(t), \qquad w_s=0 \quad \text{on } \tau, \qquad \nabla w\cdot\hat{n}_{\text{boundary}}=0 \quad \text{on } \omega \tag{S1.23c}$$

where $\hat{n}_{\text{boundary}}$ is the unit outward normal to the boundary $\tau$. In the liquid phase, the boundary condition is

$$p=p_a-\frac{\sigma}{R_{\text{Gap}}} \quad \text{at } \gamma(t) \tag{S1.23d}$$

where $\sigma$ is the surface tension and $R_{\text{gap}}$ is expressed by (4.9). At any point $(x, y)$ on the interface $\gamma(t)$, the mass balance gives

$$\Phi_{\text{gas}} - \Phi_{\text{liquid}} + c_\ell h U(\theta) = c_\ell \frac{dC(\theta)}{dt} \qquad \text{along } \gamma(t) \tag{S1.23e}$$

where

$$\Phi_{\text{gas}} = -2Dh\nabla w_s \cdot \hat{n}, \qquad \Phi_{\text{liquid}} = -2c_\ell \frac{h^3}{3\mu} \nabla P \cdot \hat{n} \tag{S1.23f}$$

and $D$ is the diffusion coefficient and $\mu$ is the viscosity of the liquid. Here $\hat{n}$ is the unit outward normal to contact line in Figure S1-5, $\gamma(t)$, and $C(\theta)$ is the area segment given in (S1.22a).

To solve the equations (S1.23), we parameterize the interface curve $\gamma(t)$, as $x = X(s,t)$, $y = Y(s,t)$ with contact angle $\theta(s,t)$ where $s$ is the parameter along the interface. The equations for the position are

$$X_t = \frac{Y_s}{\sqrt{X_s^2 + Y_s^2}} V(\theta), \tag{S1.24a}$$

$$Y_t = \frac{-X_s}{\sqrt{X_s^2 + Y_s^2}} V(\theta) \tag{S1.24b}$$

where the contact line velocity $V(\theta)$ is given in (S1.19). By expanding equation (S1.23e), the time derivative for the contact angle $\theta$ is

$$\theta_t = -\frac{d\psi}{dt} + \frac{F - 2h\Lambda(\theta + \psi)V(\theta)\nabla h \cdot \hat{n}}{h^2 \Lambda'(\theta + \psi)} \tag{S1.24c}$$

where

$$F = 2h\left(\frac{h^2}{3\mu} \nabla p \cdot \hat{n} + V(\theta)\right) - \frac{2h}{c_\ell} D\nabla w \cdot \hat{n}, \tag{S1.24d}$$

$$\Lambda(\phi) = \left(\frac{\pi}{2} - \phi\right) \sec^2(\phi) - \tan(\psi), \tag{S1.24e}$$

$$\frac{d\psi}{dt} = \frac{1}{1 + \left(\frac{\partial h}{\partial \hat{n}}\right)^2} \left(\frac{\partial \hat{n}}{\partial t} \cdot \nabla h + \hat{n} \cdot \frac{\partial \nabla h}{\partial t}\right) \tag{S1.24f}$$

$$\hat{n} = \frac{1}{\sqrt{X_s^2 + Y_s^2}} \begin{bmatrix} Y_s \\ -X_s \end{bmatrix} \tag{S1.24g}$$

$$\frac{\partial h}{\partial \hat{n}} = \nabla h \cdot \hat{n} = \frac{Y_s h_x - X_s h_y}{\sqrt{X_s^2 + Y_s^2}} \tag{S1.24h}$$

$$\frac{\partial \hat{n}}{\partial t} = \frac{1}{(X_s^2 + Y_s^2)^{3/2}} \begin{bmatrix} Y_{st} X_s^2 - Y_s X_s X_{st} \\ Y_{st} X_s Y_s - X_{st} Y_s^2 - X_s \end{bmatrix} \tag{S1.24i}$$

$$X_{st} = \frac{Y_s}{\sqrt{X_s^2 + Y_s^2}} V'(\theta)\theta_s + \frac{Y_{ss} X_s^2 - X_s Y_s X_{ss}}{(X_s^2 + Y_s^2)^{3/2}} V(\theta) \tag{S1.24j}$$

$$Y_{st} = \frac{-X_s}{\sqrt{X_s^2 + Y_s^2}} V'(\theta)\theta_s + \frac{X_s Y_s Y_{ss} - Y_s^2 X_{ss}}{(X_s^2 + Y_s^2)^{3/2}} V(\theta) \tag{S1.24k}$$

$$\hat{n} \cdot \frac{\partial \nabla h}{\partial t} = V(\theta) \hat{n}^T \begin{bmatrix} h_{xx} & h_{xy} \\ h_{xy} & h_{yy} \end{bmatrix} \hat{n} \tag{S1.24l}$$

We use the method of lines on the unknown functions $X(s,t)$, $Y(s,t)$ and $\theta(s,t)$ where $s$ is one of the parameter along the contact line, say $s_1, \ldots, s_n$. We compute the time derivate of the unknown functions for each $s_i$ using (S1.24a-S1.24c). At each time step, we compute $p$ and $w$ by solving the boundary value problems (S1.23a) and (S1.23b). We then compute gradients of $p$ and $w$ and hence $F$. Once we have the time derivative of the unknown functions, we advance $X$, $Y$ and $\theta$ on each $s$ at each time step.

# S1-6 1D Model of drop evaporation with moving contact lines

Physical intuition about the effect of canting may be gained by examining a limiting configuration of the drop model in Section S1-5. To that end, we examine the case where the width of the drop is extended to infinity in the $y$-direction in Figure S1-5. Thus, the drop shape remains unchanged in the $y$-direction with parallel contact lines in the top view Figure S1-5, and the model is 1D (a function of $x$ and $t$). The relevant side view schematic is shown in Figure S1-6.

Because the contact line $\gamma(t)$ is not continuous, we need to track its location as two separate functions $x = f(t)$ and $x = b(t)$ as shown in Figure S1-6; the associated contact angles at these locations are $\theta_f$ and $\theta_b$, respectively. Similarly, the area of sector, $C(\theta)$ given by equation (S1.22a) and used in the interfacial balance (S1.23e) needs to be tracked separately; these are denotes as $C_f(\theta_f)$ and $C_b(\theta_b)$. With these modifications, the system (S1.24) is written

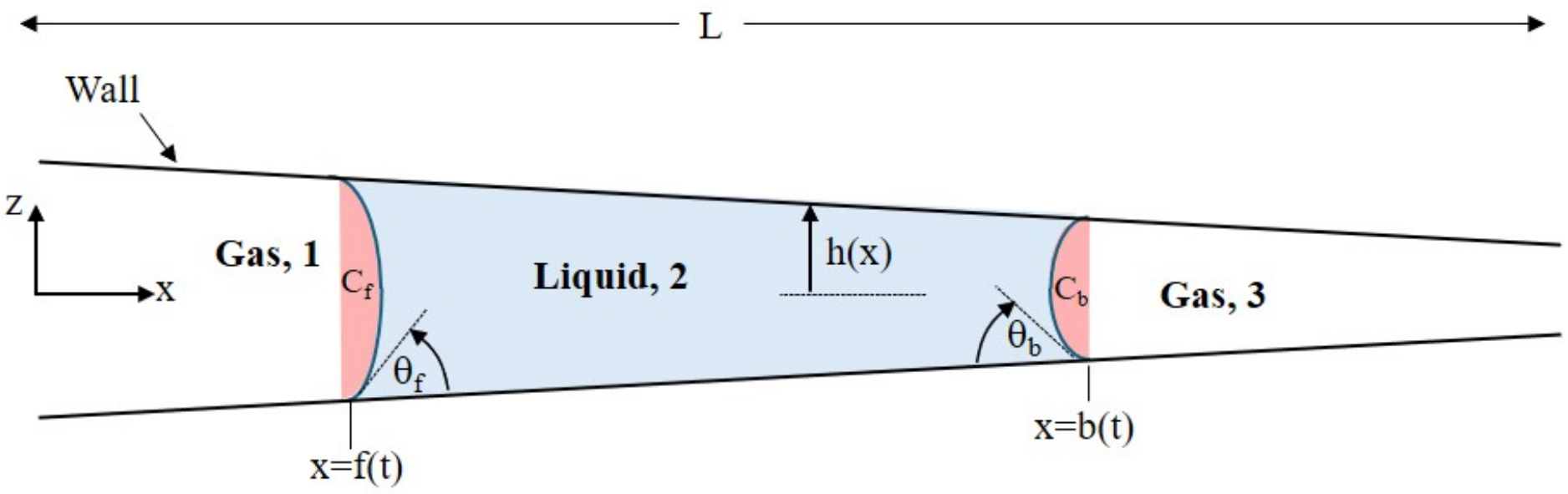

**FIG. S1-6:** Sectional view of the schematic along the line y=0 in Figure S1-5. We have drawn the figure for a 1D configuration where the drop extends widthwise to infinity in the $y$-direction oriented into the figure (not shown) with a constant cross section. As such, we define a back contact line location, $x = f(t)$, and a front contact line location, $x = b(t)$, with associated contact angles $\theta_f$ and $\theta_b$, respectively. The area $C(\theta)$ in Figures S1-2 and S1-5 is defined for the 1D configuration as $C_f = C(\theta_f)$ and $C_b = C(\theta_b)$. For the purposes of the 1D analysis we examine, we assume that the gases on both sides of the liquid are in contact with atmosphere at $x = 0$ and $x = L$. Note that we have labeled the gas and liquid zones with numbers that are used as subscripts for variables describing each region.

as:

$$\frac{\partial}{\partial x}\left(hD\frac{\partial w_{s1}}{\partial x}\right) = 0, \qquad 0 \leq x \leq f(t), \tag{S1.25a}$$

$$\frac{\partial}{\partial x}\left(hD\frac{\partial w_{s3}}{\partial x}\right) = 0, \qquad b(t) \leq x \leq L, \tag{S1.25b}$$

$$\frac{\partial}{\partial x}\left(\frac{h^3}{\mu}\frac{\partial p_2}{\partial x}\right) = 0, \qquad f(t) \leq x \leq b(t). \tag{S1.25c}$$

$$2hD\frac{\partial w_{s1}}{\partial x} - 2c_\ell\frac{h^3}{3\mu}\frac{\partial p_2}{\partial x} - 2c_\ell h\frac{df}{dt} = c_\ell\frac{dC_f}{dt} \qquad \text{at } x = f(t) \tag{S1.25d}$$

$$-2hD\frac{\partial w_{s3}}{\partial x} + 2c_\ell\frac{h^3}{3\mu}\frac{\partial p_2}{\partial x} + 2c_\ell h\frac{db}{dt} = c_\ell\frac{dC_b}{dt} \qquad \text{at } x = b(t) \tag{S1.25e}$$

We now simplify the system (S1.25) as follows. Eqns (S1.25a-c) can be integrated to yield

$$\frac{\partial w_{s1}}{\partial x} = \frac{E_1(t)}{h(x)}, \qquad 0 \leq x \leq f(t), \tag{S1.26a}$$

$$\frac{\partial w_{s3}}{\partial x} = \frac{E_3(t)}{h(x)}, \qquad b(t) \leq x \leq L, \tag{S1.26b}$$

$$\frac{\partial p_2}{\partial x} = \frac{E_2(t)}{h^3(x)}, \qquad f(t) \leq x \leq b(t). \tag{S1.26c}$$

where $E_1(t)$, $E_2(t)$ and $E_3(t)$ are unknown functions of $t$.

The boundary conditions are simplified and summarized as

@ $x = f(t)$

$$
\begin{aligned}
& p_2 = p_a - \frac{\sigma \cos(\theta_f + \psi)}{h}, \qquad \theta_f = \theta_A - \frac{1}{K_A}\frac{df}{dt} \\
& w_{s1} = w_s* = \frac{p*}{p_a} \\
& \frac{dC_f}{dt} = 2h \left( \frac{D}{c_\ell}\frac{\partial w_{s1}}{\partial x} - \frac{h^2}{3\mu}\frac{\partial p_2}{\partial x} - \frac{df}{dt} \right)
\end{aligned}
\tag{S1.26d}
$$

@ $x = b(t)$

$$
\begin{aligned}
& p_2 = p_a - \frac{\sigma \cos(\theta_b - \psi)}{h}, \qquad \theta_b = \theta_R + \frac{1}{K_R}\frac{db}{dt} \\
& w_{s3} = w_s* = \frac{p*}{p_a} \\
& \frac{dC_b}{dt} = 2h \left( -\frac{D}{c_\ell}\frac{\partial w_{s3}}{\partial x} + \frac{h^2}{3\mu}\frac{\partial p_2}{\partial x} + \frac{db}{dt} \right)
\end{aligned}
\tag{S1.26e}
$$

$$
@\ x = 0, w_{s1} = w_{s10}, \quad w_{s10} \leq w_s* \tag{S1.26f}
$$

$$
@\ x = L, w_{s3} = w_{s3L}, \quad w_{s3L} \leq w_s* \tag{S1.26g}
$$

where $C_f$ and $C_b$ are:

$$
C_f = h^2(f)\Lambda(\theta_f - \psi), \quad C_b = h^2(b)\Lambda(\theta_b + \psi), \tag{S1.26h}
$$

and

$$
\psi = \tan^{-1}\left(\frac{dh}{dx}\right) \tag{S1.26i}
$$

In writing (S1.26i), note that we have expressed $\psi$ as a positive quantity, but added a minus sign where needed to account for orientation of the normal relative to the contact line in equation (S1.21b). The function $\Lambda(\phi)$ is given in eqn (S1.22b).

We rewrite the above equations in the following form

$$E_1(t) \int_0^{f(t)} \frac{1}{h(\xi)} d\xi = w_s^* - w_{s10} \tag{S1.27a}$$

$$E_2(t) \int_{f(t)}^{b(t)} \frac{1}{h(\xi)^3} d\xi = \frac{\sigma \cos(\theta_f + \psi)}{h(f)} - \frac{\sigma \cos(\theta_b - \psi)}{h(b)} \tag{S1.27b}$$

$$E_3(t) \int_{b(t)}^{L} \frac{1}{h(\xi)} d\xi = w_{s3L} - w_s^* \tag{S1.27c}$$

$$\frac{df}{dt} = -V(\theta_f) \tag{S1.27d}$$

$$\frac{db}{dt} = V(\theta_b) \tag{S1.27e}$$

$$\frac{dC_f}{dt} = 2h(f(t)) \left( \frac{D}{c_\ell} \frac{\partial w_{s1}}{\partial x} - \frac{h^2(f(t))}{3\mu} \frac{\partial p_2}{\partial x} - \frac{df}{dt} \right) \tag{S1.27f}$$

$$\frac{dC_b}{dt} = 2h(b(t)) \left( -\frac{D}{c_\ell} \frac{\partial w_{s3}}{\partial x} + \frac{h^2(b(t))}{3\mu} \frac{\partial p_2}{\partial x} + \frac{db}{dt} \right) \tag{S1.27g}$$

with initial conditions

$$f(0) = f_0, \qquad b(0) = b_0, \qquad \theta_f(0) = \theta_{f0}, \qquad \theta_b(0) = \theta_{b0}. \tag{S1.27h}$$

The system (S1.27) is well-posed and provides seven equations in the seven unknown functions, $E_1(t)$, $E_2(t)$, $E_3(t)$, $f(t)$, $b(t)$, $\theta_f(t)$, $\theta_b(t)$.

To solve the above system, we compute the time derivative of the unknown functions $\theta_f$ and $\theta_b$. We have used the following to set up the system of ODE.

$$\frac{dC_f(\theta_f)}{dt} = 2h(f) \frac{dh(f)}{dt} \Lambda(\theta_f - \psi) + h^2(f) \frac{d\Lambda}{d\phi}(\theta_f - \psi) \frac{d\theta_f}{dt} \tag{S1.28a}$$

$$\frac{dC_b(\theta_b)}{dt} = 2h(b) \frac{dh(b)}{dt} \Lambda(\theta_b + \psi) + h^2(b) \frac{d\Lambda}{d\phi}(\theta_b + \psi) \frac{d\theta_b}{dt} \tag{S1.28b}$$

where the function $\Lambda$ is given in (S1.22b).

From (S1.27f) and (S1.27g), we have

$$\frac{d\theta_f}{dt} = \frac{2\left(\frac{D}{c_\ell}E_1 - \frac{1}{3\mu_s}E_2 - h(f)\frac{df}{dt} - h(f)\frac{dh(f)}{dt}\Lambda(\theta_f - \psi)\right)}{h^2(f)\frac{d\Lambda}{d\theta}(\theta_f - \psi)} \tag{S1.29a}$$

$$\frac{d\theta_b}{dt} = \frac{2\left(-\frac{D}{c_\ell}E_3 + \frac{1}{3\mu_s}E_2 + h(b)\frac{db}{dt} - h(b)\frac{dh(b)}{dt}\Lambda(\theta_b + \psi)\right)}{h^2(b)\frac{d\Lambda}{d\theta}(\theta_b + \psi)} \tag{S1.29b}$$

where $E_1$, $E_2$ and $E_3$ are computed as follows

$$E_1(t) = \frac{M(w_s^* - w_{s10})}{\log(h(f)/h(0))} \tag{S1.29c}$$

$$E_3(t) = \frac{M(w_{s30} - w_s^*)}{\log(h(L)/h(b))} \tag{S1.29d}$$

$$E_2(t) = \frac{\frac{\sigma\cos(\theta_f - \psi)}{h(f)} - \frac{\sigma\cos(\theta_b + \psi)}{h(b)}}{\frac{1}{2M}\left(\frac{1}{h(f)^2} - \frac{1}{h(b)^2}\right)} \tag{S1.29e}$$

Here $M = dh/dx$ is the constant slope in the top wall in Figure S1-6. Combining (S1.29) with (S1.27d,e) with initial conditions (S1.27h) yields 4 differential equations in $f$, $b$, $\theta_f$, and $\theta_b$. This system may be solved using a standard ODE solver.

The system (S1.29) is solved for two physical configurations depicted in schematics in Figure S1-7. The first case is where the gas phase in regions 1 and 3 are exposed to ambient, where $w_{s10}$ and $w_{s3L}$ are specified at $x = 0$ and $L$, respectively; these satisfy $w_{s10} < w_s^*$ and $w_{s3L} < w_s^*$ to assure diffusive flow out of the domain. The second configuration is where the gas phase in region 1 is exposed to ambient (the boundary condition at $x = 0$ is $w_{s1} = w_{s10}$), but region 3 has a barrier at $x = L$. In this case, the boundary condition at $x = L$ is replaced with $dw_{s3}/dx = 0$. According to (S1.26b), this indicates that $E_3(t) = 0$, or from (S1.26g) that $w_{s3L} = w_s^*$. This further implies that $w_{s3} = w_s^*$ for $b(t) \leq x \leq L$. Results for both of these 1D configurations are provided in Section S1-7 to follow.

# S1-7 1D Model Results

## S1-7.1 Comparative dynamics of open-sided and closed-sided cases

We now examine the time-dependent evolution of a 1D droplet in configurations shown in Figure S1-7. Here, we depict drop having a fixed initial length where both sides of the domain are open to ambient and where one side of the domain is closed. In Figure S1-7 the height of the domain increases with $x$; we refer to this configuration as “back canting”. The drop is placed so that the initial distance from both contact lines to the sides of the domain are the same in the gas phases. Figure S1-7a provides a comparison of contact line locations for open and closed sided configurations. Here, $x = f(t)$ and $x = b(t)$ are the time-dependent locations of the front and back contact lines, respectively. Note that in the closed side case (left side of Figure S1-7), evaporation can only occur from the front face as the enclosed gas phase near the barrier is saturated at $w_s^*$ (see comments at the end of section S1-6). As indicated in Figure S1-7a, that both interfaces are stationary at short times (note the logarithmic time scale in the figure); in this stationary regime, both interfaces change shape to accommodate evaporation ($\theta_f$ and $\theta_b$ decrease in the schematics of Figure S1-7) with pinned contact lines. Ultimately, at larger times, note that it is the *back* contact line ($x = b(t)$), not the front ($x = f(t)$), that ultimately moves. Similarly, when both sides are open to ambient (right side of Figure S1-7), only the back interface moves ($x = b(t)$), despite the fact that evaporation occurs at both sides of the drop. So, regardless of whether the domain is closed at one side or completely open, interface motion occurs at the wider gap, and the contact line remains pinned at the smaller one.

Figure S1-7b provides a plot of the pressure drop vs. time in the liquid between the front and the back interfaces. To understand the implications of these plots, note that the pressure within the liquid at each interface is governed by the Young-Laplace equation (S1.18) where the interface shapes across the gap are circular arcs. The right-hand side of equation (S1.27b) incorporates the influence of surface tension, $\sigma$, and is a mathematical expression of this pressure drop. The bottom line is that the pressure gradient induced by different interfacial curvatures induces flow according to equation (S1.2b). The nature of the pressure gradient is that it cannot change sign with location at any time (see equation S1.26c), so the pressure drop from one interface to the other dictates the direction of the pressure gradient and resulting fluid flow. If the pressure in the fluid at the front interface, $P_f$, is greater than that at the back interface, $P_b$, the fluid flow is in the positive $x$ direction of the schematic in Figure S1-7. Similarly, flow is in the negative $x$ direction if $P_b > P_f$. The pressure drop profiles for closed and open ended domains (Figures S1-7b) are similar, with the pressure gradient being negative — thus, flow moves from the back interface to the front. For the closed end case (left side), there is no evaporation into the gas at the back interface — only the front. Thus, for the front interface to stay stationary, fluid must flow from back to front to replenish fluid that is being lost to evaporation on the front side. We see that the same behavior occurs when both sides are open (the right side of Figure S1-7b) as only the back contact line moves despite evaporation from both sides. Referring back to figure S1-7a, we see that there is more motion of the back interface when both sides are open (compare left and right columns of the figure), however, owing to the increased rate of evaporation that occurs from both interfaces.

An additional piece of physics is required to understand the relative motions of the two interfaces and the conditions under which the contact line remains stationary or moves. The motion of the contact lines is governed by a relationship between contact angle, $\theta$, and speed, $V$; a schematic of this relationship is shown within the dashed box in Figure S1-7. As indicated, the speed of the contact line is zero for $\theta_R \leq \theta \leq \theta_A$, where $\theta_R$ and $\theta_A$ are the respective critical receding and advancing contact angles (see discussion in Section S1-4.3). It is only outside of this region that a contact line can move, and for evaporating systems, this corresponds to the receding contact line, i.e. $\theta < \theta_R$. As indicated in Figures S1-7c, the contact angles initially lie within the hysteresis region, the critical angle being 50 degrees as indicated by the dashed horizontal line in the figure. As evaporation occurs, the angles $\theta_f$ and $\theta_b$ decrease but still lie in the hysteresis region, accounting for the lack of contact line motion observed in Figure S1-7a. Eventually, the contact angle $\theta_b$ dips below the critical receding contact angle (see figure S1-7d), and the contact line at $x = b(t)$ moves; this motion persists for all time. The geometry of a canted surface dictates that contact angles in a gap with a larger opening will be smaller than those with a smaller opening, so the contact line motion occurs where the gap is larger.

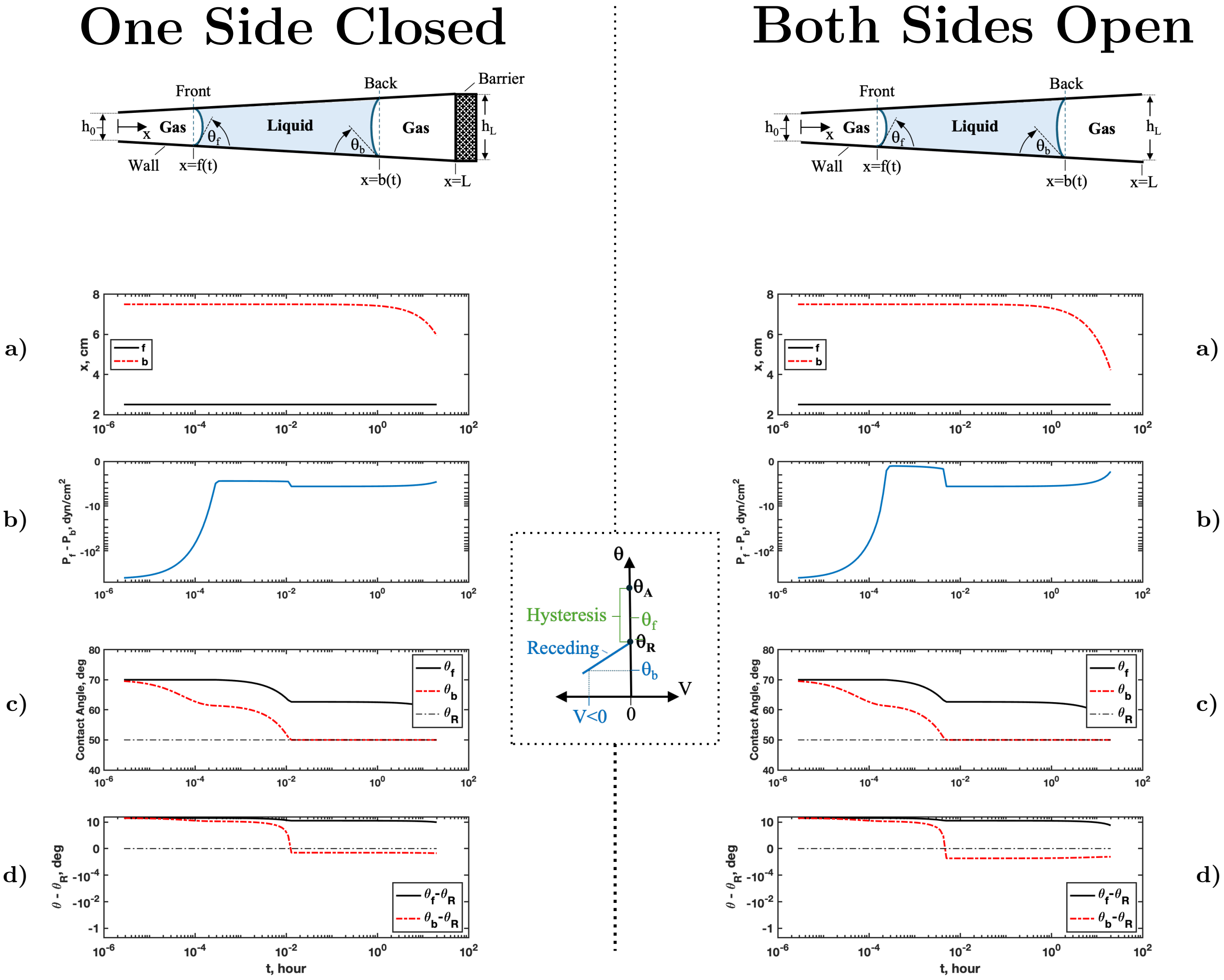

**FIG. S1-7:** Back Canting: Evaporating drop configurations comparing cases where both sides of the domain are open to ambient (right) with one side being closed (left), where the distance between the walls increases with $x$. The drop is placed so that the initial distance from both contact lines to the sides of the domain are the same in the gas phases. a) The back contact line eventually moves while the front interface remains stationary for all time. b) The pressure drop in the liquid, $P_f - P_b$, where $P_f$ and $P_b$ are the Laplace pressures (relative to atmosphere) in the fluid at the front and back interfaces given by $P_f$ and $P_b$, respectively. c) Contact angle at the front interface, $\theta_f$, the back interface, $\theta_b$, and the critical receding contact angle, $\theta_R$, below which a contact line can move. d) Deviation of $\theta_f$ and $\theta_b$ from the critical contact angle $\theta_R$. Here, the contact angle $\theta_f$ remains in the hysteresis region, and $\theta_b$ allows contact line motion. The inset schematic of the contact angle vs. speed curve shows the relative locations of $\theta_f$ and $\theta_b$ with respect to the contact angle curves and applies to both open and closed side cases. $h_0 = 0.01$, $h_L = 0.015$, $L = 10$, $f(0) = 2.5$, $b(0) = 7.5$ cm and $\theta_f(0) = 70^o$, $\theta_b(0) = 70^o$. All other physical parameters are provided in Table S1-1 in Section S1-9.

Figure S1-8 provides a comparison of contact line locations for open sided and closed sided configurations where the distance between the walls is constant (referred to as “no canting”). The drop is placed so that the initial distance from both contact lines to the sides of the domain are the same in the gas phases. In the closed end case (left side of Figure S1-8), evaporation can only occur from the front face as the enclosed gas phase near the barrier is saturated at $w_s^*$ (see comments at the end of section S1-6). Both contact lines remain stationary at short times (note the logarithmic time scale used in the figure); in this stationary regime, both interfaces change shape to accommodate evaporation ($\theta_f$ and $\theta_b$ decrease in the schematics of Figure S1-8) with pinned contact lines. Ultimately, at larger times both contact lines move. In the closed side case, the back interface moves much more slowly than the front, while when both sides are open, the interfaces recede symmetrically. So, regardless of whether the domain is open or closed at one of the sides, both contact lines move.

Figure S1-8b provides a a plot of the pressure drop vs. time within the liquid between the front and back interfaces. For the closed side case (left side), there is flow towards the front of the drop as evidenced by the negative pressure gradient to accommodate the evaporative flux from the front side. When both sides of the domain are open, there is no pressure drop in the fluid at all — evaporative demands are met solely by deformation of the interface and/or contact line motion with no internal flow required. As indicated in Figures S1-8c, the contact angles initially lie within the hysteresis region, the critical angle being 50 degrees as indicated by the dashed horizontal line in the figure. As evaporation occurs, the angles $\theta_f$ and $\theta_b$ decrease but still lie in the hysteresis region, accounting for the lack of contact line motion observed in Figure S1-8a. Eventually, both contact angles $\theta_f$ and $\theta_b$ dip below the critical receding contact angle (see figure S1-8d), and both contact lines move. This motion persists for all time. So, in summary, for a parallel wall geometry, motion of both contact lines is observed whether or not one side of the domain is closed; in the closed case, however, the contact line motion occurs predominantly at the front interface.

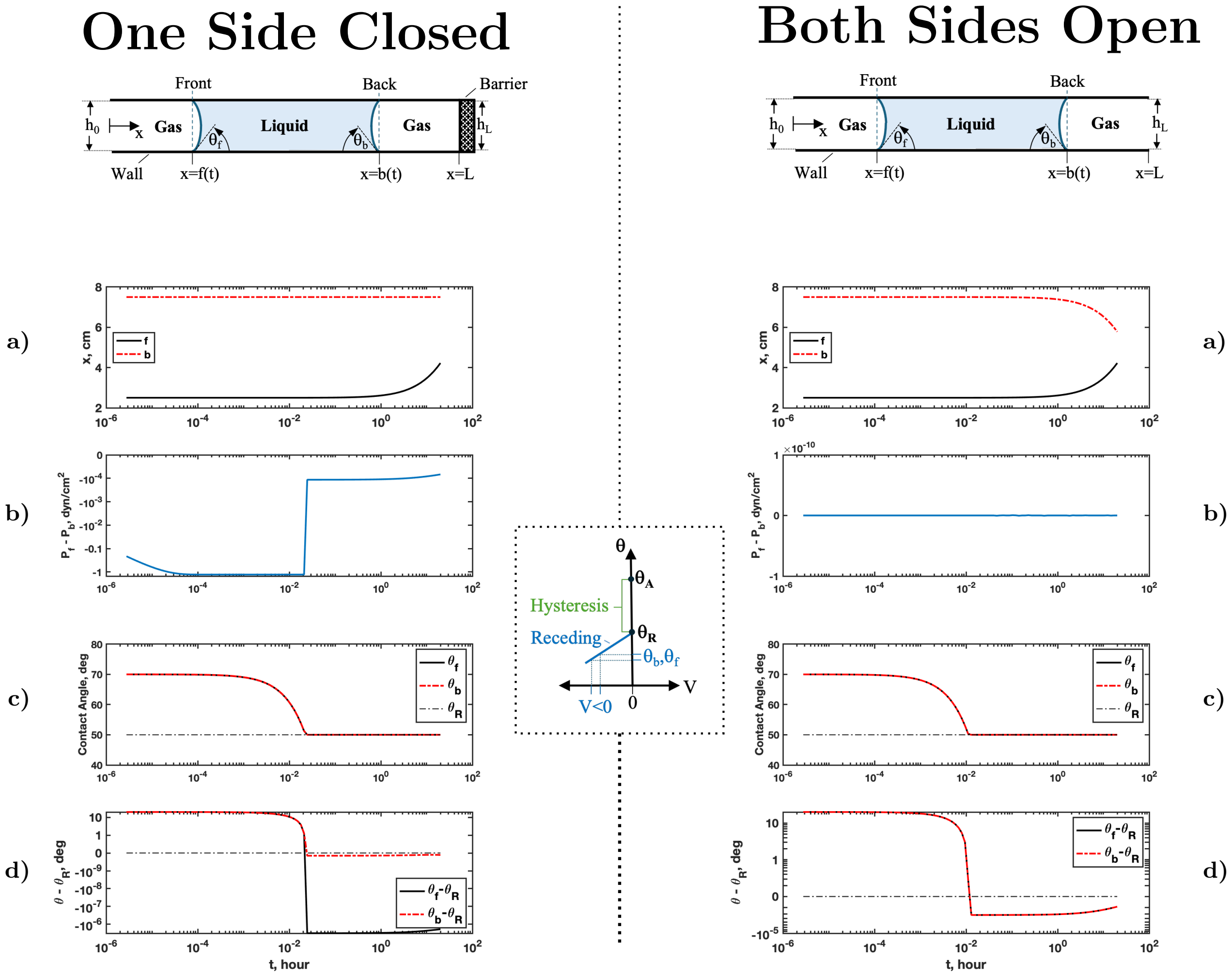

**FIG. S1-8:** No Canting: Evaporating drop configurations comparing cases where both sides of the domain are open to ambient (right) with one side being closed (left), where the distance between the walls is constant. The drop is placed so that the distance from both contact lines to the sides of the domain are the same in the gas phases. a) When the back side of the domain is closed, evaporation and contact line motion mostly occurs at the front side of the domain (there is a small amount contact line motion at the back interface — difficult to see on plot). When both sides of the domain are open, the contact lines recede symmetrically from both edges of the domain. b) The pressure drop in the liquid, $P_f - P_b$, where $P_f$ and $P_b$ are the Laplace pressures (relative to atmosphere) in the fluid at the front and back interfaces given by $P_f$ and $P_b$, respectively. For the case with both sides open, there is no pressure drop across the domain. When one side is closed, the pressure gradient is negative, indicating that there is fluid flow towards the front interface to meet evaporative demands. c) Contact angle at the front interface, $\theta_f$, the back interface, $\theta_b$, and the critical receding contact angle, $\theta_R$, below which a contact line can move. d) Deviation of $\theta_f$ and $\theta_b$ from the critical contact angle $\theta_R$. Both the front and the back contact angles lie along the receding curve, although the contact angle is smaller in the front than the back (i.e., faster recession at the front contact line). The inset schematic of the contact angle vs. speed curve show that both $\theta_f$ and $\theta_b$ lie along the receding curve regardless of whether one side of the domain is closed. $h_0 = 0.01$, $h_L = 0.01$, $L = 10$, $f(0) = 2.5$, $b(0) = 7.5$ cm and $\theta_f(0) = 70^o$, $\theta_b(0) = 70^o$. All other physical parameters are provided in Table S1-1 in Section S1-9.

Figure S1-9 provides a comparison of contact line locations for open sided and closed end cases where the distance between the walls increases with $x$; this configuration is referred to as “front canting”. The drop is placed so that the initial distance from both contact lines to the sides of the domain are the same in the gas phases. At short times, both contact lines remain stationary (note the logarithmic time scale used in the figure); in this stationary regime, both interfaces change shape to accommodate evaporation ($\theta_f$ and $\theta_b$ decrease in the schematics of Figure S1-9) with pinned contact lines. Ultimately, at larger times, note that it is the *front* contact line ($x = f(t)$), not the back ($x = b(t)$), that ultimately moves. Similarly, when both sides are open (right side of Figure S1-9), only the front contact line moves ($x = f(t)$), despite the fact that evaporation occurs at both sides of the drop. So, regardless of whether the domain is open or closed at two sides, contact line motion occurs at the wider gap, and the contact line remains pinned at the smaller one.

Figure S1-9b provides a a plot of the pressure drop vs. time within the liquid between the front and back interfaces. The pressure drop profiles for closed and open ended domains (Figures S1-9b) are similar, with the pressure difference being positive, indicating that flow moves from the front interface to the back. For the closed end case (left side), there is no evaporation into the gas at the back interface — only the front. Thus, for the back interface to remain stationary, fluid must move from the front interface to the back. We see that the same behavior occurs when both sides are open (the right side of Figure S1-7b) as only the front contact line moves despite evaporation from both sides. Referring back to figure S1-9a, it is evident that there is more motion of the the contact lines when both sides are open (compare left and right sides of the figure), however, owing to the increased rate of evaporation that now occurs from both interfaces.

As indicated in Figures S1-9c, the contact angles initially lie within the hysteresis region, the critical angle being 50 degrees as indicated by the dashed horizontal line in the figure. As evaporation occurs, the angles $\theta_f$ and $\theta_b$ decrease but still lie in the hysteresis region, accounting for the lack of contact line motion observed in Figure S1-9a. Eventually, the contact angle $\theta_f$ dips below the critical receding contact angle (see figure S1-7d), and the contact line at $x = b(t)$ remains in the hysteresis region. This motion persists for all time. The geometry of a canted surface dictates that contact angles in a gap with a larger opening will be smaller than those with a smaller opening, so the contact line motion occurs where the gap is larger. This is precisely what occurred in Figure S1-7 for back canting.

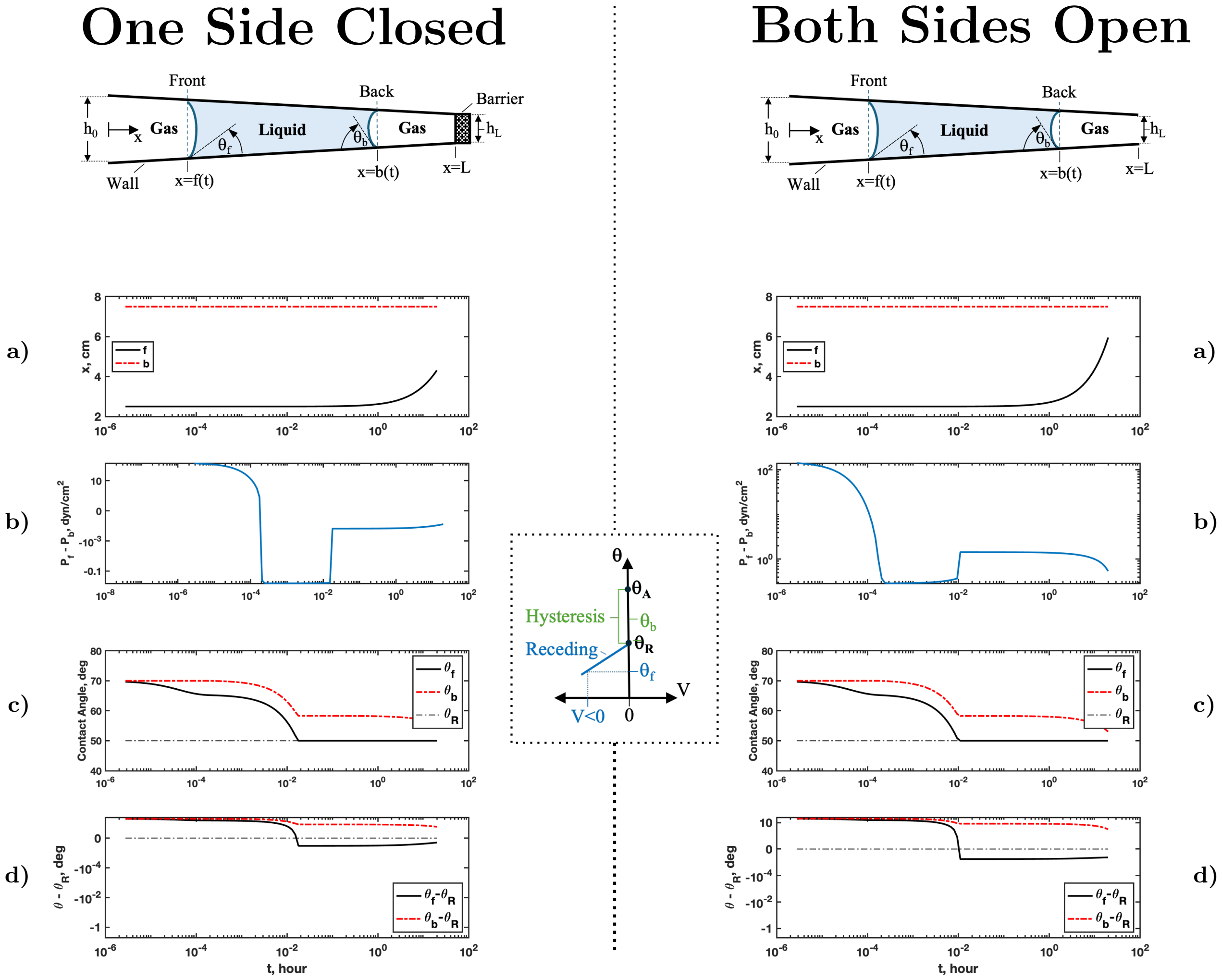

**FIG. S1-9:** Front Canting: Evaporating drop configurations comparing cases where both sides of the domain are open to ambient (right) with one side being closed (left), where the distance between the walls increases with $x$. The drop is placed so that the initial distance from both contact lines to the sides of the domain are the same in the gas phases. a) The front contact line eventually moves while the back contact line remains stationary for all time. b) The pressure drop in the liquid, $P_f - P_b$, where $P_f$ and $P_b$ are the Laplace pressures (relative to atmosphere) in the fluid at the front and back interfaces given by $P_f$ and $P_b$, respectively. c) Contact angle at the front interface, $\theta_f$, the back interface, $\theta_b$, and the critical receding contact angle, $\theta_R$, below which a contact line can move. d) Deviation of $\theta_r$ and $\theta_b$ from the critical contact angle $\theta_R$. Here, the contact angle $\theta_b$ remains in the hysteresis region, and $\theta_f$ allows contact line motion. The inset schematic of the contact angle vs. speed curve shows the relative locations of $\theta_f$ and $\theta_b$ with respect to the contact angle curves that applies to both open and closed side cases. $h_0 = 0.015$, $h_L = 0.01$, $L = 10$, $f(0) = 2.5$, $b(0) = 7.5$ cm and $\theta_f(0) = 70^o$, $\theta_b(0) = 70^o$. All other physical parameters are provided in Table S1-1 in Section S1-9.

Figure S1-10 provides a comparison of contact line locations for open sided cases where the distance between the walls is constant (no canting). This case was already considered in Figure S1-8 for symmetrical placement of the drop in the domain. Here we consider the effect of asymmetric placement for a drop of fixed length, where the initial location of the front interface is closer to the side at $x = 0$. For purposes of comparison, the symmetrical configuration results from Figure S1-8 are provided in Figure S1-10 as well. For both symmetric and asymmetric cases, evaporation can occur from both interfaces. At short times, both contact lines are stationary (note the logarithmic time scale used in the figure); in this stationary regime, both interfaces change shape to accommodate evaporation ($\theta_f$ and $\theta_b$ decrease in the schematics of Figure S1-8) with pinned contact lines. Ultimately, at larger times both interfaces move. However, in the asymmetric case there is faster contact line; this arises from the same motion from the front contact line as the diffusive gas flow is larger; this arises due to the same concentration difference at both sides of the gas but a smaller gas domain length in the front gas.

Figure S1-10b provides a a plot of the pressure drop vs. time within the liquid between the front and back interfaces. For the asymmetrical case (left side of figure), there is flow towards the front of the drop as evidenced by the negative pressure gradient to accommodate the increased evaporative flux from the front side. When both sides of the domain are open, there is no pressure drop in the fluid; all evaporative demands are met solely by deformation of the interface and/or contact line motion with no internal flow needed. As indicated in Figures S1-10c, contact angles initially lie within the hysteresis region, the critical angle being 50 degrees as indicated by the dashed horizontal line in the figure. As evaporation occurs, the angles $\theta_f$ and $\theta_b$ decrease but still lie in the hysteresis region, accounting for the lack of contact line motion observed in Figure S1-10a. Eventually, both contact angles $\theta_f$ and $\theta_b$ dip below the critical receding contact angle (see figure S1-10d), and both contact lines move. Consistent with Figure S1-10a for the symmetrical case, the front contact line moves more quickly, and thus its contact angle is smaller. This persists over the full time of contact line motion. So, in summary, for a parallel wall geometry, motion of both contact lines is observed whether or not the drop is symmetrically or asymmetrically placed. However, there is consistently larger motion on the side that is initially placed closer to the side of the domain.

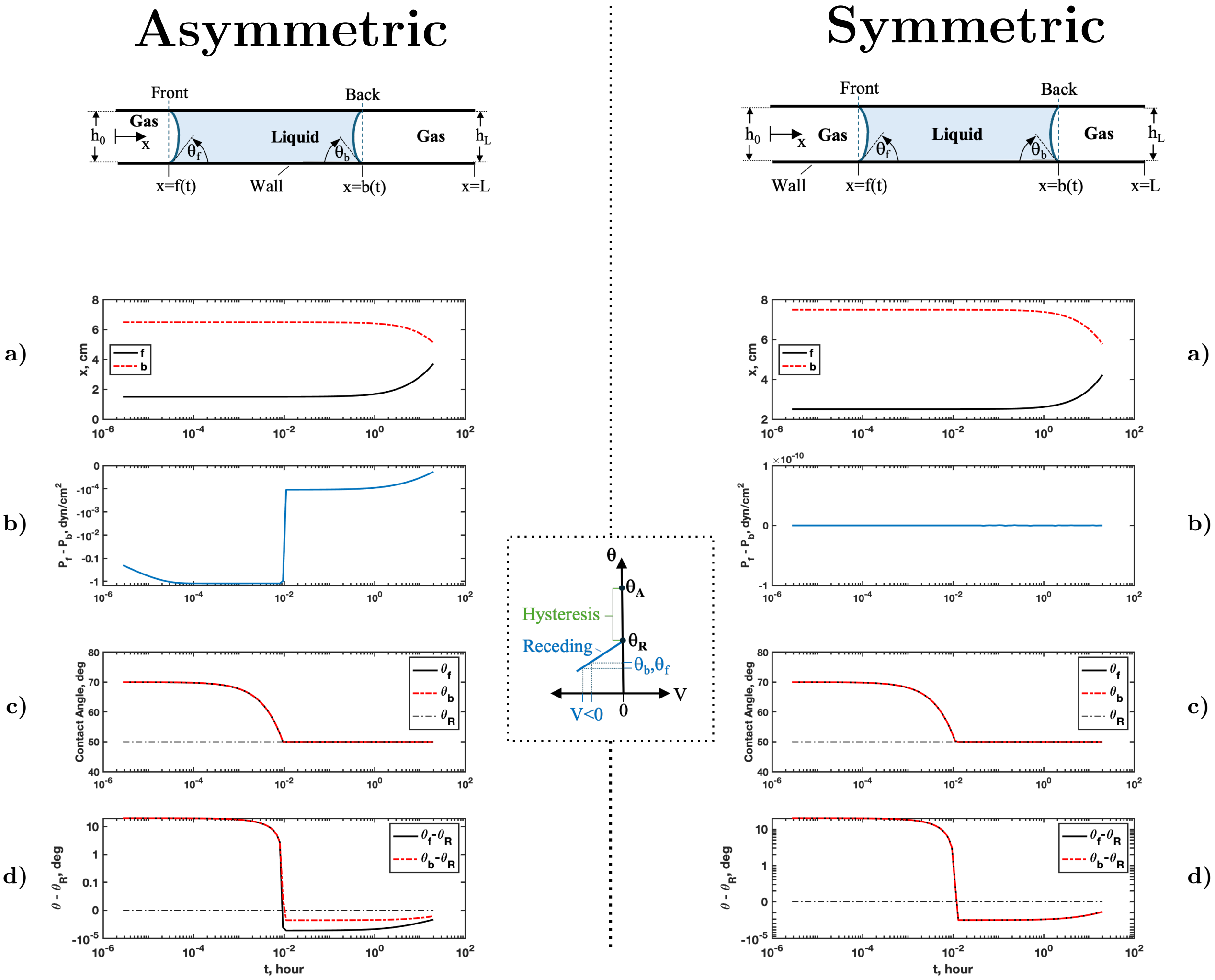

**FIG. S1-10:** No Canting: Asymmetric vs. Symmetric placement of drop. Evaporating drop configurations where both sides of the domain are open and the front drop contact line is closer to ambient than the back (asymmetrical drop placement). For ease of comparison, also shown is data for the symmetrical case in Figure S1-8. The length of the drop in the $x$-in the $x$-direction is identical. a) For the symmetrical case, both contact lines recede from both edges of the domain, but asymmetrically, with more recession at the front contact line. b) The pressure drop in the liquid, $P_f - P_b$, where $P_f$ and $P_b$ are the Laplace pressures (relative to atmosphere) in the fluid at the front and back interfaces given by $P_f$ and $P_b$, respectively. For the symmetrical case, there is no pressure drop across the domain, but the pressure gradient in the fluid is negative in the asymmetrical case. This indicates that there that there is fluid flow towards the front interface to meet evaporative demands. c) Contact angle at the front interface, $\theta_f$, the back interface, $\theta_b$, and the critical receding contact angle, $\theta_R$, below which a contact line can move. d) Deviation of $\theta_f$ and $\theta_b$ from the critical contact angle $\theta_R$. Both the front and the back contact angles lie along the receding curve, although the contact angle is smaller in the front than the back for an asymmetrical drop (i.e., front contact line recedes more quickly than the back); the symmetrical drop recedes symmetrically for all time. The inset schematic of the contact angle vs. speed curve show that both $\theta_f$ and $\theta_b$ lie along the receding curve regardless of asymmetrical or symmetrical drop placement. $h_0 = 0.01$, $h_L = 0.01$, $L = 10$, $f(0) = 1.5$, $b(0) = 6.5$ asymmetric case, $f(0) = 2.5$, $b(0) = 7.5$ symmetric case, and $\theta_f(0) = 70^o$, $\theta_b(0) = 70^o$. All other physical parameters are provided in Table S1-1 in Section S1-9.

### S1-7.2 Sensitivity of contact line motion to initial contact angles

The preceding results of Figures S1-7 to S1-10 in Section S1-7.1 corresponded to cases where the initial contact angles are identical with values $\theta_f = \theta_b = 70^o$. We now consider the effect of choosing different initial contact angles on contact line motion. Here, we consider configurations where both sides of the domain are open (see schematics in Figures S1-7 to S1-10), as we have found that the sensitivity to initial contact angle is similar for corresponding cases where one side of the domain is closed.

Figures S-11 to S-13 provide typical results showing the effect of different initial contact angles (part (b) of each figure) compared with those that are identical (part (a) of each figure). Note that the results in part (a) correspond to those provided previously in Figures S-7 to S-10. Regardless of whether the domain has back canting (Figure S1-11), no canting (Figure S1-12), or front canting (Figure S1-13), results are largely insensitive to their initial values, with contact angle and contact line dependences only different at short times. We have found a similar insensitivity for cases with one closed end. As an aside, we note that the rapid variation in contact angle and contact line motion at short time does lead to numerical stiffness in problem solution, requiring significant resolution at short times to resolve this motion. Most of the contact line motion that occurs over a longer time scale is quite gradual, as evidenced by the non-logarithmic plot of the same data, shown below the contact angle plots in Figures S-11 to S-13.

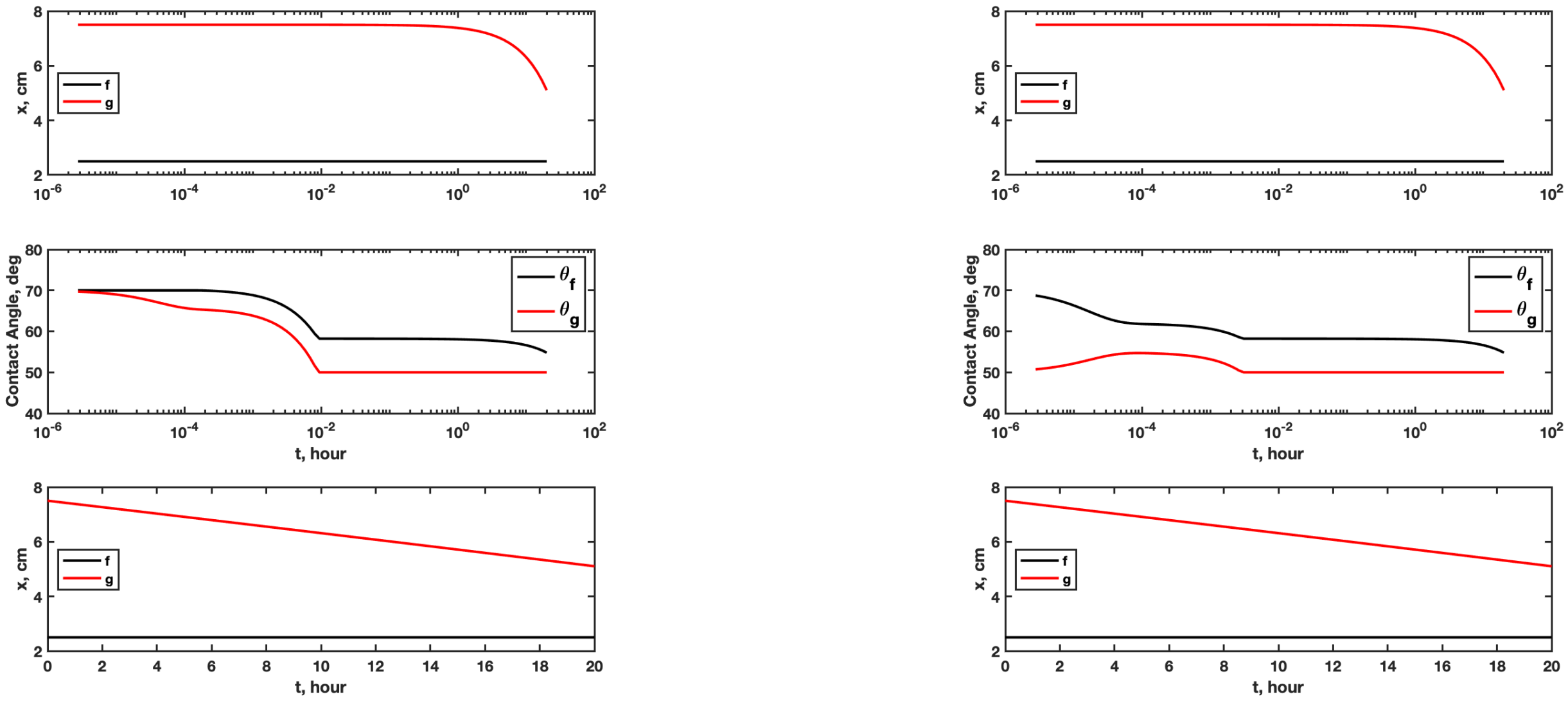

**FIG. S1-11:** Back Canting: Effect of initial contact angles on evaporating drops where both sides of the domain are open to ambient and the distance between the walls increases with $x$. The drop is placed so that the initial distance from both contact lines to the sides of the domain are the same in the gas phases. Note that the top plot that shows contact line locations is provided on a logarithmic time scale to correspond to that of the contact angle data. The bottom plot shows contact line locations on a non-logarithmic scale to show their gradual location change with time. a) Initial contact angles $\theta_f = 70^o, \theta_b = 50^o$. b) Comparative results from Figure S1-7 for initial contact angles $\theta_f = 70^o, \theta_b = 70^o$. $h_0 = 0.005$, $h_L = 0.01$, $L = 10$, $f(0) = 2.5$, $b(0) = 7.5$ in cm, $w_{s10} = w_{s3L} = 0$. All other physical parameters are provided in Table S1-1 in Section S1-9.

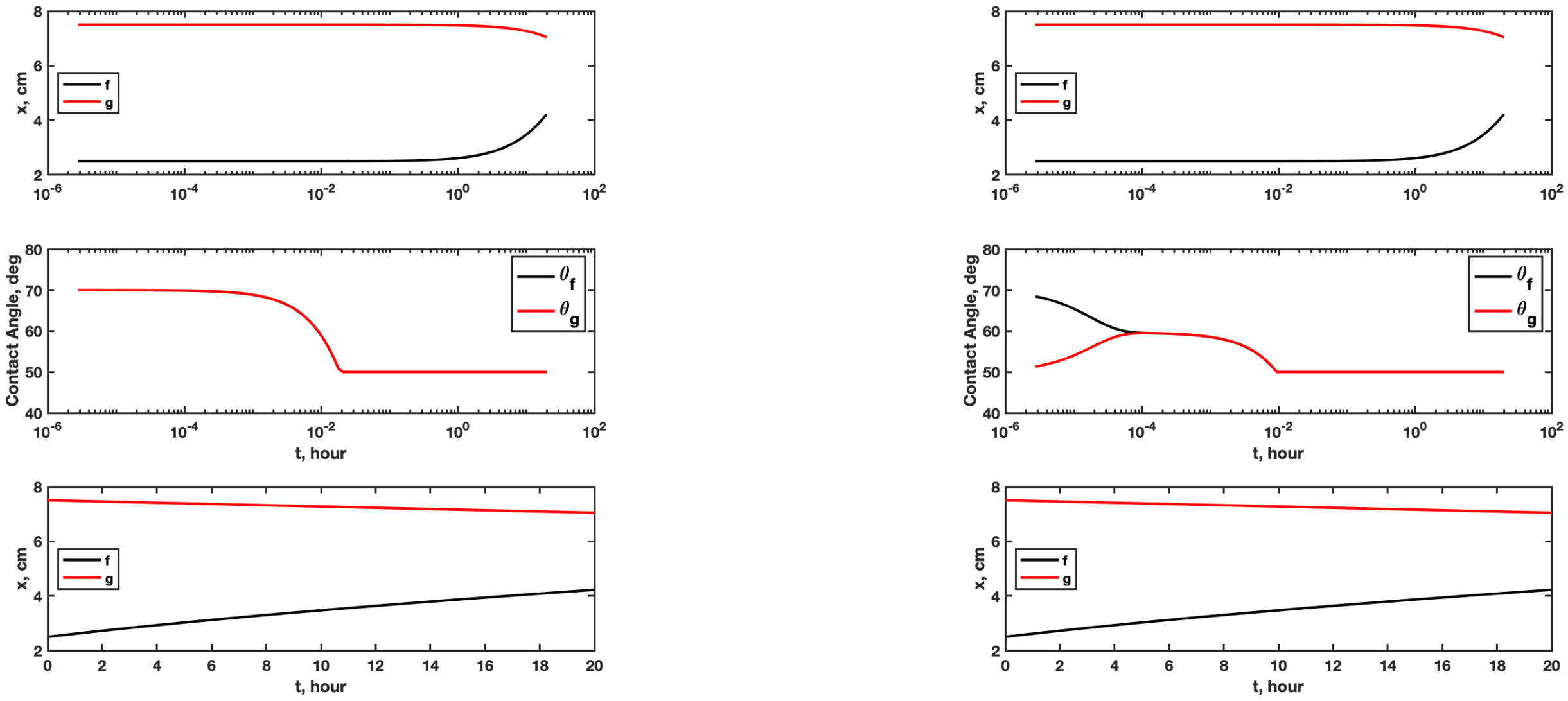

**FIG. S1-12:** No Canting: Effect of initial contact angles on evaporating drops where both sides of the domain are open to ambient and the walls are parallel. The drop is placed so that the initial distance from both contact lines to the sides of the domain are the same in the gas phases. Note that the top plot that shows contact line locations is provided on a logarithmic time scale to correspond to that of the contact angle data. The bottom plot showing contact line locations on a non-logarithmic scale to show their gradual location change with time. a) Initial contact angles $\theta_f = 70^o, \theta_b = 50^o$. b) Comparative results from Figure S1-8 for initial contact angles $\theta_f = 70^o, \theta_b = 70^o$. $h_0 = 0.01$, $h_L = 0.01$, $L = 10$, $f(0) = 2.5$, $b(0) = 7.5$ in cm, $w_{s10} = w_{s3L} = 0$. All other physical parameters are provided in Table S1-1 in Section S1-9.

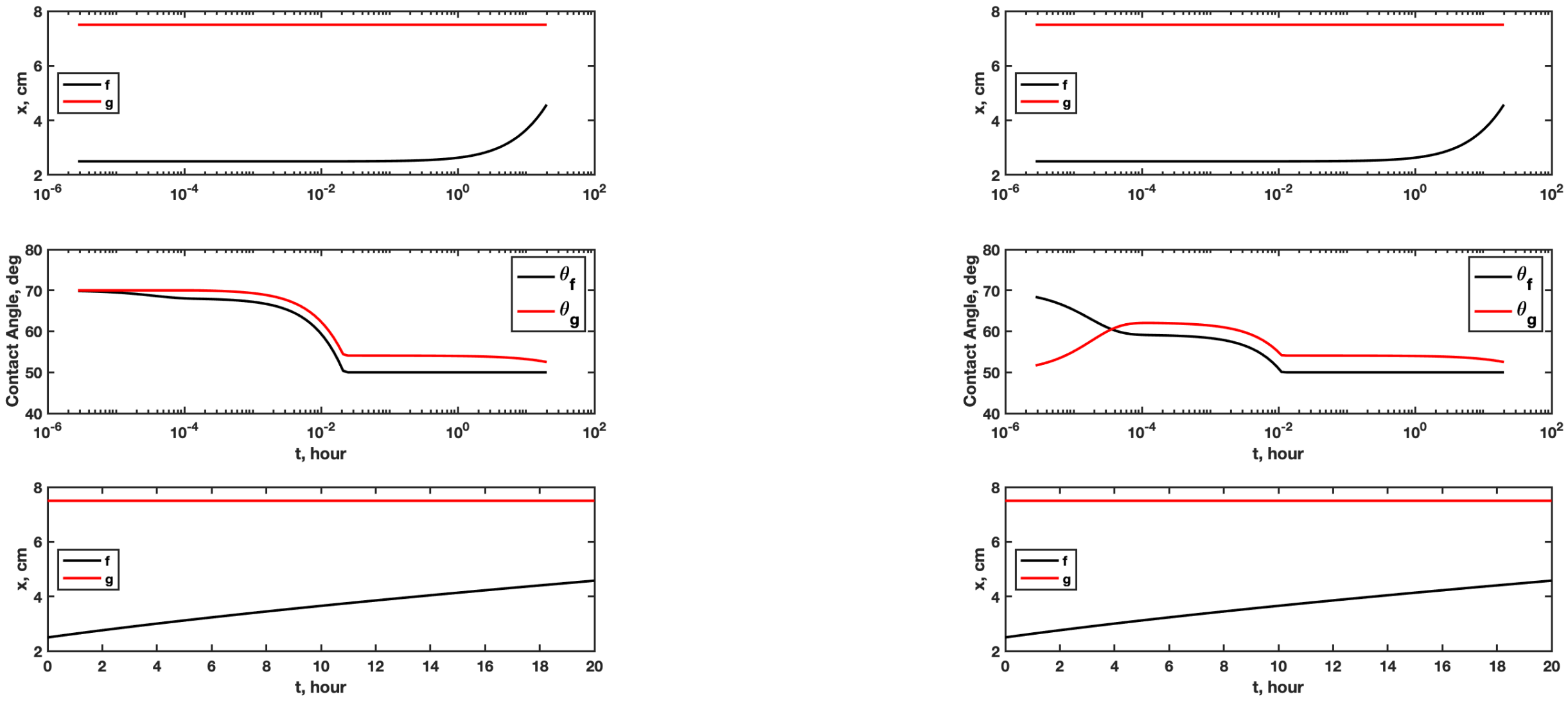

**FIG. S1-13:** Front Canting: Effect of initial contact angles on evaporating drops where both sides of the domain are open to ambient and the distance between the walls decreases with $x$. The drop is placed so that the initial distance from both contact lines to the sides of the domain are the same in the gas phases. Note that the top plot that shows contact line locations is provided on a logarithmic time scale to correspond to that of the contact angle data. The bottom plot shows contact line locations on a non-logarithmic scale to show their gradual location change with time. a) Initial contact angles $\theta_f = 70^o, \theta_b = 50^o$. b) Comparative results from Figure S1-9 for initial contact angles $\theta_f = 70^o, \theta_b = 70^o$. $h_0 = 0.015$, $h_L = 0.01$, $L = 10$, $f(0) = 2.5$, $b(0) = 7.5$ in cm, $w_{s10} = w_{s3L} = 0$. All other physical parameters are provided in Table S1-1 in Section S1-9.

## S1-7.3 Sensitivity of contact line motion to amount of canting

Results in Sections S1-7.1 and S1-7.2 demonstrate canting controls whether one contact line remains pinned while the other moves during evaporation. When there is no canting, however, there is contact line motion at both contact lines regardless of whether both sides of the domain are open to ambient or one is closed (refer to Figures S1-8 and S1-10). The cases where both sides are open when there is no canting leads to contact line motion at both interfaces (Figure S1-8). We now examine the amount of canting that is required to significantly affect the motion of the contact lines.

Figure S1-14 provides typical data quantifying contact line motion as a function of canting. Here, the magnitude of the distance both contact lines move from their initial locations are quantified over a 20 hour time interval (this is the time interval utilized in prior Figures S1-7 to S1-13). The height of the domain at $x = L$ is held fixed at $h_L = 0.01$, and the initial contact line locations are placed symmetrically from the domain sides. We systematically change the height at $x = 0$ from $h_0 = 0.005$ (back canting) to $h_0 = 0.015$ (front canting) in small steps, with increased resolution near $h_0 = 0.01$ (the parallel configuration). The plot symbols in Figure S1-14 indicate the specific heights examined, and Figure S-15 provides a magnified view for more resolution. Figure S-15 indicates that exceedingly small back and front canting induces contact line pinning at the smaller opening. A conservative guideline can be drawn from Figure S1-15 that encompasses both closed and open sided data. In particular, if $|h_0 - h_L|/h_0 \geq 0.005$ (or 0.5%), contact lines always move at the larger gap regardless of whether one of the domain ends is open or closed. As expected, there is more contact line motion when both ends of the domain are open, as there is more overall evaporation in such cases.

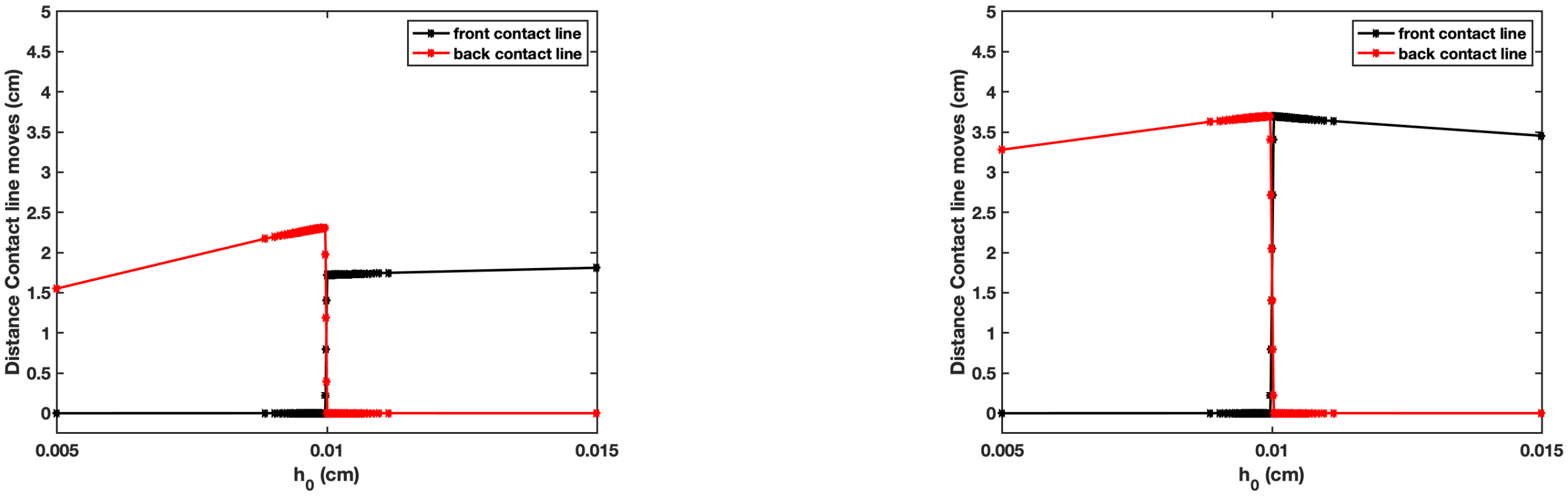

**FIG. S1-14:** Magnitude of the total distances the front and back contact lines have moved relative to their initial locations at time $t = t_{\text{final}}$. Here, the height $h_L$ is fixed while $h_0$ is varied (refer to schematics in Figures S1-7 to S1-9)). $t_{\text{final}} = 20$ hrs, $h_0 \in [0.005, 0.015]$, $h_L = 0.01$, $L = 10$, $f(0) = 2.5$, $b(0) = 7.5$, and $\theta_f(0) = 70^o$, $\theta_b(0) = 70^o$. All other physical parameters are provided in Table S1-1 in Section S1-9.

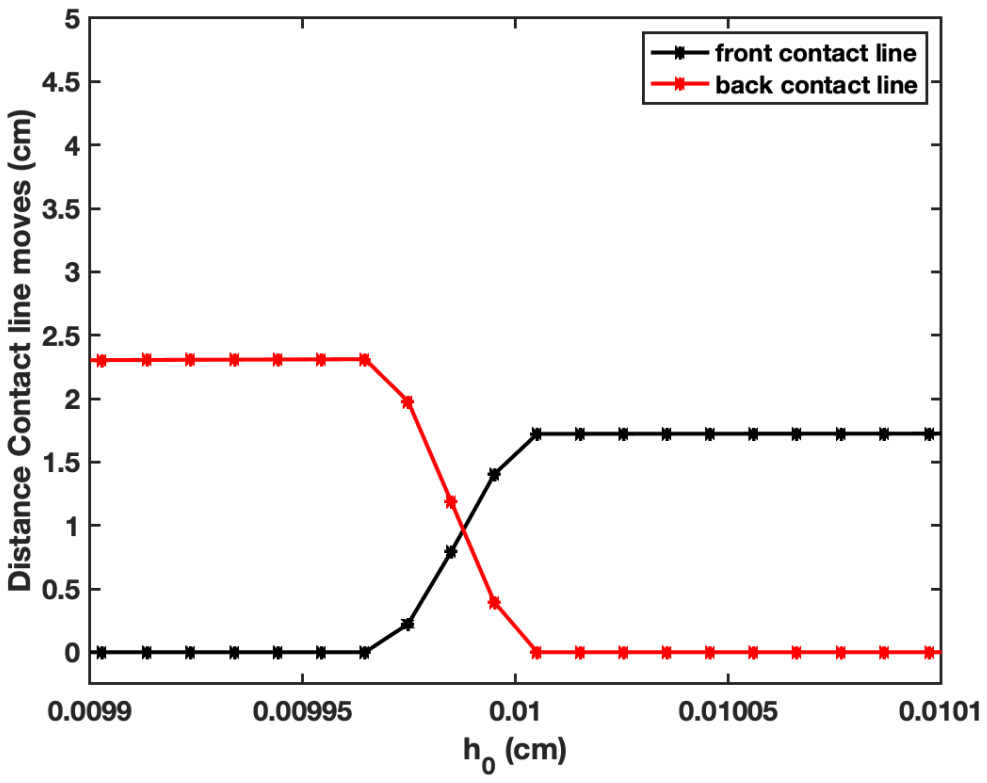

**(a)** The front is open and the back is closed.

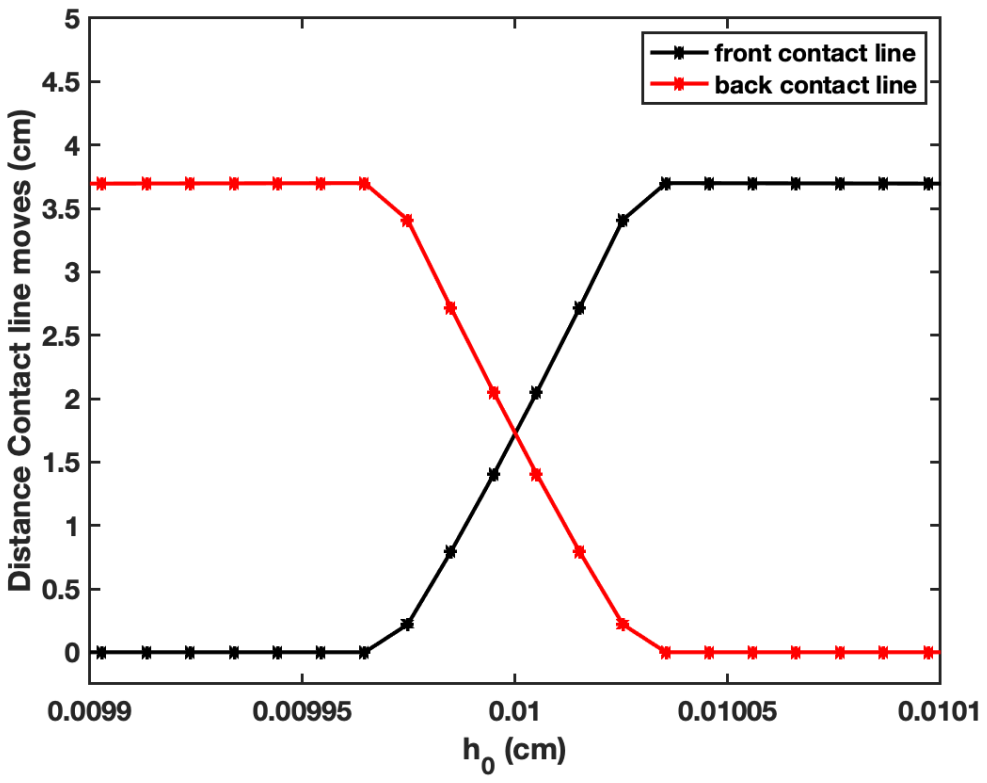

**(b)** Both the front and back are open.

**FIG. S1-15:** Data from Figure S1-14 plotted on a magnified scale for $h_0 \in [0.0099, 0.0101]$.

## S1-8 Overall Assessment of the Effect of Canting

In summary, 1D results from Section S1-7 indicate that even a small degree of canting controls the contact line motion. The contact line always recedes where the gap between the walls is larger and is stationary at the narrower gap. The stationary character, as well as the ability to recede, is imparted from the contact angle dependence of equation (S1.19) and Figure S1-3, and also shown schematically in Figures S1-7 to S1-10. The 1D model clearly demonstrates that contact line physics dominates the evolution of the drop shape during evaporation. The most tearing demonstration is when evaporation is shut off in the case of back canting due to a barrier (Figure S1-7); here, evaporation occurs from gas 1 to the ambient yet contact line motion occurs at the back interface located at $x = b(t)$.

The left most schematics in Figure S1-16 (sectional view) provide a qualitative summary of the 1D cases with a closed boundary, which have been shown to be largely independent of initial contact line locations and contact angles over long time scales associated with evaporation. We note that when we utilize U-shaped tape in the 3-D system as shown in the center- and right-hand top views in Figure S1-16 evaporation is restricted in the gas region to the right of the drop and adjacent to the barrier, and the drop evaporation occurs freely to the left of the drops. As such, the qualitative nature of the evaporative process is captured by the 1D model as evidenced by the agreement between experimental and 2D theoretical predictions for front and back canted geometries shown in Figure S1-16.

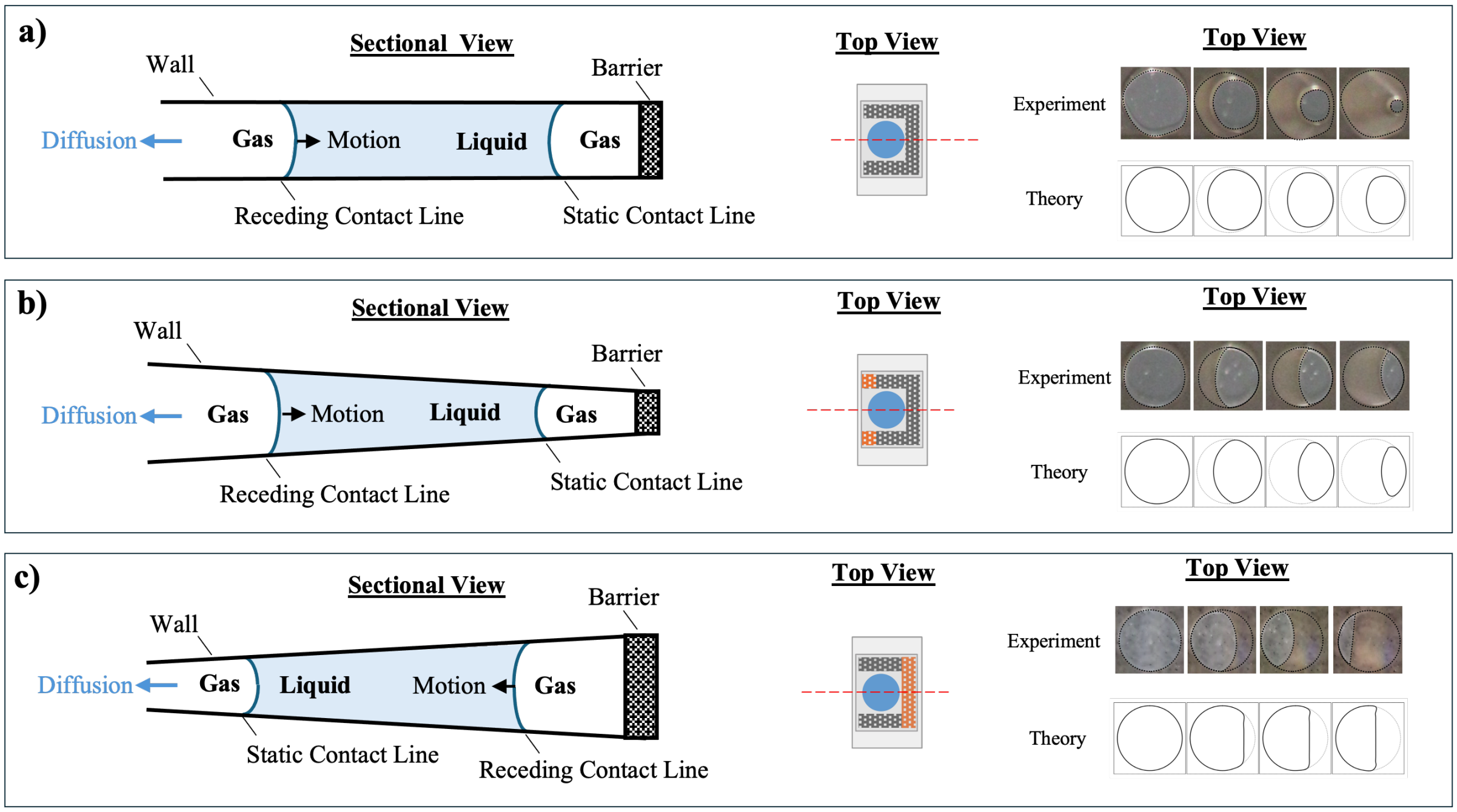

**FIG. S1-16:** Summary of interface motions imparted from the evaporation of solvent and its diffusion through the gas phase for a liquid droplet confined between two walls, showing schematics of sectional views (left) along the red dashed line in the top views (center) and a comparison of experimental/theoretical results (right). The barrier assures that the predominant amount of diffusive transport arises to the left in the figure as there is no obstruction in gas flow. a) Constant spacing between the walls (“no canting”). b) The wall spacing increases to the left (“front canting”). c) The wall spacing decreases to the left (“back canting”). In figure c), note that the interface motion occurs at the contact line near the barrier despite the predominant diffusion to the left. Thus, when walls are canted, the general conclusion is that the contact line moves at the larger opening and remains static at the smaller one. This behavior is confirmed experimentally for two-dimensional drops, and is also qualitatively consistent with predictions of the simplified one-dimensional model. The one-dimensional model is useful to build intuition about the complex interplay between contact line motion, gas phase diffusion, and fluid flow in the droplet.

# S1-9 Physical Parameters and Variables used in the model

Physical constants used to generate all 2D and 1D model results in this work are provided in Table S1-1 below. In the table $T$ is the temperature and $R$ is the gas constant.

**TABLE S1-1:** Physical Parameters and Symbols

| Parameters values | | |
|---|---|---|
| $\sigma$ = Surface tension | 27.1 | $g/s^2$ |
| $\mu$ = viscosity of the liquid | 0.537 | g/(cm·s) |
| $w^*$ = gas phase mole fraction of solvent at interface | 0.25 | |
| $D$ = diffusion coefficient of solvent in gas | $9 \times 10^{-2}$ | $cm^2/s$ |
| $c_\ell$ = concentration of liquid (pure solvent) | $1.15 \times 10^{-2}$ | $mol/cm^3$ |
| $c_g$ = max. concentration of solvent in gas phase ($P^*(T)/RT$ ) | $4.46 \times 10^{-5}$ | $mol/cm^3$ |
| $\theta_A$ = advancing contact angle | 70 | degree |
| $\theta_R$ = receding contact angle | 50 | degree |
| $K_A$ = advancing contact angle slope | 50.47 | cm/(s·rad) |
| $K_R$ =receding contact angle slope | 50.47 | cm/(s·rad) |

In our modeling, we have assumed that the dispersed solids do not affect the fluid properties. Thus, Table S1-1 provides the physical properties of pure chloroform (surface tension, viscosity, gas phase mol fraction of solvent at interface from equation (S1.15)) used in our simulations. Experimental measurements validate this assumption in all but viscosity, which does vary with concentration (see Supplemental Material SI-4, section SI4-10). Additional testing indicates that variations in viscosity over the range examined (a factor of 2-3) has a limited effect on drying results; this translates to a slightly different skew angle, $\alpha$, with little change in patterning. Experimental measurements of chirality as a function of concentration (and thus viscosity) corroborate these results up ~25 mg/ml (Supplemental Material SI-4, section SI4-16), after which the band alignment of the films degrades and the assumption that solids no longer influence the fluid properties is no longer valid.

---

# Supplemental Material 2
# Fiber Orientation Kinetics

## S2-1 Introductory Comments and Background

The origin of the angle, $\alpha$, between solid bands and the wetting line for a droplet (Figures 1E and 3A of main text) and in blade coating (Figures 4B of main text) is now considered. The angle arises from the interaction between the fiber and the evaporative liquid flow in the vicinity of the contact line; this, in turn, is largely affected by shape of the contact line itself. In blade coating, the contact line shape is set by the orientation of the blade and the motion of the substrate. For droplet evaporation, the shape of the contact line is set by the complex evaporative process described in Supplemental Material S1.

The equation governing fiber orientation in a shear flow is a limiting case of a more general framework for ellipsoidal particles. Let $\boldsymbol{p}$ be the orientation unit vector pointing along the main axis of ellipsoid. The evolution of $\boldsymbol{p}$ is governed by Jeffery's equation [1] as

$$\frac{d\boldsymbol{p}}{dt} = \boldsymbol{W} \cdot \boldsymbol{p} + \lambda(\boldsymbol{D} \cdot \boldsymbol{p} - (\boldsymbol{p} \cdot \boldsymbol{D} \cdot \boldsymbol{p})\boldsymbol{p}), \tag{S2.1a}$$

where

$$\lambda = \frac{r^2 - 1}{r^2 + 1}, \tag{S2.1b}$$

with $r$ being the ratio of the major to minor axis lengths. In (S2.1), $\boldsymbol{D}$ and $\boldsymbol{W}$ are the rate of deformation and vorticity tensors expressed in terms of external fluid velocity, $\boldsymbol{u}$, as

$$\boldsymbol{D} = \frac{1}{2} \left( \nabla \boldsymbol{u} + (\nabla \boldsymbol{u})^T \right), \qquad \boldsymbol{W} = \frac{1}{2} \left( \nabla \boldsymbol{u} - (\nabla \boldsymbol{u})^T \right). \tag{S2.1c}$$

As written, Jeffery's equation (S2.1) assumes that the trajectory of a particle center of mass is identical to that of the underlying fluid points themselves i.e., they translate along flow streamlines at the local fluid speed. Equation (S2.1) is the starting point for the analysis of fiber orientation for blade coating and droplet evaporation provided respectively in Sections S2-2 and S2-3 in what follows.

## S2-2 Angle Between Wetting Line and Solid Bands: Blade Coating

A fiber can be viewed as a limiting case of a long spheroid corresponding to $r \gg 1$ in (S2.1b); this yields $\lambda = 1$ in Jefferey's equation (S2.1a). We assume that the local film thickness in the thinning meniscus between the blade and the substrate in the $z$-direction (Figure S2-1a) has a small slope and thus the fiber dynamics may be approximated as occurring in $x$-$y$ plane in Figure S2-1. Thus, we utilize the average fluid velocities in the $x$ and $y$ directions, denoted respectively as $u_x$ and $u_y$, as being being equivalent the center of mass of the fibers. In this approximation, each fiber has an angle, $\psi$, with respect to the $x$ axis (see Figure S2-1b), and Jefferey's equation is written as

$$\frac{d\psi}{dt} = \frac{1}{2}\left[\left(\frac{\partial u_y}{\partial x} - \frac{\partial u_x}{\partial y}\right) + \sin(2\psi)\left(\frac{\partial u_x}{\partial x} - \frac{\partial u_y}{\partial y}\right) - \cos(2\psi)\left(\frac{\partial u_y}{\partial x} + \frac{\partial u_x}{\partial y}\right)\right] \tag{S2.2}$$

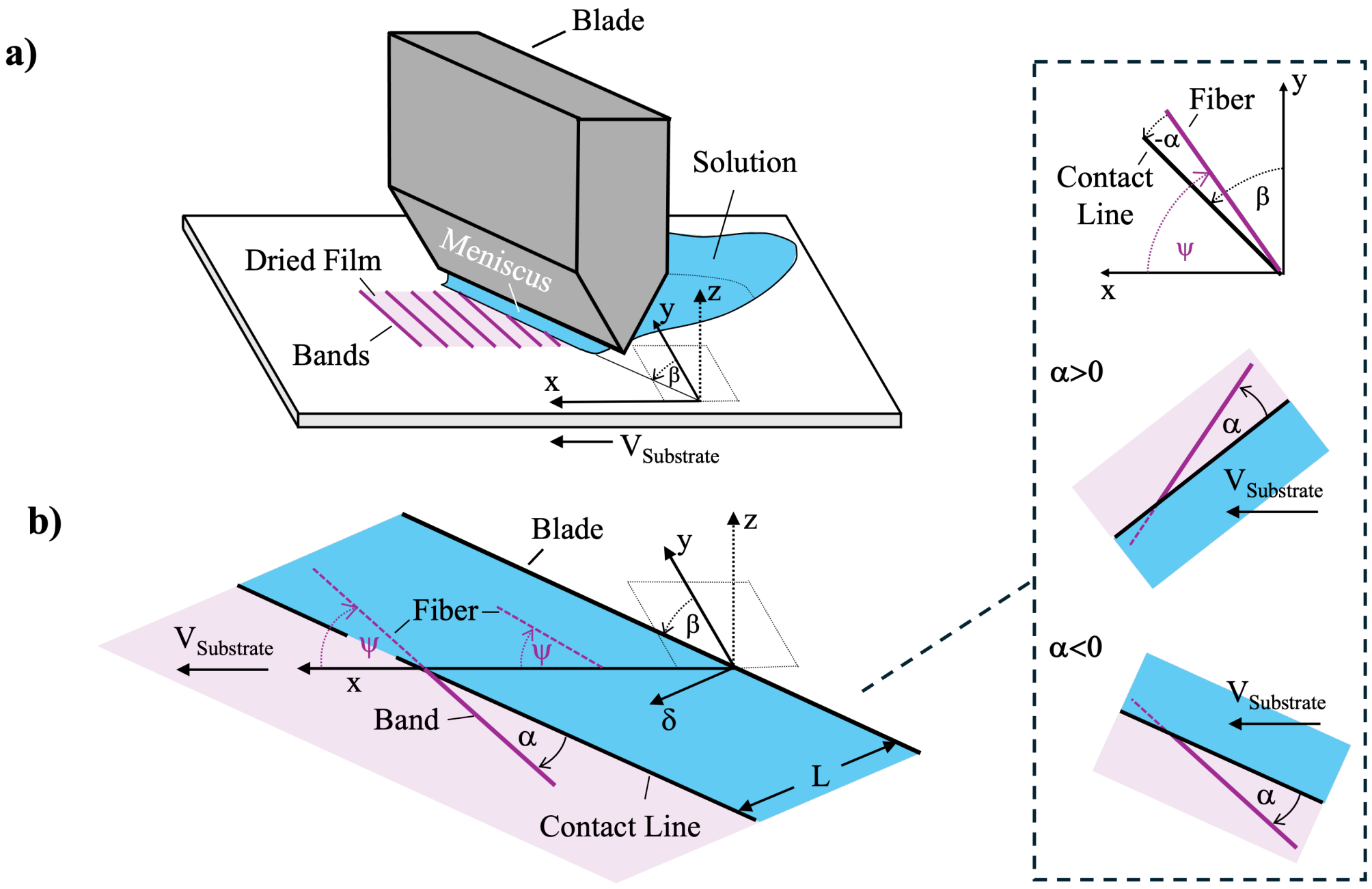

FIG. S2-1: Schematic showing geometry of blade coating process with relevant geometrical parameters. The blade is oriented at an angle $\beta$ with respect to the direction of the substrate motion. An $x$-$y$ coordinate system is oriented along the solid with the $x$-direction oriented in the direction of substrate motion. All angles are positive as shown. a) Perspective view of the blade coating process showing the solution as well as the deposited bands in the dried film. b) View of the geometry in the $x$-$y$ plane, showing the angle $\alpha$ between the contact line and solid band in the dried film. Also indicated is the angle of the fiber in solution relative to the direction of substrate motion, $\psi$. The contact line is assumed to lie a constant distance $L$ from the blade. As seen from the the geometry in the dashed inset, the deposited fibers satisfy $\psi = \pi/2 - \alpha - \beta$ at $x = L$. Also shown in the inset is the sign convention for $\alpha$ which is measured relative to the contact line, which is distinguished by clockwise rotation ($\alpha > 0$) and counterclockwise rotation ($\alpha < 0$).

Let $\delta$ be the perpendicular distance from the blade towards the contact line, where $\delta = 0$ under the blade and $\delta = L$ at the contact line and characterize the local orientation of the blade by the angle, $\beta$, as indicated in Figure S2-1. We assume that the velocity of liquid in the meniscus is only a function of distance from the wetting line and is thus expressed as $v(\delta)$; we thus assume that the average velocity along the blade it expressed everywhere as $V_{\text{substrate}} \sin(\beta)$. With these choices, we can express the Eulerian velocity, $\vec{u}$, as

$$\vec{u} = [u_x, u_y] = v(\delta)[\cos(\beta), -\sin(\beta)] + V_{\text{substrate}} \sin(\beta)[\sin(\beta), \cos(\beta)]. \tag{S2.3}$$

Note that the second term of (S2.3) is a constant velocity field independent of $\delta$.

We now proceed to apply Jeffery's equation (S2.2) to the current geometry, which requires partial derivatives of $u_x$ and $u_y$ with respect to $x$ and $y$. We write

$$\frac{\partial u_x}{\partial x} = \frac{\partial}{\partial x}(v(\delta)\cos(\beta)) = \cos(\beta)\frac{dv}{d\delta}\frac{\partial \delta}{\partial x}. \tag{S2.4}$$

From differential geometry, we have

$$\frac{\partial \delta}{\partial x} = \cos(\beta) \qquad \text{and} \qquad \frac{\partial \delta}{\partial y} = -\sin(\beta). \tag{S2.5}$$

Inserting (S2.5) into (S2.4), we obtain

$$\frac{\partial u_x}{\partial x} = \cos^2(\beta)\frac{dv}{d\delta}, \tag{S2.6}$$

and similarly derive

$$\frac{\partial u_y}{\partial y} = \sin^2(\beta)\frac{dv}{d\delta} \quad \text{and} \quad \frac{\partial u_x}{\partial y} = \frac{\partial u_y}{\partial x} = -\cos(\beta)\sin(\beta)\frac{dv}{d\delta}. \tag{S2.7}$$

Using (S2.6) and (S2.7) in Jeffery's equation (S2.2), the first term of the right hand side inside the square bracket is zero. The second term inside the square bracket of Jeffery's equation reduces to

$$\sin(2\psi)\left(\frac{\partial u_x}{\partial x} - \frac{\partial u_y}{\partial y}\right) = \frac{dv}{d\delta}\sin(2\psi)(\cos^2(\beta) - \sin^2(\beta)) = \frac{dv}{d\delta}\sin(2\psi)\cos(2\beta), \tag{S2.8}$$

and the third term of (S2.2) is

$$-\cos(2\psi)\left(\frac{\partial u_y}{\partial x} + \frac{\partial u_x}{\partial y}\right) = \frac{dv}{d\delta}\cos(2\psi)(2\sin(\beta)\cos(\beta)) = \frac{dv}{d\delta}\cos(2\psi)\sin(2\beta). \tag{S2.9}$$

Using (S2.8) and (S2.9), Jeffery's equation (S2.2) reduces to

$$\frac{d\psi}{dt} = \frac{1}{2}\frac{dv}{d\delta}\sin(2(\psi + \beta)). \tag{S2.10}$$

Equation (S2.10) describes the orientation of a fiber axis under the fluid flow at any distance $\delta$ from the wetting line, where its center of mass has speed $v$ at a given location $\delta$.

We integrate equation (S2.10) from $\delta = 0$ (the blade location) to $\delta = L$ (the location of the contact line) to obtain

$$\int\limits_{\psi_0}^{\psi_L} \frac{d\psi}{\sin(2(\psi + \beta))} = \frac{1}{2}\int\limits_{0}^{L} \frac{dv(\delta)}{d\delta}dt, \tag{S2.11a}$$

where, $\psi_0$ and $\psi_L$ are the fiber axis orientation angles at the blade ($\delta = 0$) and the contact line ($\delta = L$), respectively. At this point, we note that $v(\delta)$ in (S2.11a) is an Eulerian velocity of the fluid and is a steady quantity. To perform the integration of the velocity gradient on the right hand side of (S2.11a), we utilize Lagrangian coordinates where the $\delta$-coordinate of the trajectory of the fiber center is parameterized as

$$\delta = R(t; X), \tag{S2.11b}$$

where $X$ is the initial $\delta$ location of a given fiber and $R(0; X) = X$. As written, $X$ is a parameter that labels a specific fiber center of mass so all of them can be tracked by varying $X$. We furthermore can write its inverse $r(t, \delta)$, as

$$X = r(\delta, t). \tag{S2.11c}$$

We can thus express the steady-state Eulerian average velocity, $v(\delta)$ in terms of its Lagrangian counterpart, $V$, as

$$v(\delta) = v(R(t; X)) = V(R(t; X)) = \frac{dR}{dt}, \tag{S2.11d}$$

and write

$$\frac{dV(t; X)}{dt} = \frac{dv(R(t; X))}{dt} = \frac{dv(R(t; X))}{dR} \frac{dR}{dt} = \frac{dv}{d\delta} V(t; X). \tag{S2.11e}$$

Thus, the total differentials in (S2.11e) may be rewritten as

$$\frac{dv}{d\delta} dt = \frac{dV}{V}. \tag{S2.11f}$$

We substitute (S2.11f) into the right-hand integral in (S2.11a) and integrate both sides to obtain

$$\frac{1}{2} \left( \ln(\tan(\psi_L + \beta)) - \ln(\tan(\psi_0 + \beta)) \right) = \frac{1}{2} \ln \left( \frac{v(L)}{v(0)} \right). \tag{S2.12}$$

Here we have used (S2.11d) to switch $V$ back to $v$, since the Lagrangian velocities $V$ at the locations $\delta = 0$ and $\delta = L$ are identical to the Eulerian values there by construction. Eq. (S2.12) is simplified as

$$\frac{\tan(\psi_L + \beta)}{\tan(\psi_0 + \beta)} = \frac{v(L)}{v(0)}. \tag{S2.13}$$

Equation (S2.13) provides a relationship between the fiber orientation underneath the blade to that at the contact line. Using the geometry in the inset shown in Figure S2-1b, we see that $\psi_L = \pi/2 - \beta - \alpha$ at the contact line ($x = L$), where $\alpha$ is the angle between the blade and the fiber. Substituting the value of $\psi_L$, equation (S2.13) becomes

$$\frac{\tan(\pi/2 + \alpha)}{\tan(\psi_0 - \beta)} = \frac{v(L)}{v(0)}. \tag{S2.14}$$

Equation (S2.14) indicates that the angle $\alpha$, then, is a function of the velocity $v(L)/v(0)$ and the orientation of the fibers at the location of the blade, $\psi_0$.

The ratio $v(L)/v(0)$ can be estimated by considering the meniscus region of Figure S2-1 as shown in the detailled view of Figure S2-2. Here, an interface located at $z = h(\delta)$ thins from the blade to the substrate as the film evaporates and is convected by a substrate moving at speed $V_{\text{substrate}} \cos(\beta)$. It is assumed that the velocity of evaporation is the same everywhere along the interface and expressed as $V_{\text{Evap}}\hat{n}$, where $\hat{n}$ is the normal to the interface. The action of the substrate pulls liquid towards the blade with height $h_0$, and the blade-substrate combination yields a component of fluid velocity normal to the blade in the direction $\delta$ with a corresponding volumetric flow rate per unit width, $q$. We assume that the slope of the interface is small, i.e. $dh/d\delta \ll 1$, and use equations of lubrication to describe the flow. Although we could provide a full set of equations here to predict the meniscus shape and flow field, the low capillary regime yields a meniscus shape that is nearly circular across the domain [2]. We will assume that the interface shape is essentially circular in what follows; for small slopes, a circular interface shape can be approximated as parabolic, and we can write

$$h = h_0 \left(1 - \frac{\delta}{L}\right)^2. \tag{S2.15}$$

Equation (S2.15) assures that the interface meets the blade at height $h_0$ and that the film is completely evaporated at $\delta = L$, i.e. $h = 0$ there.

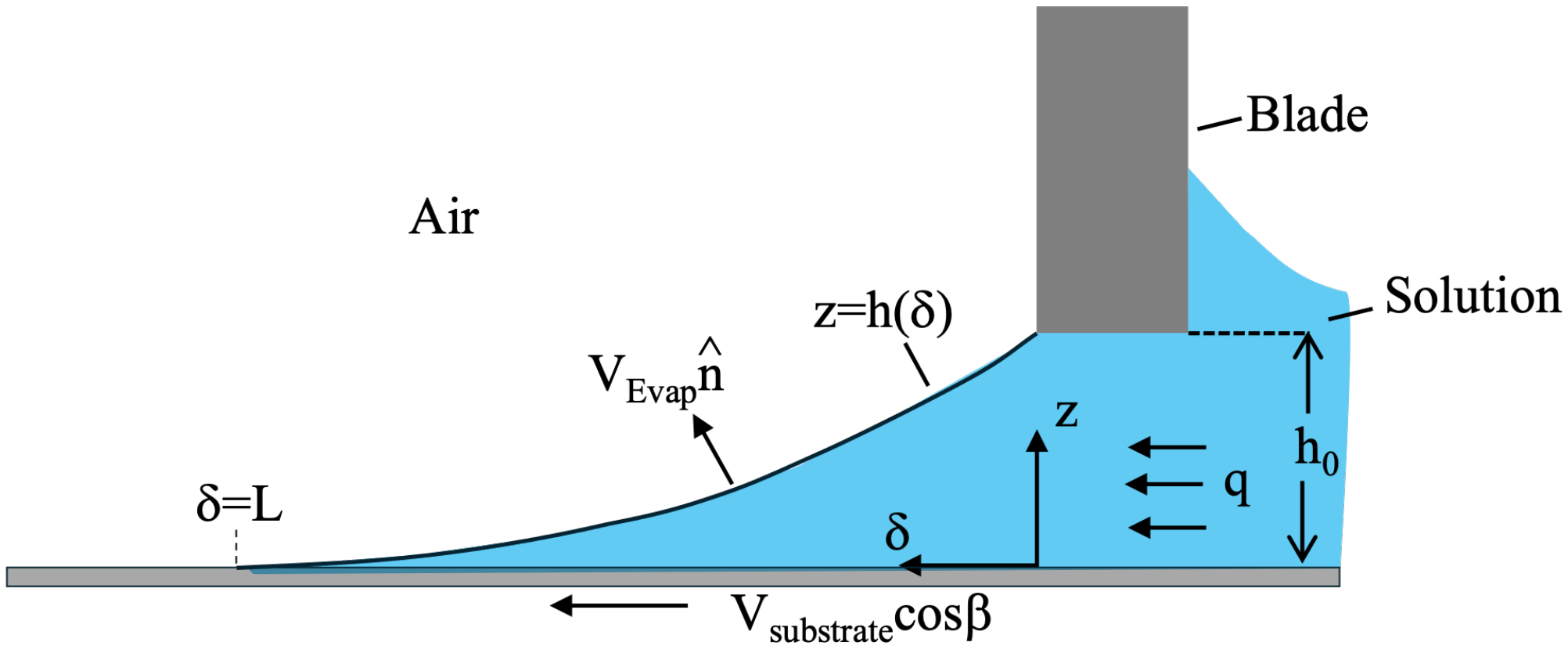

FIG. S2-2: Schematic showing a cross section of the liquid meniscus between the blade and the substrate in the $\delta$-$z$ plane of Figure S2-1. Here, the location of the air liquid interface is $z = h(\delta)$, and a constant evaporation velocity, $V_{\text{Evap}}\hat{n}$, is assumed along the interface, where $\hat{n}$ is the unit outward normal. The substrate moves at speed $V_{\text{substrate}} \cos(\beta)$ in the $\delta$ direction, which drags fluid against the blade spaced a distance $h_0$ from the substrate and meters a volumetric flow rate per unit width, $q$, into the film at $z = 0$. It is assumed that the shape of the interface does not vary into and out of the figure, i.e. along the blade in Figure S2-1.

Consistent with the approach taken to arrive at (S2.13) and using the interface equation (S2.15), we focus on the lubrication equations relevant to the average velocity in the film itself, $v(\delta)$. Mass conservation in the fluid is assured by the continuity equation given as

$$\frac{\partial u_\delta}{\partial \delta} + \frac{\partial u_z}{\partial z} = 0, \tag{S2.16a}$$

where $u_\delta$ and $u_z$ are the respective velocity components in the $\delta$ and $z$ directions in Figure S2-2. At the substrate surface, we assure impermeability by applying

$$u_z = 0 \qquad \text{at } z = 0. \tag{S2.16b}$$

At the air-liquid interface, the normal velocity of the fluid is the same as that for the imposed evaporative normal velocity, and for small slopes this is expressed as

$$u_z = V_{\text{Evap}} + u_\delta \frac{dh}{d\delta} \qquad \text{at } z = h(\delta). \tag{S2.16c}$$

We integrate equation (S2.16a) across the film, and obtain

$$\int\limits_0^h \frac{\partial u_\delta}{\partial \delta} dz + u_z \bigg|_{z=0}^{z=h} = 0, \tag{S2.16d}$$

which upon application of the constraints (S2.16b,c) becomes

$$\int\limits_0^h \frac{\partial u_\delta}{\partial \delta} dz + V_{\text{Evap}} - u_\delta \big|_{z=h(\delta)} \frac{dh}{d\delta} = 0. \tag{S2.16e}$$

We now use Leibniz' rule on the remaining integral in (S2.16e) to obtain

$$\int\limits_0^h \frac{\partial u_\delta}{\partial \delta} dz = \frac{d}{d\delta} \int\limits_0^h u_\delta dz - u_\delta \big|_{z=h(\delta)} \frac{dh}{d\delta}, \tag{S2.16f}$$

and substituting this result into (S2.16e) and rearranging yields

$$\frac{d}{d\delta} \int\limits_0^h u_\delta dz = -V_{\text{Evap}}. \tag{S2.16g}$$

We next integrate (S2.16g) to obtain

$$\int\limits_0^h u_\delta dz = -V_{\text{Evap}} \delta + C \tag{S2.16h}$$

where $C$ is a constant. We identify the left hand side of equation (S2.16h) as the volumetric flow rate per width in the meniscus normal to the contact line. As such, we note that its value is equal to $q$ at $\delta = 0$ (see Figure S2-2) and thus

$$\int\limits_0^h u_\delta dz = -V_{\text{Evap}} \delta + q. \tag{S2.17a}$$

From this expression, we note that the volumetric flow rate in the film is zero at $\delta = L$ as it has all evaporated, and we obtain

$$L = \frac{q}{V_{\text{Evap}}}. \tag{S2.17b}$$

The result (S2.17) is related to the average velocity in the film in the direction normal to the blade, $v(\delta)$, as

$$v(\delta) = \frac{1}{h} \int\limits_0^h u_\delta dz, \tag{S2.18a}$$

and thus

$$v(\delta) = \frac{-V_{\text{Evap}}\delta + q}{h}. \tag{S2.18b}$$

At this point, we insert the assumed interface form (S2.15) into (S2.18b), and using (S2.17b) and rearranging we obtain

$$v(\delta) = \frac{Lq}{h_0(L + \delta)}, \tag{S2.18c}$$

From this, we see that:

$$v(0) = \frac{q}{h_0}, \qquad v(L) = \frac{q}{2h_0}, \tag{S2.18d}$$

and thus:

$$\frac{v(L)}{v(0)} = \frac{1}{2}. \tag{S2.19}$$

We now turn attention to the 2nd quantity, $\psi_0$, that is required to make (S2.14) predictive for $\alpha$. We assume that $\psi_0$ varies linearly with the blade angle, $\beta$, as

$$\psi_0 = \frac{\pi}{2} + a\beta \tag{S2.20}$$

where $a$ is an as of yet undetermined parameter. We note that if $a = -1$, the angle of the fibers at the blade is exactly equal to that of the blade itself, i.e. $\psi_0 = \pi/2 - \beta$ according to Figure S2-1b. Such an assumption implies that all fibers are occluded by the blade via the substrate motion so their axes lie along the angled blade. However if we use this directly in equation (S2.14), the effect of $\beta$ disappears and a relation between $\beta$ and $\alpha$ cannot be deduced. Instead, we fit the parameter $a$ to experimental data to determine a best fit value. Substituting equations (S2.19) and (S2.20) into (S2.14) and using the trigonometric identity $\tan(\pi/2 \pm \theta) = \mp \cot(\theta)$, we obtain

$$\alpha = -\cot^{-1}\left(\frac{1}{2}\cot((a + 1)\beta)\right). \tag{S2.21}$$

Figure S2-3 below provides a plot of $\alpha$ vs. $\beta$ from equation (S2.21) compared with experimental data using the best fit value of $a = -0.76$. Figure S2-4 provides a plot of the fibers, $\psi_0$, vs. the angle of the blade, $\pi/2 - \beta$. As stated above, when $\psi_0 = \pi/2 - \beta$, the fiber axes are precisely aligned with the blade. Figure S2-4 suggests that the fibers largely align along the blade but not precisely — of course, subject to the assumptions made in our analysis.

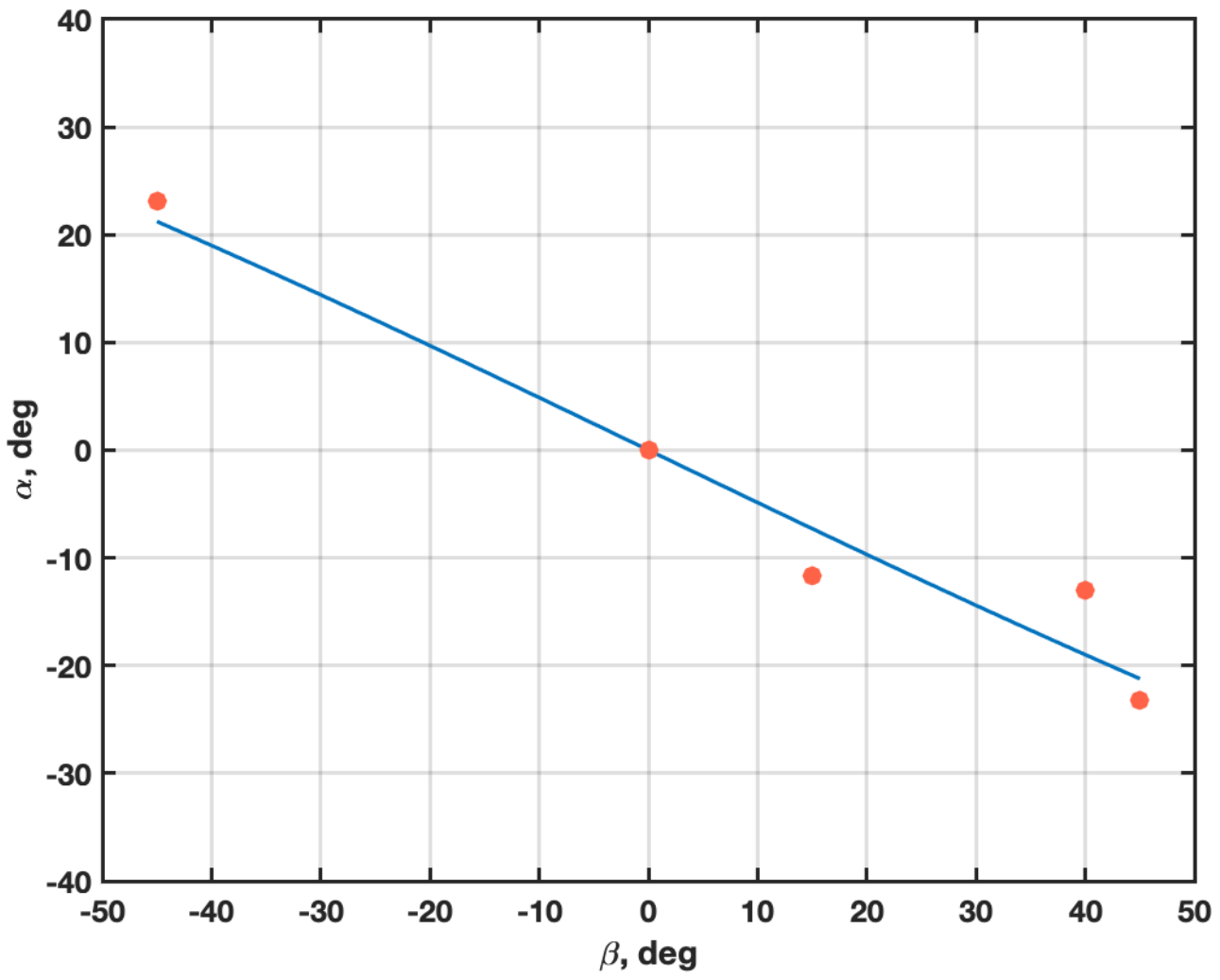

FIG. S2-3: Angle between the solid bands and the wetting line, $\alpha$, vs. the blade angle $\beta$, corresponding to the schematic of Figure S2-1. Here, the plot symbols are experimental data, and the theoretical prediction correspond to equation (S2.21) with the best fit value of $a = -0.76$.

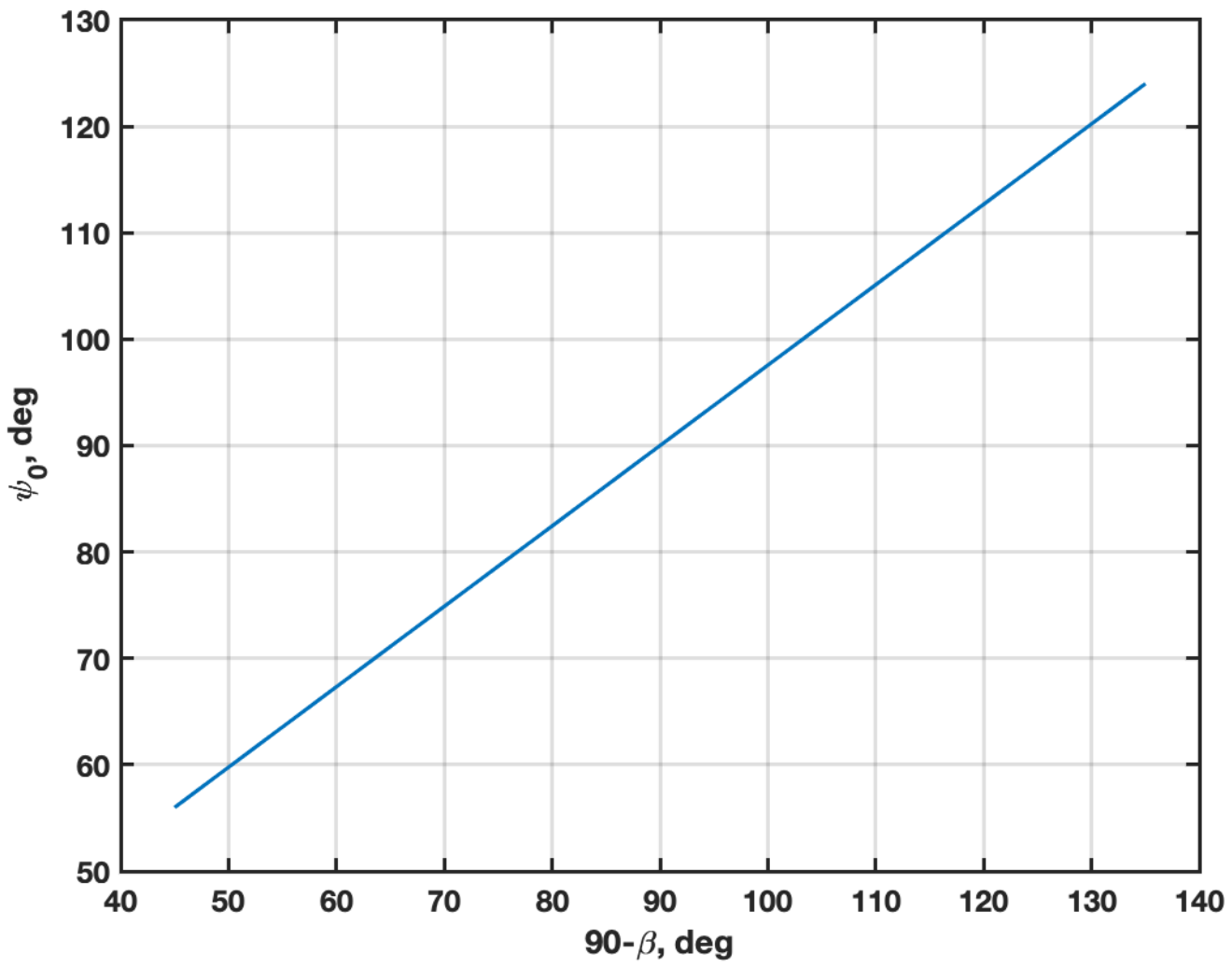

FIG. S2-4: Plot of $\psi_0$ vs. the angle of the blade, $\pi/2 - \beta$, using (S2.20) with the best fit value of $a = -0.76$. Both the angles $\psi_0$ and $\pi/2 - \beta$ are referenced to the $x$-axis as shown in Figure S2-1b.

# S2-3 Angle Between Wetting Line and Solid Bands: Evaporating Droplet

The origin of the angle, $\alpha$, between the solid bands and the contact line shown in Figures 1E and 3A of the main text, is significantly more complicated in the case of a droplet compared with a blade. In particular, the angle $\alpha$ is a function of location along the contact line, and the speed of the contact line is set based on a complex interplay of evaporation and contact line dynamics as shown in Supplemental Material S1. Furthermore, the angle $\alpha$ is much smaller in a droplet compared with blade coating and fiber reorientation occurs over a smaller spacial length scale commensurate with the motion of the contact line itself. Thus, the phenomena of fiber axis orientation and contact line motion are intertwined in a complex way. Experimental measurements in Supplemental Material S4 (section 4-11) show that particulates do slow down as the contact line is approached. Additionally, experiments show that fibers are deposited with their axes nearly aligned along contact line, but not quite. These observations underpin an orientational model of the wetting line vs. band orientation embodied in the angle $\alpha$ of Figures 1E and 3A of the main text.

To begin, we assume that the radius of curvature of the contact line is large compared with the length scale over which fiber reorientation occurs. Thus, the contact line and deposited fiber bands may be treated as straight; here the tangent to the contact line at a given location, and its normal, set the local geometry for fiber reorientation. With these grounding comments, we refer to Figure S2-5 below, which sets up the coordinate system for analysis. Here, our locally cartesian coordinate system is chosen to move with the contact line. This non-inertial reference frame does not complicate analysis due to the small speed of the contact line and the resulting creeping flow; fictitious forces normally incurred in such situations do not appear in Newton's laws under creeping flow assumptions.

We assume that the center of mass of the fibers approach the interface along its unit normal, $\hat{\delta}$, with Eulerian speed denoted by $v(\delta)$, where $\delta$ is the distance from the interface. We furthermore assume that the variation in flow perpendicular to the figure is small so that an average velocity may be used to model the local fiber motion (as in section S2-2 for blade coating). We characterize the local orientation of the interface by the angle, $\chi$, as indicated in Figure S2-5, so accordingly the Eulerian velocity, $\vec{u}$, satisfies

$$\vec{u} = [u_x, u_y] = \hat{\delta}(\chi)v(\delta) = v(\delta)[\cos(\chi), \sin(\chi)]. \tag{S2.22}$$

We now proceed to use Jefferey's equation (S2.2) in the current geometry, which requires partial derivatives of $u_x$ and $u_y$ with respect to $x$ and $y$. We write

$$\frac{\partial u_x}{\partial x} = \frac{\partial}{\partial x}(v(\delta)\cos(\chi)) = \cos(\chi)\frac{dv}{d\delta}\frac{\partial \delta}{\partial x}. \tag{S2.23}$$

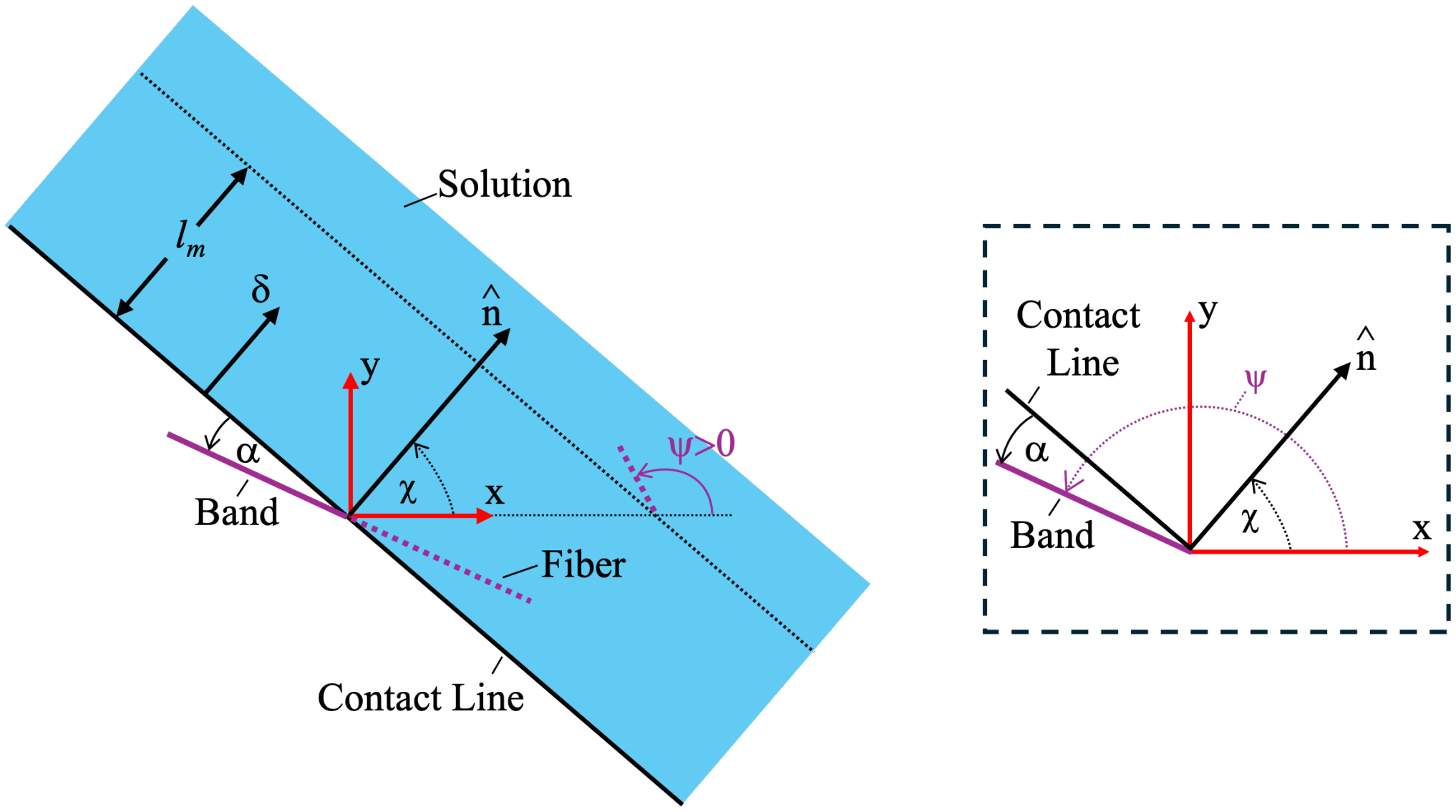

FIG. S2-5: Schematic of the drop geometry with a local $x$-$y$ coordinate system situated in a frame of reference moving with the contact line. On the scale of the drawing, the contact line is straight and corresponds to the local tangent to the droplet at a given location. The angle $\chi$ is location dependent as one traverses the contact line, and is also time dependent as the contact line and local tangent changes. As seen using the geometry in the dashed inset, the deposited fibers satisfy $\psi = \pi/2 + \chi + \alpha$ at the contact line.

From differential geometry, we have

$$\frac{\partial \delta}{\partial x} = \cos(\chi) \qquad \text{and} \qquad \frac{\partial \delta}{\partial y} = \sin(\chi). \tag{S2.24}$$

Inserting (S2.24) into (S2.23), we obtain

$$\frac{\partial u_x}{\partial x} = \cos^2(\chi)\frac{dv}{d\delta}, \tag{S2.25}$$

and similarly derive

$$\frac{\partial u_y}{\partial y} = \sin^2(\chi)\frac{dv}{d\delta} \quad \text{and} \quad \frac{\partial u_x}{\partial y} = \frac{\partial u_y}{\partial x} = \cos(\chi)\sin(\chi)\frac{dv}{d\delta}. \tag{S2.26}$$

Using (S2.25) and (S2.26), in Jeffery's equation (S2.2), the first term of the right hand side inside the square bracket is zero. The second term inside the square bracket of Jeffery's equation reduces to

$$\sin(2\psi)\left(\frac{\partial u_x}{\partial x} - \frac{\partial u_y}{\partial y}\right) = \frac{dv}{d\delta}\sin(2\psi)(\cos^2(\chi) - \sin^2(\chi)) = \frac{dv}{d\delta}\sin(2\psi)\cos(2\chi) \tag{S2.27}$$

and the third term of (S2.2) is

$$-\cos(2\psi)\left(\frac{\partial u_y}{\partial x} + \frac{\partial u_x}{\partial y}\right) = -\frac{dv}{d\delta}\cos(2\psi)(2\sin(\chi)\cos(\chi)) = -\frac{dv}{d\delta}\cos(2\psi)\sin(2\chi). \tag{S2.28}$$

Using (S2.27) and (S2.28), Jeffery's equation (S2.2) reduces to

$$\frac{d\psi}{dt} = \frac{1}{2}\frac{dv}{d\delta}\sin(2(\psi - \chi)). \tag{S2.29}$$

As in the case of the blade coating, to integrate equation (S2.29), we need to interpret the velocity $v(\delta)$ as Lagrangian. We denote $\delta = R(t; X)$, and its inverse $X = r(\delta, t)$, and also relate the Eulerian speed, $v$, to its Lagrangian counterpart, $V$, as $v(\delta) = v(R(t; X)) = V(t; X)$. Following the derivation of (S2.11e,f) in Section S2-2, we obtain

$$\frac{dv}{d\delta} = \frac{1}{V}\frac{dV}{dt}, \tag{S2.30a}$$

and from geometrical consideration in Figure S2-5, we have

$$\psi = \pi/2 + \chi + \alpha. \tag{S2.30b}$$

Our experimental observations show that $\alpha$ is quite small, and using this fact and (S2.30b), we obtain

$$\sin(2(\psi - \chi)) = \sin(2\alpha + \pi) = -\sin(2\alpha) \approx -2\alpha. \tag{S2.30c}$$

Finally, the angle $\chi$ was treated as a constant in the derivation of (S2.29). In reality, it changes with time, albeit on a slow time scale; the flow locally adjusts quickly so it may be viewed as steady, even as the angle $\chi$ changes as the contact line reorients. For generality, we thus write $\chi = \chi(t)$. We now substitute equations (S2.30) into (S2.29) and obtain a governing equation for $\alpha$ given by

$$\frac{d\alpha}{dt} = -\frac{\alpha}{V}\frac{dV}{dt} - \chi'(t). \tag{S2.31}$$

Multiplying both sides of (S2.31) by $V(t; X)$ and rearranging, we obtain

$$\frac{d(\alpha(t)V(t; X))}{dt} = -\chi'(t)V(t; X), \tag{S2.32}$$

which can be integrated to yield

$$\alpha(t)V(t; X) - \alpha(0)V(0; X) = -\int_0^t \chi'(\xi)V(\xi; X)d\xi. \tag{S2.33}$$

At this point, we state some additional assumptions that provide constraints on the general solution (S2.33). At time $t = 0$, we assume that the fiber is located at $\delta = \ell_m$, so $X = \ell_m$ in the Lagrangian description. Here, the velocity of the fiber is assumed to be zero, i.e. $V(0, \ell_m) = 0$, since the location $\delta = \ell_m$ moves at the same speed of the contact line. At $t = 0$, then, $\alpha = 0$. We evaluate (S2.33) at $t = t^*$, divide both sides of the equation by $V(t^*, \ell_m)$, and apply the boundary conditions just described to obtain

$$\alpha(t^*) = -\frac{1}{V(t^*; \ell_m)}\int_0^{t^*} \chi'(\xi)V(\xi; \ell_m)d\xi. \tag{S2.34}$$

Consistent with prior assumptions, we assume $t^* \ll 1$, and we obtain asymptotic approximation to (S2.34) in this limit. To do so we expand the integrand of (S2.34) about $s = t^*$ and integrate to obtain

$$\alpha(t^*) \sim \chi'(t^*)t^* + O(t^{*2}) \quad \text{as } t^* \to 0. \tag{S2.35}$$

The time $t^*$ may be estimated as $t^* \approx \ell_m/V_{\text{cl}}$, where $V_{\text{cl}}$ is the speed of the contact line. Thus, we can write

$$\alpha \approx \frac{\ell_m \chi'}{V_{\text{cl}}} \tag{S2.36}$$

where it is understood that $\chi'$ is evaluated at the contact line. This shows that the skew angle is proportional to the time-derivative of the angle to the velocity of the wetting line. In this study, we take $\ell_m$ to be the meniscus depth (defined as the distance between the apex of the circular cross-sectional interface and the contact line), which can be observed experimentally in supplemental material S4 (section 4-11). For our calculations, we choose $\ell_m$ to be 100 microns, which is approximately 1/2 of the average gap spacing.

We now operationalize equation (S2.35) that was derived for a given point along the contact line. The location of the contact line itself is parameterized in the lab frame as $x = x(s, t)$, $y = y(s, t)$, where $t$ is time and $s$ is a parameter. The angle, $\chi$ is also a function of the parameter $s$; we neglected this dependence in the derivation above for clarity (we were focused on a given point along the interface), but now extend the definition formally as

$$\chi(s, t) = \tan^{-1}(y'(s, t)/x'(s, t)), \tag{S2.37}$$

where the primes denote differentiation in time. Differentiating this expression yields

$$\chi'(s, t) = \frac{x'y'' - y'x''}{x'^2 + y'^2} \tag{S2.38}$$

and inserting into (S2.35) we obtain

$$\alpha(s, t) \approx t^* \frac{x'y'' - y'x''}{x'^2 + y'^2}. \tag{S2.39}$$

Here, we have extended the notation of $\alpha$ to include the dependence on parametric location, $s$. Finally, the velocity of the contact line can be express as

$$V_{\text{cl}} = \sqrt{x'^2 + y'^2}, \tag{S2.40}$$

and substituting this expression into (S2.39) yields

$$\alpha \approx \ell_m \frac{x'y'' - y'x''}{(x'^2 + y'^2)^{3/2}}. \tag{S2.41}$$

The result (S2.41) provides the angle, $\alpha$, at any parametric location, $s$, along the contact line in terms of time derivatives of $x$ and $y$. To implement this result numerically, we sample the smoothed derivatives at each value of $s$ to produce a large series of locations and computed values of $\alpha$ from sampled derivatives, $x' = x'(s,t)$ and $y' = y'(s,t)$. Subsequently, we employ triangulation and linear interpolation to compute chirality maps, such as shown in Figure 3C of the main text.

---

# Supplemental Material 3
# Cross-Sectional Flows Near the Contact Line

## S3-1 Introduction and Formulation

We have hypothesized the connection between chirality and a local angle between the dried bands and contact line for drop and blade coating configurations. The flow in the vicinity of the wetting line is further hypothesized to twist the fiber while depositing on the substrate (Fig 1C of main text). This explains the opposite sign chirality imparted to flows at the top and bottom walls that confine the drop [2, 4]. An examination of the flows in a sectional plane is necessary to understand the left- or right-handed chirality imparted to deposited bands. However, the precise interplay between evaporation and contact line motion is quite complex, as complications of Marangoni flow, contact angle vs. speed dependence, evaporation rates and heat transfer, and interface shape in the vicinity of the contact line incorporate many parameters. Additionally, the cross-sectional flow field in the vicinity of the contact line occurs on a small scale that is difficult to probe experimentally. Another complication is that the fibrous bands certainly disrupt the fluid flow in a nontrivial manner as they approach the contact line and deposit. These reasons preclude a quantitative assessment of the contact line region with all physical effects included. We can, however, examine some key limiting cases that provide insights into the sense of twist and associated chirality handedness. Here, we adopt two simplified models to gain physical insight by examining the fluid vorticity as a measure of fiber twist.

We consider the flow in a sectional view of the interface normal to the contact line and perpendicular to a wall as shown in Figure S3-1. Here, the geometry close to the contact line is a wedge with the contact angle, $\theta$, positioned at the wedge vertex. We neglect the curvature of the interface in the sectional view and along the contact line itself. The flow is thus invariant with the direction $z$ (oriented out of Figure S3-1) and may be considered to be two dimensional. The wedge itself is semi-infinite and characterized by polar coordinates with radius, $r$, and polar angle, $\phi$.

Since the underlying flows we describe are quite slow, they have a correspondingly small Reynolds number and may be approximated as a class of Stokes flows. Following the classical work of Moffatt [3] in this geometry, a 2-D biharmonic equation arises for the governing stream function, $\psi(r, \phi)$, i.e.

$$\nabla^4 \psi = \nabla^2(\nabla^2 \psi) = 0, \tag{S3.1a}$$

where

$$\nabla^2 = \frac{\partial^2}{\partial r^2} + \frac{1}{r}\frac{\partial}{\partial r} + \frac{1}{r^2}\frac{\partial^2}{\partial \phi^2}. \tag{S3.1b}$$

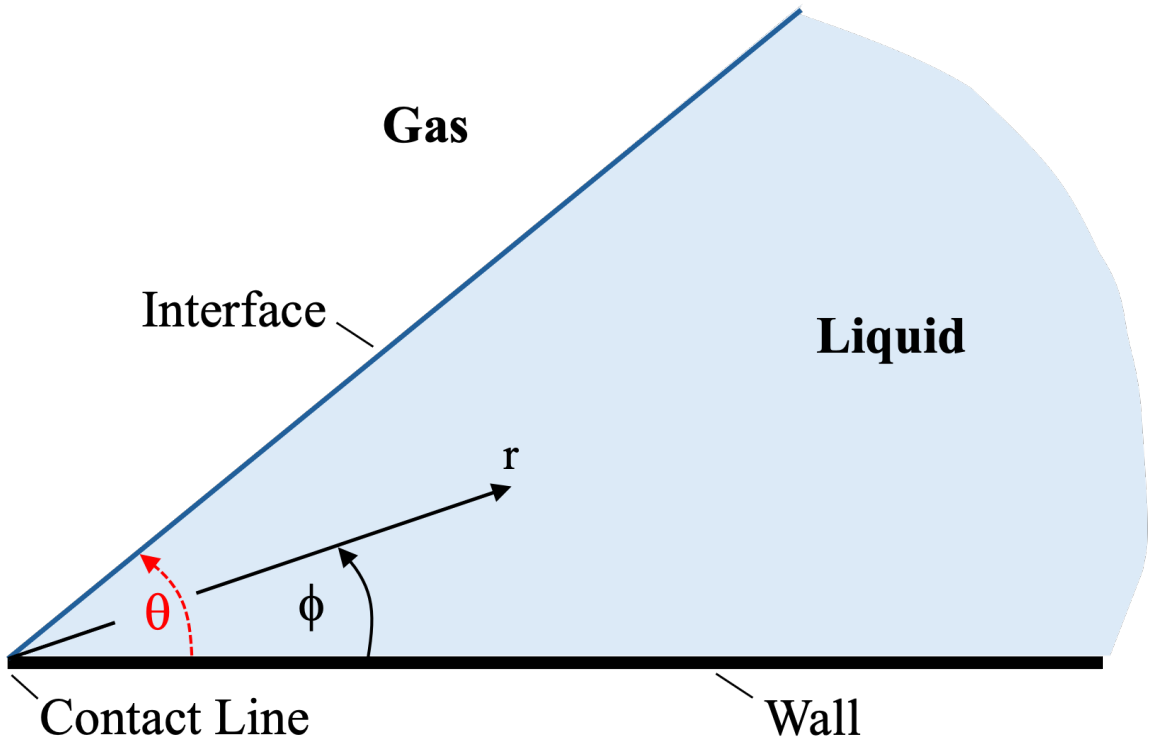

**FIG. S3-1:** Schematic showing the wedge-shaped region in the vicinity of the contact line in which fluid flows are analyzed to determine the direction of twist. A cylindrical $r$-$\phi$-$z$ coordinate system positioned at the contact line, where the $z$-direction is oriented out of the figure (not shown). Fluid flows in the wedge region are assumed invariant with z, the axis of rotation of fluid elements lies along that axis. For positive vorticity, the axis points in the $z$-direction, and fluid rotation is counterclockwise (using right-hand rule); negative vorticity has axis that pointes in the –$z$ direction and rotation is clockwise.

There are two limiting cases to consider. 1) Fluid flow arises due to the motion of the contact line with no evaporation. 2) Fluid flow arises due to evaporation with no contact line motion. As the boundary value problems for both cases are linear, they may be superimposed to assess their aggregate effect. The general solution to equation (S3.1) in a wedge that is applicable for both cases may be obtained by writing:

$$\psi(r, \phi) = r f(\phi), \tag{S3.2a}$$

where

$$f(\phi) = A\cos(\phi) + B\sin(\phi) + C\phi\cos(\phi) + D\phi\sin(\phi). \tag{S3.2b}$$

In (S3.2b), $A$, $B$, $C$, and $D$ are arbitrary constants that are determined via solution of the linear system that arises once four constraints are applied for cases 1 and 2. We then extract the velocity field from the stream function as

$$u_r = \frac{1}{r}\frac{\partial \psi}{\partial \phi}, \qquad u_\phi = -\frac{\partial \psi}{\partial r}, \tag{S3.2c}$$

while the vorticity in the flow, $\omega$, may be computed as

$$\omega = \nabla^2 \psi. \tag{S3.2d}$$

We now examine the velocity and vorticity fields for both limiting cases in what follows.

## S3-2 Case 1: Flow from Motion of Contact Line with No Evaporation

In this flow, we shift coordinates to a frame moving with the interface, so the solid substrate moves with a fixed velocity. There are 4 constraints that are applied. At the wall ($\phi = 0$ ) we impose both no slip and no-penetration (kinematic) conditions. At the air-liquid interface ($\phi = \theta$), we assume that the fluid does not penetrate the interface and that a no-shear condition $\tau_{r\phi} = 0$ is applied, i.e., it is a slip boundary. A schematic of the computational domain and associated boundary conditions is provided in Figure S3-2.

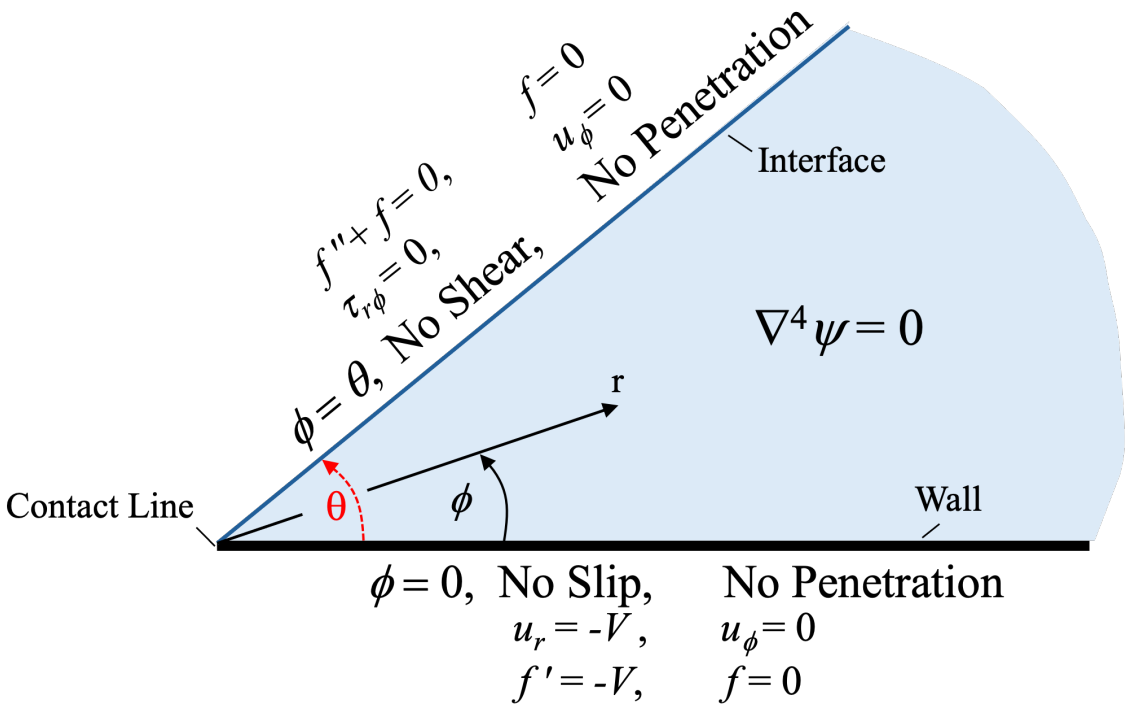

**FIG. S3-2:** Schematic showing the governing equation and boundary conditions in the wedge region of Figure S3-1 for the configuration where fluid motion is induced by a moving contact line with speed $V$. Here, the frame of reference is shifted so the contact line is stationary and the wall moves with speed –$V$. In the figure, $\tau_{r\phi}$ is the shear stress, and velocity constraints impose conditions on $f$ that are used to determine constants in (S3.2b).

Figure S3-3 shows the typical magnitude of the velocity field, streamlines, and vorticity for $V = -1$. Note that the linearity of the system in Figure S3-2 dictates that the magnitude of the flow and vorticity scale directly with $V$, the speed of the contact line. The magnitude of the predicted vorticity in Figure S3-3c is negative, and in accordance with the coordinate systems in Figure S3-1, this indicates that the fluid rotation is clockwise (the axis of rotation points into the figure). This suggests that over the length scale of the fiber diameter which is primarily aligned along the wetting line (along the $z$-direction of Figure S3-1), the twist in the fiber is similarly clockwise.

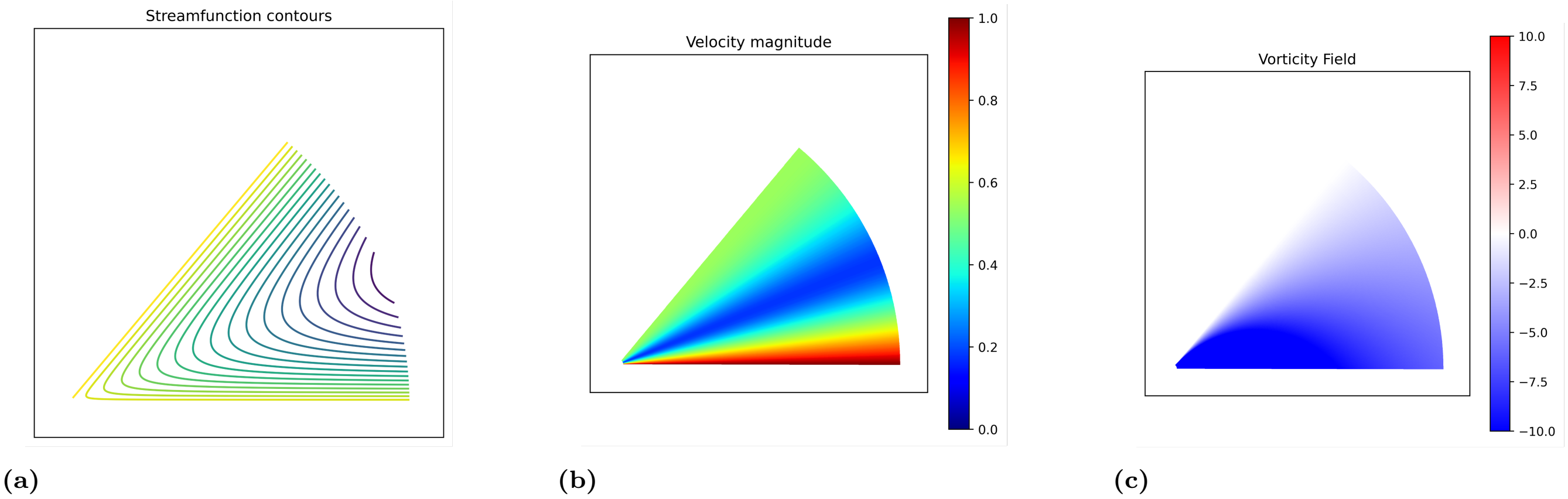

**FIG. S3-3:** Flow field driven by moving contact line corresponding to the boundary value problem provided in Figure S3-2 for $\theta = 50^o$ and $V = -1$. a) streamlines, b) velocity, and c) vorticity.

# S3-3 Case 2: Flow due to Evaporation with No Contact Line Motion

We now consider an alternative flow field that incorporates evaporation along the interface but the contact line is stationary. To proceed, we require an expression for the evaporation rate along the gas-liquid interface. Following the approach of Deegan et al. [1], one could solve Laplace's equation in the gas phase to compute the fluid velocities in the liquid along the interface that corresponding to the gas-phase evaporative flux. For analytical simplicity, however, we consider the case where the evaporative velocity imposed on the fluid, $V_{\text{Evap}}$, is constant along the gas-liquid interface. A schematic of the computational domain and associated boundary conditions are provided in Figure S3-4.

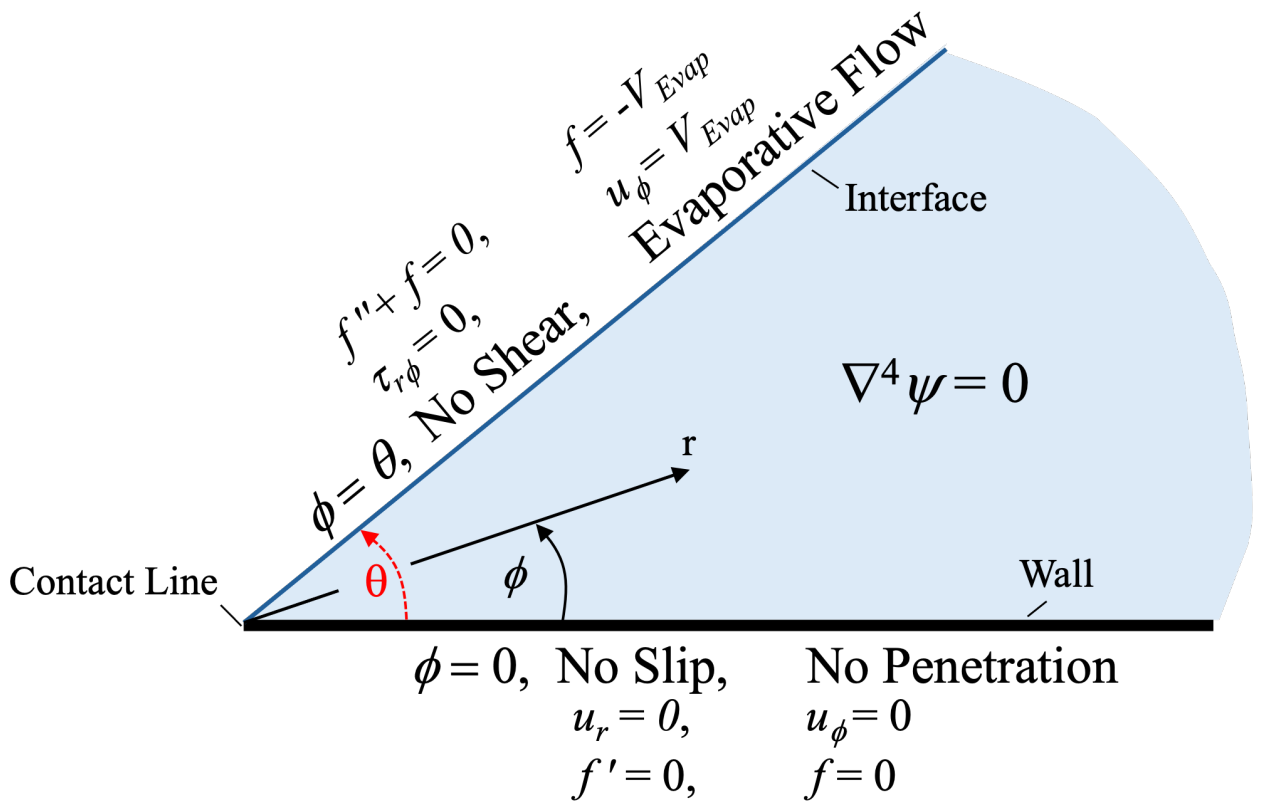

**FIG. S3-4:** Schematic showing the governing equation and boundary conditions in the wedge region of Figure S3-1 for the configuration where fluid motion arises from a constant evaporation rate, $V_{\text{Evap}}$, imposed at $\phi = \theta$. Here, the wall is stationary. In the figure, $\tau_{r\phi}$ is the shear stress, and velocity constraints impose conditions on $f$ that are used to determine constants in (S3.2b).

The resulting streamlines, velocity profile, and vorticity for this flow can be seen in Figures S3-5. Streamlines in Figure S3-5a are drawn downwards towards the wetting line. Note that velocity magnitudes shown in Figure S3-5b increase monotonically from the wall to the interface for any given radial position. In the evaporation-driven flow, the vorticity in Figure S3-5c is positive, indicating that the axis of rotation points out of the figure, i.e. the fluid points rotate in the counterclockwise direction. Note that the linearity of the system in Figure S3-4 dictates that the magnitude of the flow and vorticity scale directly with $V_{\text{Evap}}$, the magnitude of evaporation at the interface. Furthermore, it has been established that evaporative rates do increase along the interface as the wetting line approaches (Deegan et al. [1]), and one would expect that the slopes of the streamlines and magnitude of velocity/vorticity would increase significantly as the wetting line is approached in that case.

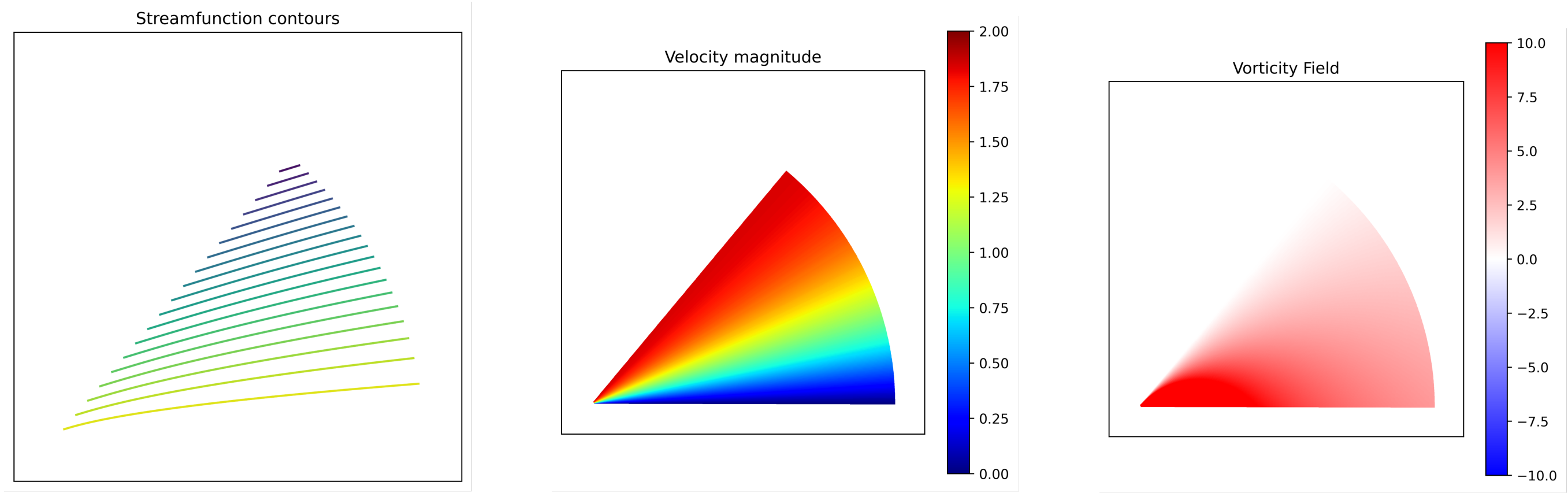

**(a)** **(b)** **(c)**

**FIG. S3-5:** Flow field driven by evaporation at the gas-liquid interface corresponding to the boundary value problem provided in Figure S3-4 for $\theta = 50^o$ and $V_{\text{Evap}} = 1$. a) streamlines, b) velocity, and c) vorticity.

## S3-4 Assessment: Contact-Line vs. Evaporative Driven Flows

A comparison of the vorticities in Figures S3-3c (contact line driven flow) and Figure S3-5c (evaporation driven flow) indicates that their sense is opposite. Contact line driven vorticity is counterclockwise, while vorticity driven by evaporation is clockwise. These results suggest that contact line motion and evaporation compete to determine the sense of fluid (and fiber) rotation. This behavior is hypothesized to similarly affect the fiber chirality observed in our experiments. In the drop experiments, we believe that the evaporative-driven sense of vorticity largely dominates, while in blade coating, the contact line-driven sense of vorticity dominates. This accounts for the differences in the observed sense of chirality in our typical experiments. Figure 3F in the main text indicates that the sense of chirality in the droplet experiments can switch precipitously when the time to achieve a dried droplet is increased. At short drying times for the same droplet size, the evaporation rate dominates contact line motion, and at larger drying times, the contact line motion can overcome evaporation and flip the chirality.

---

# Supplementary Materials 4

# Experimental Methods and Supplementary Text

**Authors:**

*River B. Carson[*,1], W. Cade Reinberger[*,2], Hantao Li[1], James Fang[1], Reilly P. Lynch[1], Thomas J. Ugras[‡,3], Kam C. Ng[4], Steven J. Weinstein[†,2,4], Richard D. Robinson[†,1]*

**Affiliations:**

[1]Department of Materials Science and Engineering, Cornell University, Ithaca, NY 14853, United States

[2]School of Mathematics and Statistics, Rochester Institute of Technology, Rochester, New York 14623, USA

[3]School of Applied and Engineering Physics, Cornell University, Ithaca, NY 14853, United States

[4]Department of Chemical Engineering, Rochester Institute of Technology, Rochester, New York 14623, USA

‡Present address: National Laboratory of the Rockies, Golden, CO, 80401 USA

“*”: equal contribution, “†”: corresponding authors

# Materials and Methods

## S4-1 Materials:

Cadmium oxide (Sigma Aldrich, 99.5%, trace metal basis), oleic acid (Thermo Scientific, 90%, tech. grade), sulfur powder (Sigma Aldrich, >99%), tri-octyl phosphine (Sigma Aldrich, 97%), hexane (VWR, >97%, ACS grade), acetone (Macron Fine Chemicals, 99.5%, ACS grade), chloroform w/ amylene (Beantown Chemical, 99.8%),

## S4-2 Synthesis of CdS Nanoclusters:

Cadmium sulfide (CdS) nonclusters were synthesized following previously published methods.[1]

Cadmium oxide (10 mmol, 1.28 g) and oleic acid (32 mmol, 10mL) are combined in a 50 mL flask under constant stirring on a Schlenk line. The mixture is degassed under vacuum at 50°C (~ 1 hour; until no bubbles form) and then heated to 160°C until transparent and slightly yellow in color with no visible cadmium oxide powder remaining (~1 hour). The product is cooled to 100°C and degassed under vacuum (~1 hour).

Elemental sulfur (5mmol, 0.16g) and tri-octyl phosphine (4.5 mmol, 2 mL) are combined in a scintillation vial in the glove box and stirred until fully reacted (~20 min). The product is removed from the glove box in a syringe for an air free injection.

Tri-octyl phosphine sulfide is removed from the glove box and injected into the Cd oleate mixture at 100°C. The reaction is heated to 135°C and allowed to react for one hour. The product is then cooled to 80°C before splitting into two centrifuge tubes with hexanes. The tubes are shaken to dissolve and then acetone is added until a white precipitate forms (the precipitate may or may not appear fibrous at this point). The tubes are centrifuged 4400 rpm for 5 min and the supernatant is discarded. The precipitate is resuspended in hexanes and centrifuged at 7000 rpm for 2 min. If excess cadmium oxide is observed at the bottom the supernatant is decanted to new tubes while the precipitate is discarded. Acetone is added to precipitate white fibers and the tubes are centrifuged at 4400 rpm for 5 min. If the supernatant does not appear colorless the hexanes and acetone wash is repeated until it does. The precipitate is then dried under vacuum for 16 hours before being used.

## S4-3 Self-Assembly of Nanoclusters between glass slides:

Assembly of clusters is performed following previously published protocol[2,3], with variation to tape/spacer patterning and thickness.

Nanoclusters are dissolved combined with a nonpolar solvent (typically chloroform) in the glove box or glove bag, at a desired concentration (majority of samples made at 25 mg/ml for stronger CD signal or 15 mg/ml for more regular assembly) and stirred for 3 days to dissolve. Preparation under $N_2$ is necessary to prevent moisture from the atmosphere entering the solution and leading to isomerization during stirring. The duration of stirring must be kept ~constant to the day as overtime viscosity will reduce and drying behavior will change leading to variation in the observed properties. The resulting solutions should be viscous varying from honey like to an immobile gel depending on concentration.

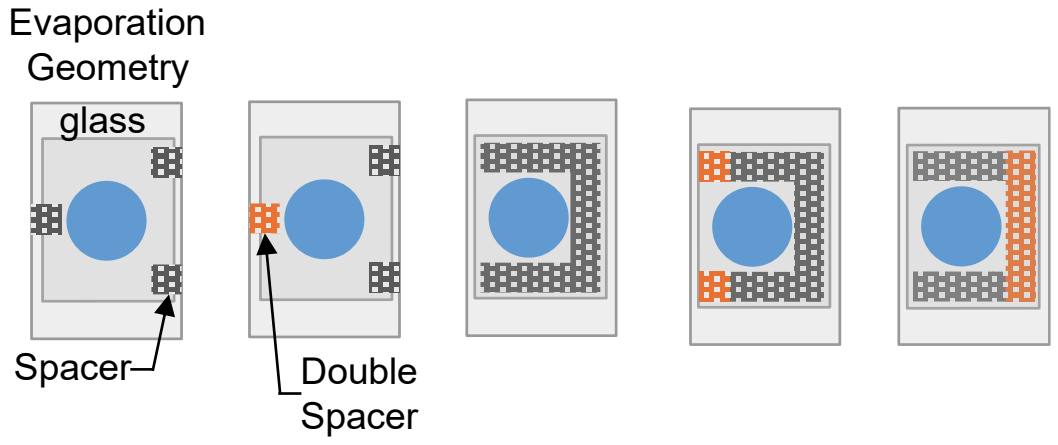

**Figure S4-1:** Geometry of tape placement

To prepare films, double sided scotch tape (~100 µm) is layered on a glass slide in one of the patterns displayed in **figure S4-1** with two layers everywhere and additional layers up to a total of 8 added to one side for canting. For low degrees of canting parafilm backing (~25 µm) and aluminum foil (~12.5 µm) are added above, below, or between tape layers. A droplet of solution ~8-25 µL, adjusted to maintain a constant diameter between films is placed in the center of the tape and a second glass slide is set on top. For consistency, a 40ml scintillation vial filled with water is set on top to evenly press the slide in contact with the film.

## S4-4 Self-assembly of nanoclusters by blade coating:

The nanocluster solutions were prepared using a previously published protocol. The nanoclusters were suspended into chloroform at a concentration of 15mg/mL and allowed to stir for at least 3 days under a nitrogen atmosphere. After stirring, the solution was transparent and viscous.

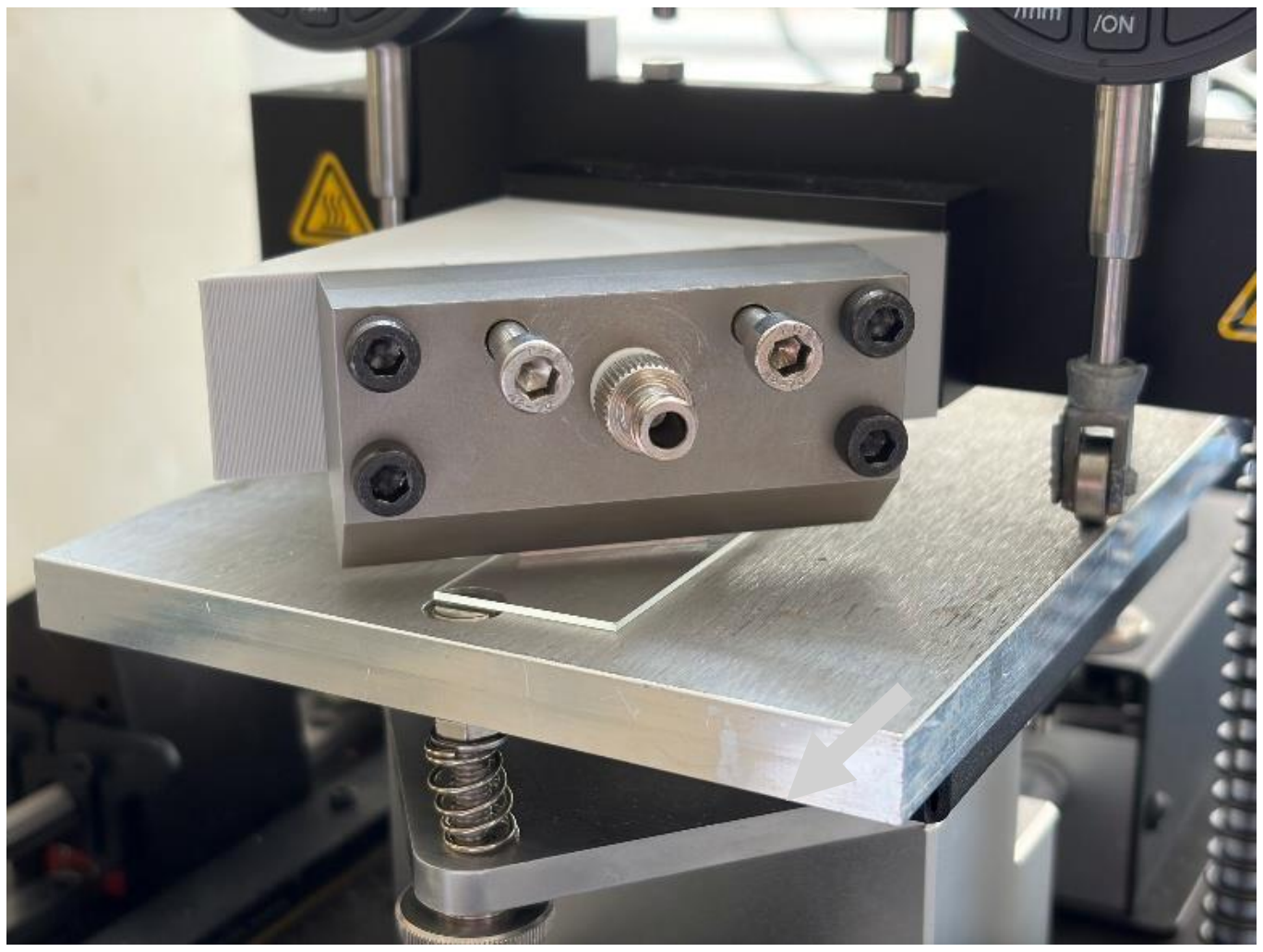

**Figure S4-2:** Picture of angled blade coating where a 3D printed right triangular prism is placed between the blade and the mounting bracket

Angled blade coating is performed using an Ossila slot-die coater (Product Code L2005A2-100-US) with several modifications. The slot-die shim is replaced by a blade (meniscus guide with 0.05mm thickness and 25mm coating width). A series of right triangular prisms with designated acute angles of 15°, 30°, and ±45°, are printed in PLA (polylactic acid) using a Bambu/Creality Ender 3D printer with through holes to allow the prisms to be mounted between the blade and the mounting bracket such that the blade is mounted at the designated angle relative to the mounting bracket (**Fig S4-2**). To produce a film, the substrate is set to move at a speed of 105µm/s (the slowest speed available on the instrument), with a gap of 50µm between the blade and the substrate. A 50µL droplet of nanocluster solution is dropped onto the glass substrate in front of the blade, such that the solution wets the blade but does not flow under the blade, and the instrument is initialized. As the substrate moves, the deposited nanocluster solution evaporates behind the blade, leaving behind a film. Then, the central uniform region of the film (identified by iridescence and a thickness of approximately 1µm) is selected for further measurements.

## S4-5 Optical Microscopy:

Optical micrographs were captured on an Olympus BX51 cross-polarized microscope in transmission mode with an Olympus U-TP530 quarter waveplate inserted. The camera was set to an exposure time of 500ms with brightness and contrast adjusted to maximize contrast while hue and saturation were set to their default values for true color. First, a dried film was used to find the focal plane of bands on the underside of the top plate, using the thickest portion at the end of the film as a starting point before moving out into the bulk and refining the focus. Samples were prepared in the canted U tape format at 15 mg/ml with a #0 glass cover slip as the top plate to improve resolution. It was then transferred to the sample stage where the position and focus were adjusted.

Open Broadcast Software (OBS) studio was used to screen capture the live camera feed and frames were selected from the resulting video.

## S4-6 Photography:

Photography of drying films, blade coating, contact angles, and capillary rise were performed with a Canon EOS Rebel T5 using an EFS 18-55mm Macro Lense (0.25M/0.8ft) with manual focus, no flash or stabilization, and 18M image quality.

## S4-7 Mueller Matrix Polarimetry:

Mueller Matrix Polarimetry (MMP) maps and spectra were taken at the Diamond Light Source Ltd beamline B23 (Beamtime reference: SM42008-1).[4,5] This technique allows measurement of the full Mueller matrix of our samples, which describes how incident light described by a stokes vector will be modulated in both polarization and intensity. The wavelength is selected with a double grating subtractive monochromator. Polarization of incoming and outgoing light is modulated with 4 rotating photoelastic modulators (PEMs), two before and two after the sample.[6] An incident beam size of 50 µm x 50 µm is used to probe local optical properties, and raster scanning with a motorized

## S4-8 Analytical inversion of Mueller Matrix:

In previous work[3], the analytical inversion[7] was identified as the most appropriate method of converting Mueller Matrices to the 6 fundamental polarization effects (LD, LD`, LB, LB`, CD, and CB) for this material system. In short, nanocluster films contain both linear and chiral anisotropic absorption and retardation, meaning they lack typical symmetries necessary for the “independent” method, and differential Mueller matrix method.[8,9]

The analytical inversion uses Jones formalism to convert the Mueller matrix to the 6 fundamental polarization effects. This method only requires moderate depolarization, indicated by a depolarization index (DI) $0.5<DI<1$, and a homogeneous sample.

During and after processing the measured Mueller Matrix to the 6 polarization effects, there are several cases where the order ($n$) of the analytical inversion changed. This is because materials that have increasing polarization properties can have the same Mueller-Jones matrix.[10] Experimentally, this is typical in samples that have large linear birefringence. If the birefringence is in the range $0 \leq \sqrt{LB^2 + LB`^2 + CB^2} \leq \pi$, $n$ can be set to 0. If the birefringence exceeds this range, the value of $n$ must progress in the order $[0, -1, 1, -2, 2, \ldots]$.[10] This is needed simply because $\pm\pi$ phase shifts are indistinguishable from each other as well as from $\pm 3\pi$, and so on. Thus, in regions where the birefringence exceeded the range above, the order of the analytic inversion was set to $n = -1$ (**Fig. S4-3**).

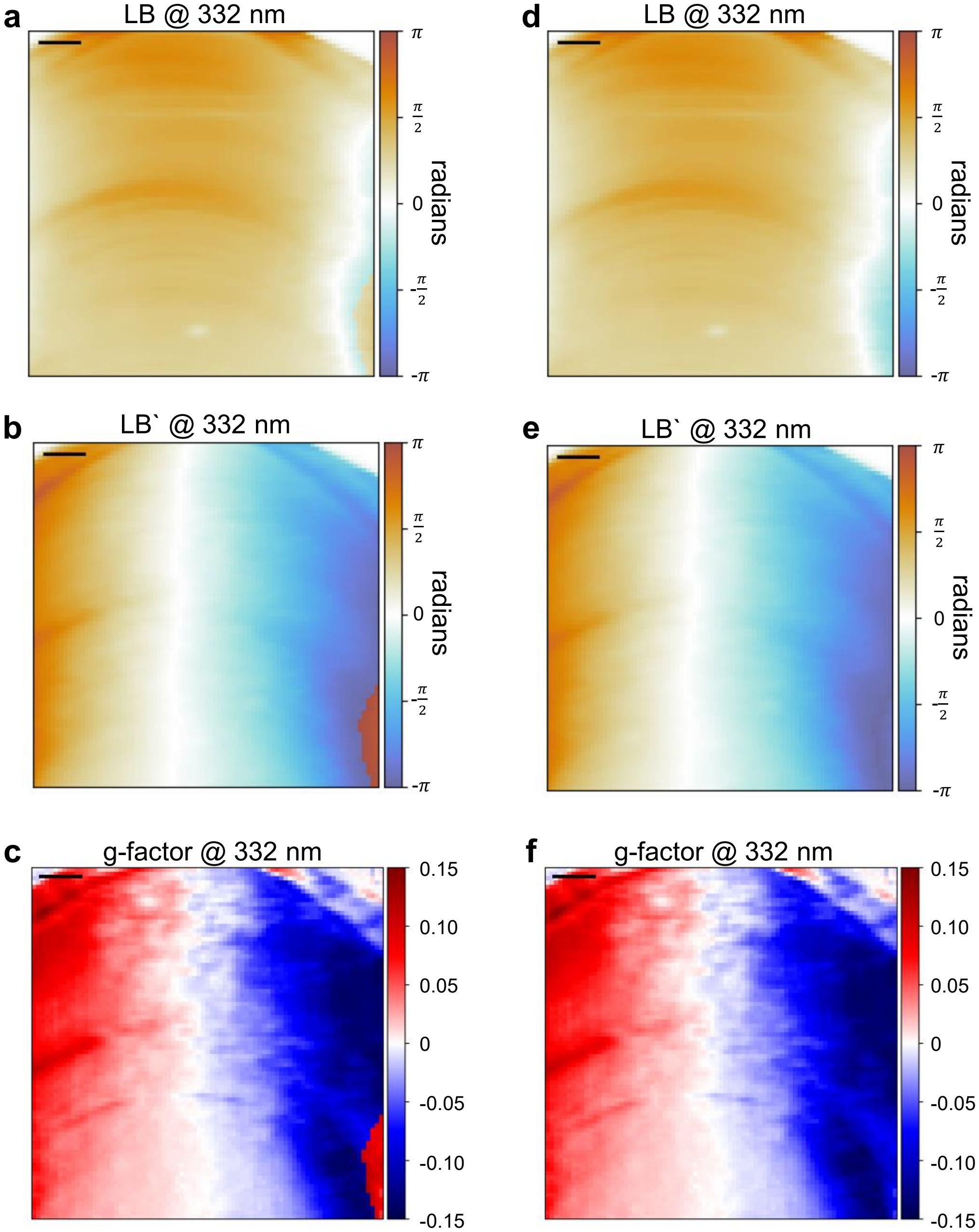

**Figure 4-3:** Left (a-c): analytical inversion order is 0 everywhere; right(d-f): analytical inversion is -1 in regions where birefringence is large. When the birefringence exceeds $\pm\pi$, the phase information is lost. That is, a $+\pi$ phase delay is indistinguishable from a $-\pi$ phase delay. In regions where the birefringence exceeds the range $\mathbf{0} \leq \sqrt{\boldsymbol{LB}^2 + \boldsymbol{LB}`^2 + \boldsymbol{CB}^2} \leq \boldsymbol{\pi}$, the order of the analytical inversion, n=-1, whereas it is 0 everywhere else. Scalebars are 500 μm.

## S4-9 Circular Dichroism and g-factor Slopes for Droplet Films:

Circular Dichroism (CD) Spectra were measured on a JASCO J-1500 CD spectrometer with a data pitch of 0.5 nm, a measurement range of 350-300nm, a digital integration time (D.I.T) of 2 seconds, a scanning speed of 200 nm/min, a bandwidth of 1 nm, and a CD scale of 10000 mdeg/1.0 dOD. The CD, linear dichroism (LD), absorbance (A), and high tension (HT) voltage were all collected. If the HT exceeded ~700 V in regions of interest, the spectrum was discarded. A 2 mm aperture was used to select the region of measurement. Smaller apertures were found to develop unreliable measurements. A background spectrum was always collected using the same aperture and an uncoated portion of the substrate the films were deposited on.

Measurements were taken using a previously reported 4-scan method to remove linear anisotropies and inhomogeneities of the instrument.[11] In brief, four spectra are measured with a 0° and 90° azimuthal rotation measured through both the front and back of the film. The resulting spectra are averaged to provide the true CD free of LDLB interactions and artifacts from residual static birefringence in the photo elastic modulator.

CD is taken as the difference in absorption of left minus right circularly polarize light:

$$CD = A_L - A_R \ (mdeg) \tag{S4.1}$$

The g-factor is computed from the CD value and absorbance spectra using the typical convention[12]

$$g = \frac{CD}{32980 \ mdeg*A} \tag{S4.2}$$

To measure g-factor slope 3 regions are measured across the front of the film as shown in (**Fig. S4-4**). The first position is measured in the center front of the drying front, at it’s initial drying position, set into the film just enough for the full area of the aperture to be placed on the film. The two side points are measured by inspecting the visible refraction of the film and following the curvature of the bands towards the edge of the film until the aperture reaches the edge of the film. Again, the aperture is set in from the drying front enough for the full area of the aperture to be on the film. For all points the CD, abs, and HT are inspected to assure expected line-shape of the CD, no isomerization of the clusters, and reliable measures (ex spectra in **Fig. S4-4)**. The g-factors are then calculated, and the high energy (low wavelength) peak value is extracted. These peak values are plotted as -1, 0, and 1 positions for the left, center, and right respectively, and the slope taken for plotting in **figure 3E,F**. As the droplet volume was adjusted for a consistent film size, this leads to comparable slopes. All films in **Figure 3E** were made at 25 mg/ml. Films in **figure 3F** were made at 25 mg/ml and 15 mg/ml.

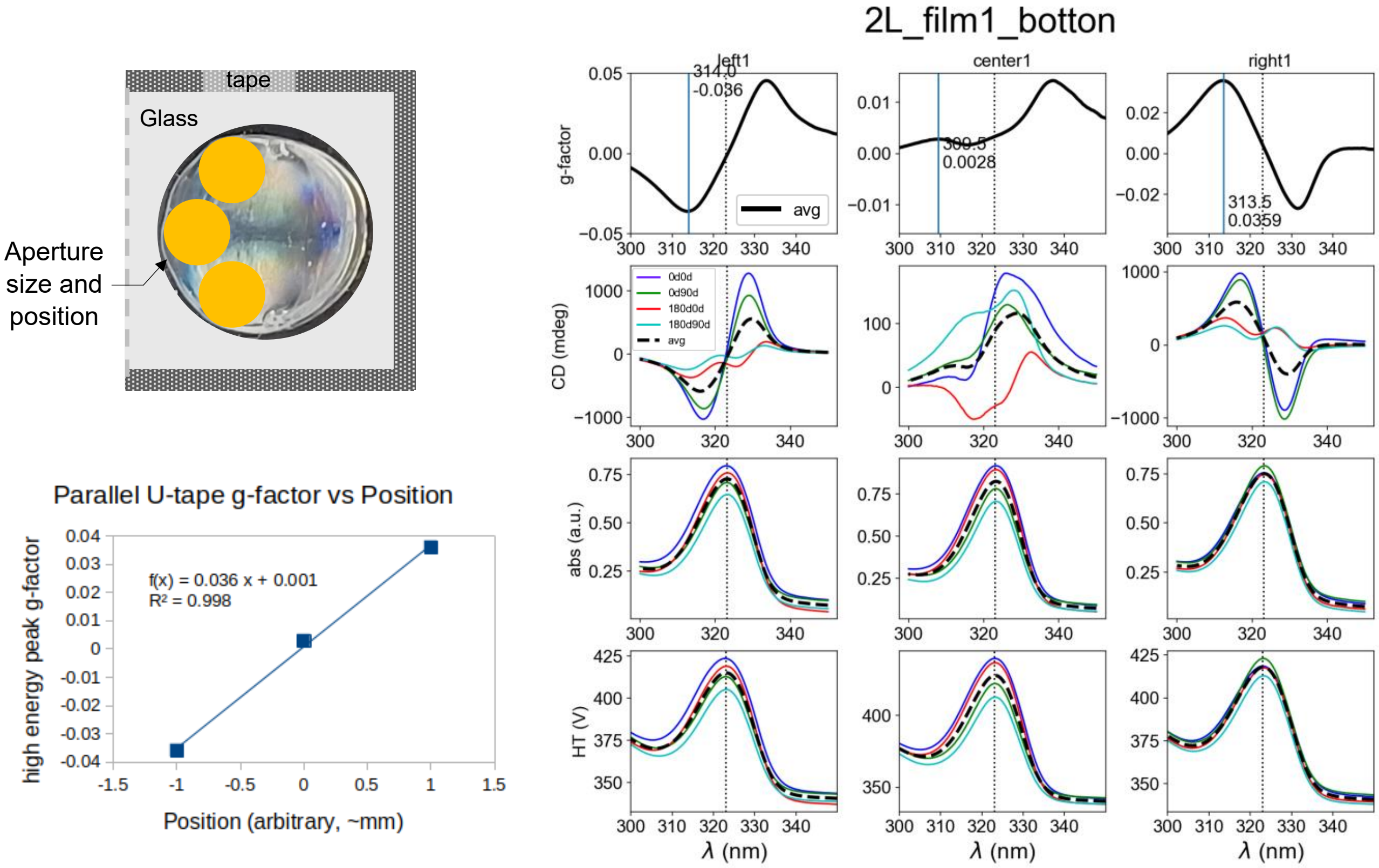

**Figure S4-4:** (Top Left) schematic of positions measured for CD spectra along with aperture size to scale. (Right) example set of spectra coming from film measurement, with the wavelength of peak abs marked by a dashed vertical line, and the position of the maximum g-factor chosen with a solid vertical line and labeled with both position and magnitude. (Bottom Left) example of how peak g-factor values are plotted and fit with a line to extract g-factor slope.

# Supplemental Text

## S4-10 Estimation of Capillary Number:

Capillary number may be calculated by:

$$Ca = \frac{\mu * V}{\sigma} \qquad (S4.3)$$

Where $\mu$ is the viscosity of the fluid, $V$ is the wetting line velocity, and $\sigma$ is the surface tensions.[13,14]

Viscosity was measured on a TA instruments Discover Hybrid Rheometer 3 (DHR3), between 20 mm aluminum Peltier plates with a gap height of 300 μm at a constant rotation rate of 1 rad/s (**Fig. S4-5**). The resulting viscosity begins at a value of approximately 0.12 Pa*s, with a slow decrease overtime believed to be due to solvent evaporation, reducing the area of the Peltier plates wetted by the solution.

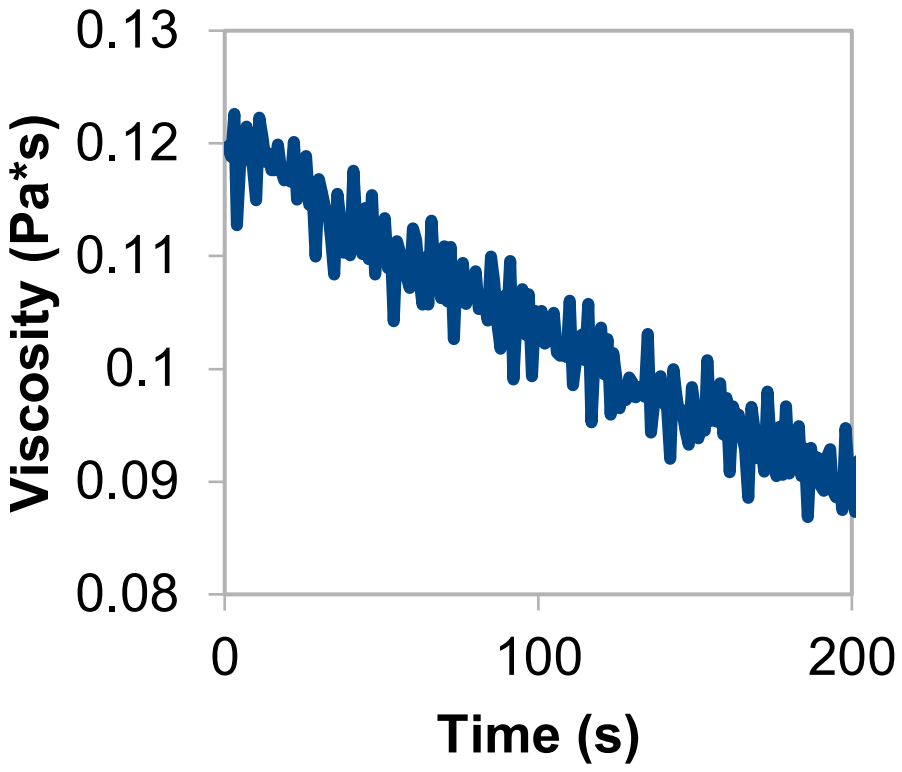

**Figure S4-5:** Viscosity measurement from parallel plate rheometer

Wetting line velocity is measured with cross polarized microscopy (**Fig. 4-6, S4-8**). A time series of images is extracted from a video of drying film. The position of the meniscus is then extracted using ImageJ. For consistency of measurements, the image is first color threshold adjusted to form a black and white image with a clear cut off between the meniscus region and bulk fluid region (brightness left to default values, 144 and 255 pass filter, and hue selected for the two blue peaks, 165-185 pass filter) and then run through the edge finding process. A line is then marked parallel to the line deepest in the solution (this line has the most consistent cut off in the color threshold adjustment), and its distance measured from the bottom left corner of the image normal to the marked line. The change in this distance divided by the time step across multiple images is then taken to be the wetting line velocity. This velocity is observed between 1.7-5.4 μm/s. A mean value of 3.5 μm/s is used for capillary number estimation.

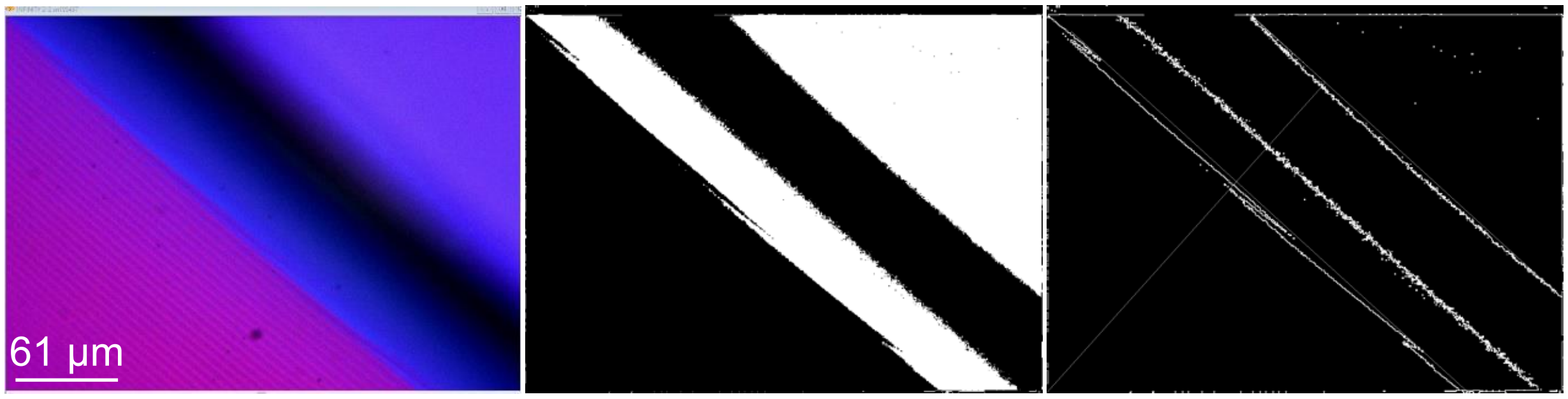

**Figure S4-6:** Contact Line Velocity for a canted U-Tape drying droplet (Left) Raw image extracted from cross polarized microscope video. (Middle) Color Threshold Adjusted image. (Right) Image post edge finding algorithm. Fine lines indicate the line marked for the meniscus position, and the line used to measure the meniscus position from the bottom left corner of the image.

Surface tension is estimated with Jurin’s Law:

$$h = \frac{2\sigma cos\theta}{\rho g r_0} \qquad (S4.4)$$

Here, $h$ is the height of liquid rise in a capillary tube, $\sigma$ is the surface tension, $\theta$ is the wetting angle, $\rho$ is the mass density of the solution, $g$ is gravitational acceleration, and $r_0$ is the tube radius. To measure the contact angle, a droplet of solution is placed on a glass slide and allowed to dry slightly to achieve recession of the contact line. A photo is then taken in profile and the angle between the glass slide and the droplet is measured in Image J (**Fig. 4-7**). To measure the capillary rise, a capillary is lowered into a solution of MSCs and allowed to equilibrate. A photo is then taken in profile and the distance from the solution meniscus in the larger vial to the meniscus in the capillary tube measured in image J (**Fig. 4-7**). The mass density was measured by dropping 1 mL of solution onto a scale with a micropipette.

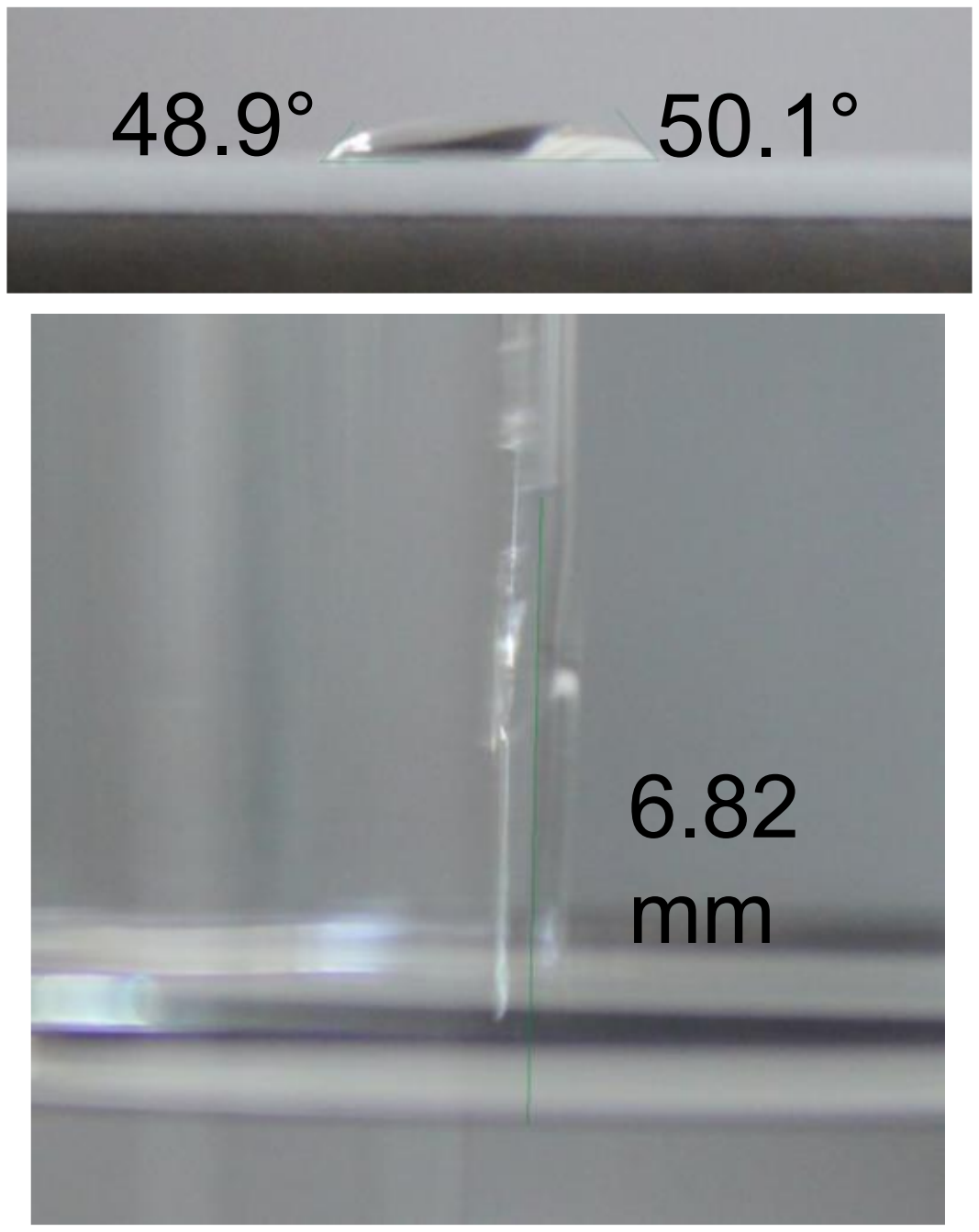

**Figure S4-7:** (Top) Side view image of a drying droplet without a top used to measure contact angles. (bottom Side view of a capillary tube inserted into a vial of solution to measure capillary rise.

| | |
| --- | --- |
| $\boldsymbol{Ca = Capillary\ Number}$ | $1.6 * 10^{-5}$ |
| $\boldsymbol{\mu} = \textbf{Viscosity}$ | $0.12\ Pa * s\ =\ 0.12\ kg/(m * s)$ |
| $\boldsymbol{V = Wetting\ Line\ Velocity}$ | 3.5 μm/s =$3.5 * 10^{-6} \frac{m}{s}$ |
| $\boldsymbol{\sigma = Surface\ Tension}$ | 26.6 dyn/cm =$0.0266 \frac{kg}{s^2}$ |
| $\boldsymbol{h = Capillary\ Rise}$ | $6.82\ mm = 6.82 * 10^{-3} m$ |
| $\boldsymbol{\theta = Contact\ angle}$ | $\sim 50°$ |
| $\boldsymbol{\rho = Mass\ Density\ of\ Solution}$ | $1276 \frac{mg}{mL} = 1.276 \frac{kg}{L}$ |
| $\boldsymbol{g = Gravitational\ Acceleration}$ | $9.81\ m/s^2$ |
| $\boldsymbol{r_0 = Capillary\ Tube\ Radius}$ | $0.4\ mm = 0.4 * 10^{-3}\ m$ |

**Table S4-1:** Table of measured, known, and calculated values for estimating the Capillary Number

All values for equations **S4.3**, and **S4.4** are listed in **Table S4-1**. The surface tension is calculated from equation 4.3 to be 26.6 dyn/cm, very close to that of chloroform, the solvent. The Capillary number is then calculated to be $1.6 * 10^{-5}$. This value is sufficiently small to justify our assumption.

## S4-11 Particle Velocity near the Meniscus:

To aid in the derivation of the band angle from Jeffrey’s equation in the droplet case, particle velocities as they approach the contact line are measured. A section of in-situ cross polarized microscopy video from a canted U shape tape film, in which a series of particles (unknown contaminants) appear out of solution and deposit in the film is selected for further analysis. Each frame within this video section is extracted to form a time series of images. Particle positions, $p_x$ and $p_y$, within the video frame (lab frame of reference) are tracked across the time series. From the time series, the distance, $\Delta p$, moved between frames may be extracted as

$$\Delta p = \sqrt{(p_{x;t_n} - p_{x;t_{n-1}})^2 + (p_{y;t_n} - p_{y;t_{n-1}})^2} \tag{S4.4}$$

Where a subscript $t_n$ indicates the current time frame, and $t_{n-1}$ the previous time frame. The velocity at $t_{n-1} + \Delta t/2$ may then be taken as

$$v = \frac{\Delta p}{\Delta t} \tag{S4.5}$$

The results of this analysis represent the in-plane velocity of the solids moving approximately normal to the contact line on the underside of the top glass slide immediately prior to deposition (**Fig. S4-8**). The particles first accelerate out of the bulk solution (in which flow moves away from the contact line) towards the contact line and then begin to decelerate after covering a little over half the distance towards the contact line until they come to rest at deposition. It is interesting to note that the deceleration begins shortly before the point where bands begin to appear in the video. In the context of Jeffrey’s equation, one could consider filaments being drawn from the bulk by accelerating flows by whichever end happens to approach it first, then pushed into alignment with the contact line by the decelerating flows shortly before deposition. The consistent skew angle is then likely attributed to the locally rotating meniscus caused by the drying behavior discussed in SI1 and section 2.2 of the main text.

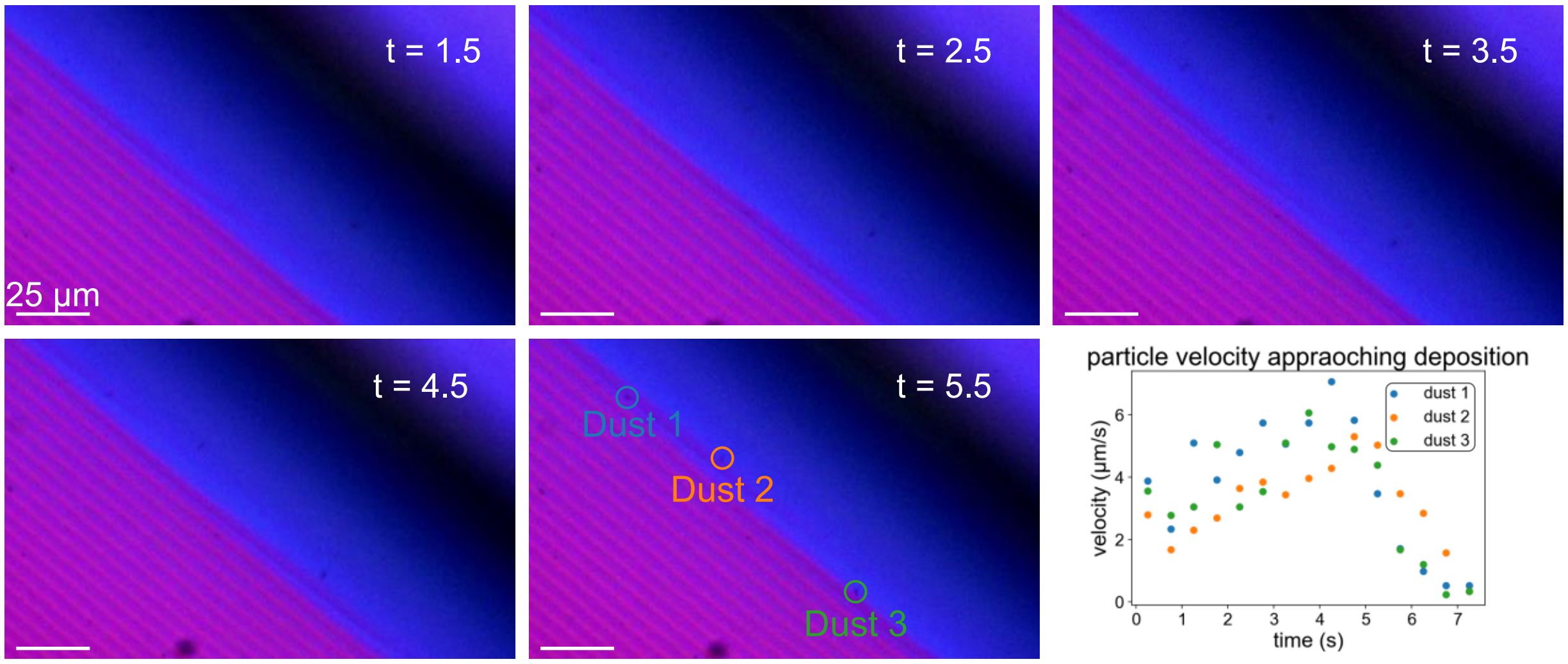

**Figure S4-8**: A time series of cross polarized microscopy video frames taken during the deposition of a canted U tape film. With the lab frame of reference velocity of 3 particles tracked during that time.

## S4-12 Estimation of Meniscus Depth and Reorientation Length:

According to Jeffrey’s equation, reorientation occurs under differential fluid flows. It is assumed that only the wedge flow contains differential flows in the xy plane, and that the bulk fluid contains approximately constant flows. As such, the band reorientation length used in simulations for Section 3, is assumed to be the depth of the meniscus, defined as the shortest distance in the xy plane from the contact line to the meniscus apex. This value may be measured experimentally with cross polarized microscopy. Again, a frame of a video is extracted and analyzed in Image J. The Brightness is again, left at the default values (144-255 pass filter), but the hue is now adjusted to select the lower blue peak and split the upper blue peak (160-180 pass filter). As the bulk fluid is a consistent color, and the meniscus causes diffraction of light, there is a transition in color at the meniscus apex. This color filtering allows the identification of this transition (**Fig. S4-9**). Using this method the meniscus depth is found to be approximately 100μm, or ½ the base gap height. This value is used as the length delay in the chirality predictions of section 3.

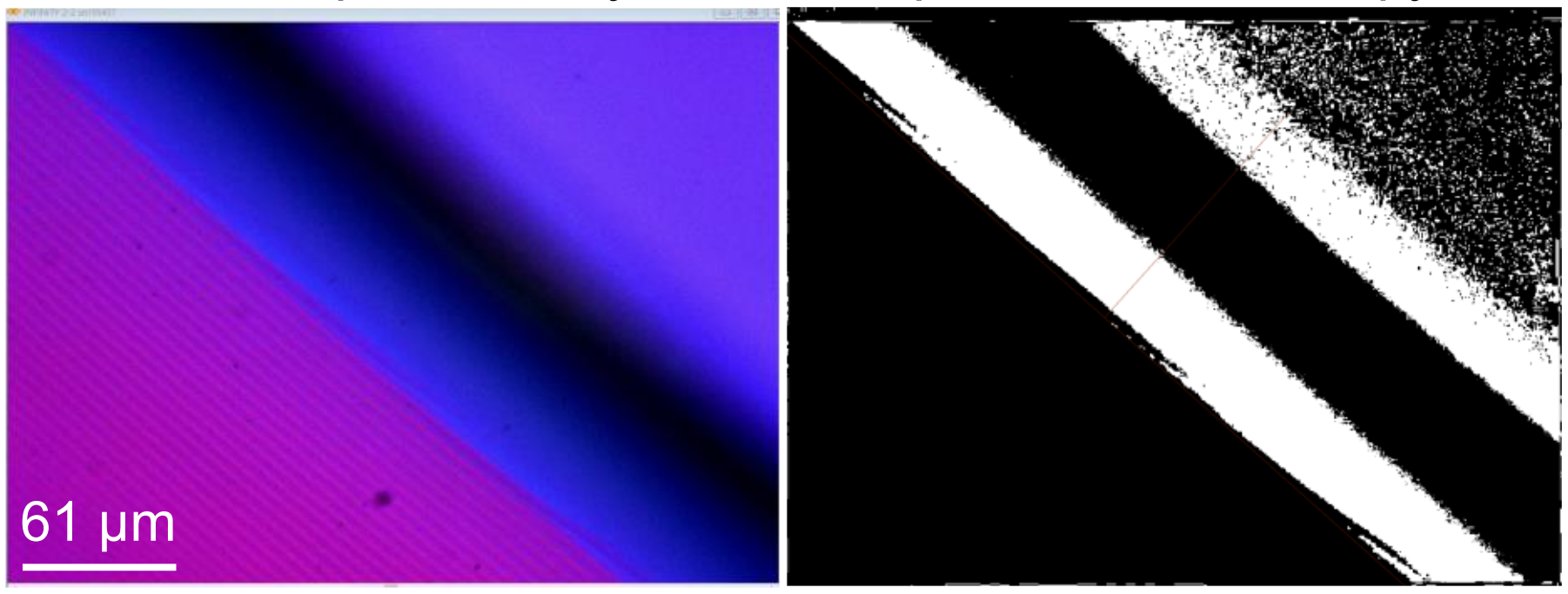

**Figure S4-9:** (Left) Raw image extracted from cross polarized microscope video. (Right), color threshold adjusted image for identification of meniscus depth with lines drawn where measurement is taken

## S4-13 Measurement of Skew Angle in Blade Coating:

Skew angle was measured as a difference between contact line orientation and band orientation. Contact line orientation was determined to be parallel to the blade orientation through photography. An image was taken of the drying front during a coating procedure. The image was then analyzed in ImageJ. A line was drawn along the edge of the blade and the contact line and their angles measured (**Fig. S4-10**). The angles were found to be the same within the accuracy of the lines drawn. Thus, the meniscus orientation was taken to be the blade angle for all measurements.

Band orientation was measured with cross polarized optical microscopy. A micrograph of each film was taken with a reference in the frame, either the edge of a substrate frame approximately perpendicular to the coating direction or a ruler approximately parallel to the coating direction. These micrographs were then analyzed in ImageJ. The angle of the reference was measured with a drawn line. The band angles were measured directly with a drawn line and, where image quality was sufficient, with a drawn line on an FFT (**Fig. S4-10**). The band angles were found to be the same within the accuracy of the lines drawn. Band angles were then calculated relative to a 0° blade (perpendicular the coating direction) using the reference angles.

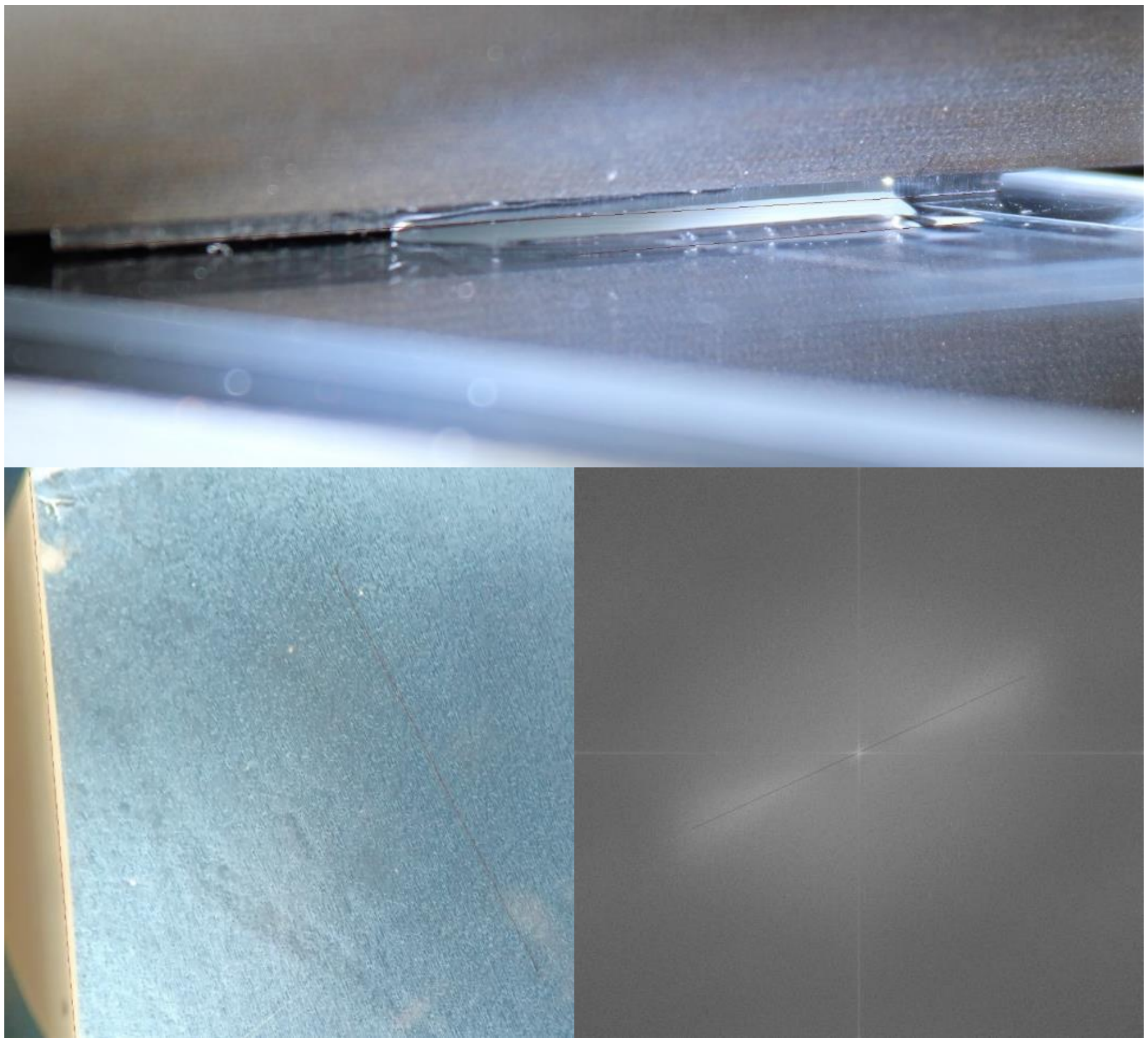

**Figure S4-10:** (Top) an image of a film being blade coated with lines marking the edge of the blade and the contact line used for measuring their angles. (Bottom Left) A micrograph of a film with the edge of a substrate frame as a reference angle. The marked lines are used for band angle measurements. (Bottom Right) An FFT taken from the micrograph to its left with a line marked for band angle measurement.

## S4-14 Analysis of Peak g-factor Values in Blade Coating:

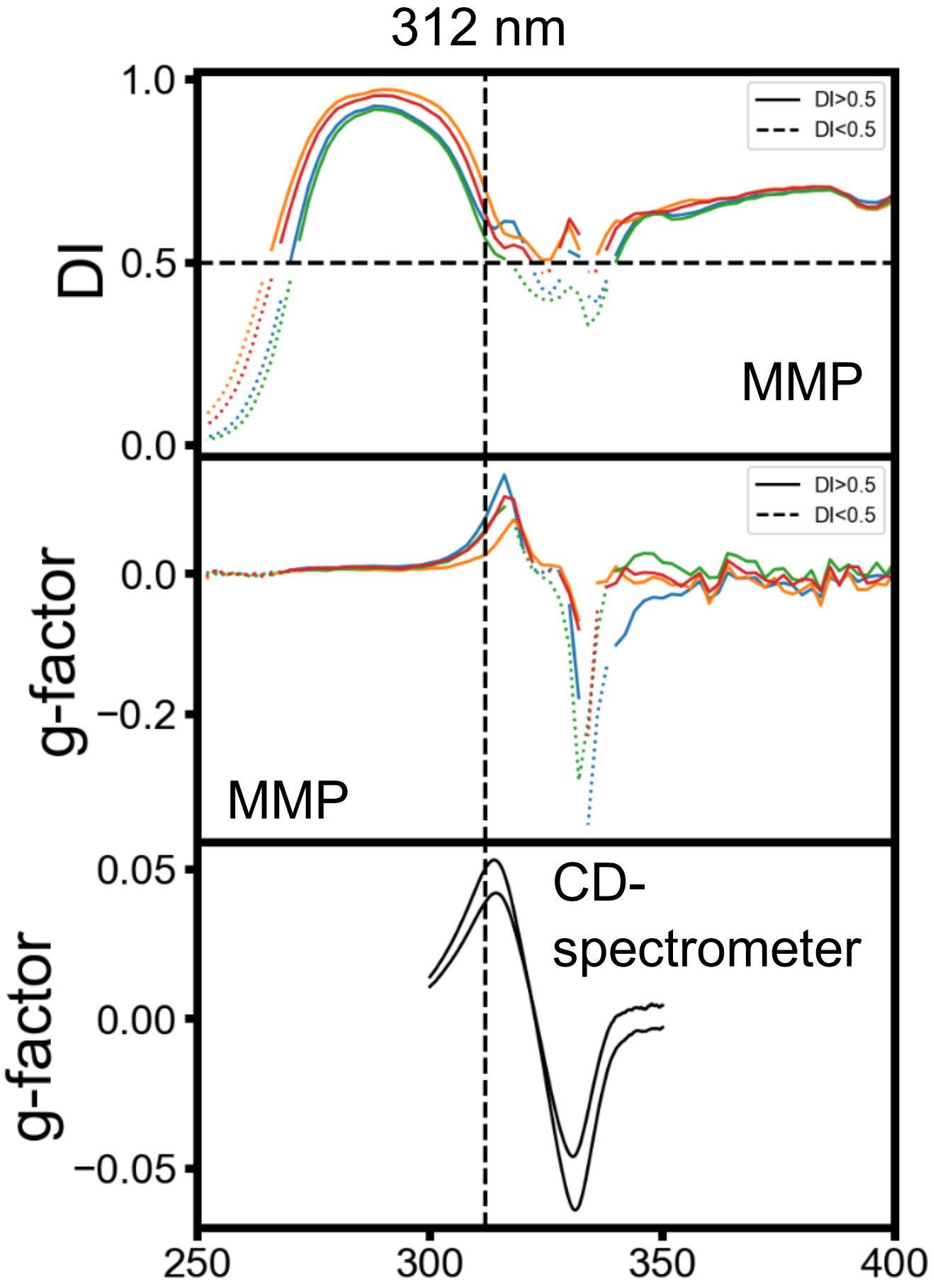

**Figure S4-11:** (Top) a plot of the depolarization index as a function of wavelength for a series of spectra measured on the most chiral blade coated film. The minimum useable depolarization of 0.5 is marked with a horizontal dashed line while the wavelength of the mapping is marked with a vertical dashed line. (Middle) a g-factor spectra calculated with the analytical inversion from the same measurements. (Bottom) g-factor spectra measured on the Jasco J-1500 displaying how peak positions appear at broader splitting.

In accordance with previous works,[3] optical properties were calculated from full Mueller matrices utilizing the utilizing the analytical inversion[7] due to the anisotropic nature of the films. In order to utilize the analytical inversion, samples must be at most moderately depolarizing, which is determined using the depolarization index (DI) of a measurement (DI = 1 is an ideal non-depolarizing matrix; DI = 0 is an ideal depolarizing matrix). Mueller matrices with $1 \geq DI \geq 5$ are considered moderately depolarizing and appropriate for the analytical inversion.

Due to the substrate constraints, many of our samples reached $DI < 5$ at wavelengths with the strongest optical properties. To produce reliable mappings, a wavelength off peak g-factor values was chosen, deflating the average value measured across those maps. To assess the true strength, spectra were measured and those with depolarizations above 0.5 at the peak chosen for further analysis. **Figure S4-11** (top) displays the DI spectra for a series of chosen measurements. The corresponding g-factor spectra are shown below (**Fig. S4-11** middle). The peak g-factor values, the wavelength of those values, the g-factor at the map measurement wavelength (312nm) and the ratio of the peak measured value and map value are displayed in **Table S4-2**. From this we find that the peak is typically 4-6 nm redder than the chosen wavelength for mapping, and that it is on average about twice as strong as the values measured at 312nm.

Notably, the peak positions displayed by MMP measurements processed with the analytical inversion are not reflected in CD spectra measured by CD-spectrometer, which appears close to the wavelength used for map measurements.

| | | | | |
|---|---|---|---|---|
| **Peak g-factor** | 0.1415 | 0.0775 | 0.0956 | 0.1103 |
| **Peak g-factor wavelength** | 316 | 318 | 316 | 316 |
| **g-factor @ 312 nm** | 0.0805 | 0.0269 | 0.0634 | 0.0603 |
| $\frac{g-factor_{312}}{g-factor_{peak}}$ | 0.5690 | 0.3470 | 0.6633 | 0.5467 |
| **average fraction of peak g-factor @312** | 0.5315 | | | |

**Table S4-2:** Values for the peak g-factor strength and wavelength extracted from the mmp spectra in Figure Sxx, compare with g-factor strength at the mapping wavelength.

## S4-15 Analysis of Uniformity in Blade Coating:

As from the main text, each blade coated film was mapped using an MMP. The pixels of these maps were taken to form a histogram and fit with a gaussian distribution. The standard distribution of these gaussians are plotted as a function of the blade angle, $\beta$. There is no clear trend in the standard deviations, suggesting that the error is caused by experimental imprecision rather than an innate to the mechanism at play.

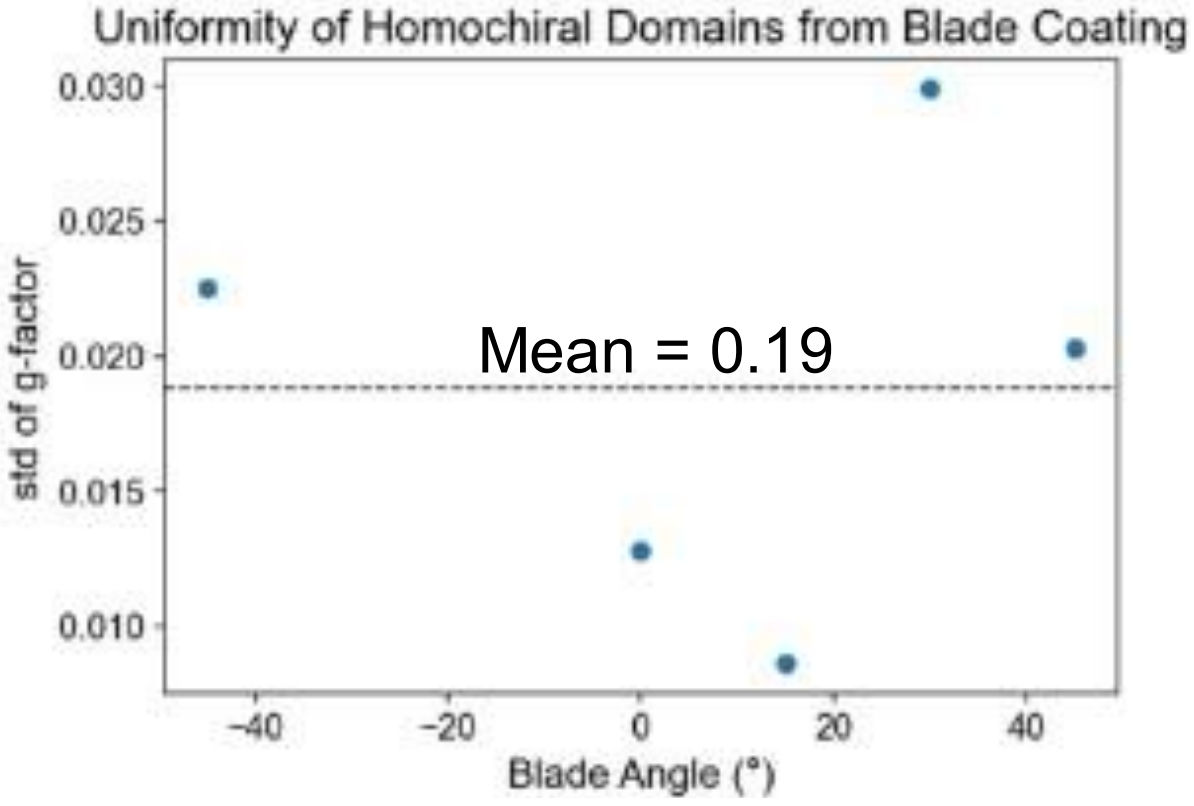

**Figure S4-12:** A plot of std of g-factor as a function of blade angle, with the mean std plotted as a horizontal dashed line.

| | |
|---|---|
| **Peak mean g-factor** | -0.057 |
| **Mean std of g-factor** | 0.019 |
| **Mean std of g-factor as a percent of peak mean g-factor** | 33% |

**Table S4-3:** A table displaying the mean std of g-factor for all measured blade coated maps, as well as the mean std as a percentage of the peak mean g-factor measured

## S4-16 Linear Optical Properties in Blade Coating:

Linear Dichroism (LD) is the difference in absorbance for vertically and horizontally polarized light, $LD = A_y - A_x$, and LD’ the differential absorbance for linearly polarized light oriented $\pm 45°$ from vertical, $LD' = A_{45°} - A_{-45°}$.[15] A positive value of LD indicates more absorbance of vertically polarized light, and a negative value indicates more absorbance of horizontally polarized light.

Linear Birefringence (LB) is the difference in refractive index for vertically and horizontally polarized light, $LB = n_y - n_x$, and LB’ the difference in refractive index for linearly polarized light oriented $\pm 45°$ from vertical, $LB' = n_{45°} - n_{-45°}$.[15] A positive value of LB indicates a higher refractive index for the vertically polarized light, and a negative value indicates a higher refractive index for the horizontally polarized light. The LB of a material is then related to the LD by the through the Kramers-Kronig relations.[16]

(Note that the convention for LD/LB may be chosen as $x - y$, and similarly LD’/LB’ may be $(-45°) - 45°$. The convention chosen here is based on the convention used at the Diamond B23 beamline at the time of the Blade Coating measurements)

These properties arises in semiconductors when there are oriented transition dipole moments (TDM), causing the chromophores to interact more strongly with light which has it’s electric field aligned with these dipoles.[16] While spherical quantum dots tend to display isotropic transition dipoles with no defined orientation, anisotropically structured nanocrystals such as nanoplatelets and nanowires tend to have oriented TDMs.[17–22] The CdS nanoclusters in this study are non-spherical[23], and previous calculations indicated that they have an oriented permanent dipole[2], thus it is expected that they also have an oriented TDM. Previous work has shown that in droplet assembled films, these TDMs are on average aligned with the deposited bands, and thus hexagonally packed fibers.[3]

As a result of these relationships, the average TDM orientation and Birefringent fast/slow axis orientations may be calculated from the LD/LD’, and LB/LB’ measurements.[15,24] This is done using the polar expressions for LD and LB

$$|LD| = \sqrt{LD^2 + LD'^2} \tag{S4.6}$$

$$\theta_{LD} = \frac{1}{2} \tan^{-1} \left( \frac{LD'}{LD} \right) \tag{S4.7}$$

$$|LB| = \sqrt{LB^2 + LB'^2} \tag{S4.8}$$

$$\theta_{LB} = \frac{1}{2} \tan^{-1} \left( \frac{LB'}{LB} \right) \tag{S4.9}$$

Derived from the expressions relating the LD/LD’ and LB/LB’ to their maximum values[15]

$$LD = LD_{max} \cos(2\theta) \tag{S4.10}$$

$$LD' = LD_{max}\sin(2\theta) \qquad (S4.11)$$

$$LB = LB_{max}\cos(2\theta) \qquad (S4.12)$$

$$LB' = LB_{max}\sin(2\theta) \qquad (S4.13)$$

For visualization the 101x71 pixel (10mm x7mm) maps sub sampled to 13x9 pixels.

We find that the TDMs of the clusters are aligned on average with the bands of the blade coated films (**Fig. S4-13**), just as they were in the droplet films. An image of the region mapped taken on a cross polarized microscope is super imposed under the TDM and Birefringent orientation plots displaying close alignment with the bands. As the bands are difficult to see in (**Fig. S4-13**), a 4x magnification image is displayed in (**Fig. S4-14**).

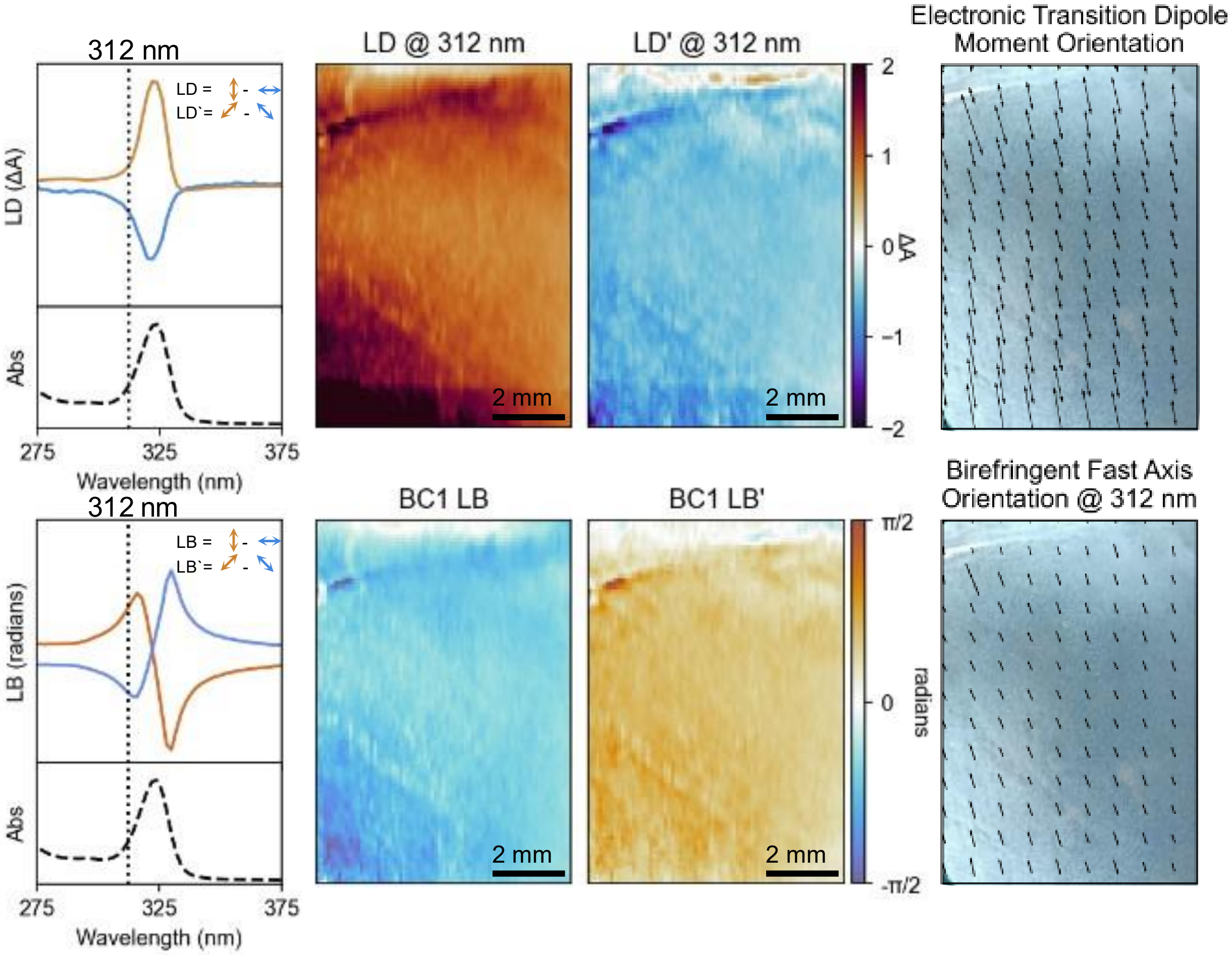

**Figure S4-13:** (**Left**) Example spectra displaying LD/LD’ and LB/LB’ with absorbance displayed below and the wavelength used in mapping marked by a vertically dashed line. In-sets display the definitions of LD/LD’ and LB/LB’ in schematic form. Note that convention defines LB as positive for alignment with the slow axis. As LB is bisignate the Slow and fast axis will flip depending on which side of the TDM energy is measured. To display alignment with the bands, the Birefringent fast axis (90° from the slow axis) is plotted. (**Top middle 2**) LD and LD’ mapping of a blade coated film with the blade set to an angle of $\boldsymbol{\beta = 45°}$ collected at a wavelength of $\boldsymbol{\lambda = 312\ nm}$. (**Top Right**) TDM orientation map calculated from LD and LD’ maps super imposed on a cross polarized microscope image taken in ~ the same region. The orientation of the arrows indicates the orientation of the TDMs, while the length indicates the degree of alignment with longer arrows indicating stronger LD/LD’ and thus stronger alignment of the TDMs. **(bottom middle 2**) LB and LB’ mapping of a blade coated film with the blade set to an angle of $\boldsymbol{\beta = 45°}$ collected at a wavelength of $\boldsymbol{\lambda = 312\ nm}$. (**Bottom Right**) TDM orientation map calculated from LD and LD’ maps super imposed on a cross polarized microscope image taken in ~ the same region. The orientation of the arrows indicates the orientation of the Fast axis, while the strength of the Birefringence. Note that convention defines LB as positive for alignment with the slow axis. As LB is bisignate the slow and fast axis will flip depending on which side of the TDM energy is measured. To display alignment with the bands, the Birefringent fast axis (90° from the slow axis) is plotted.

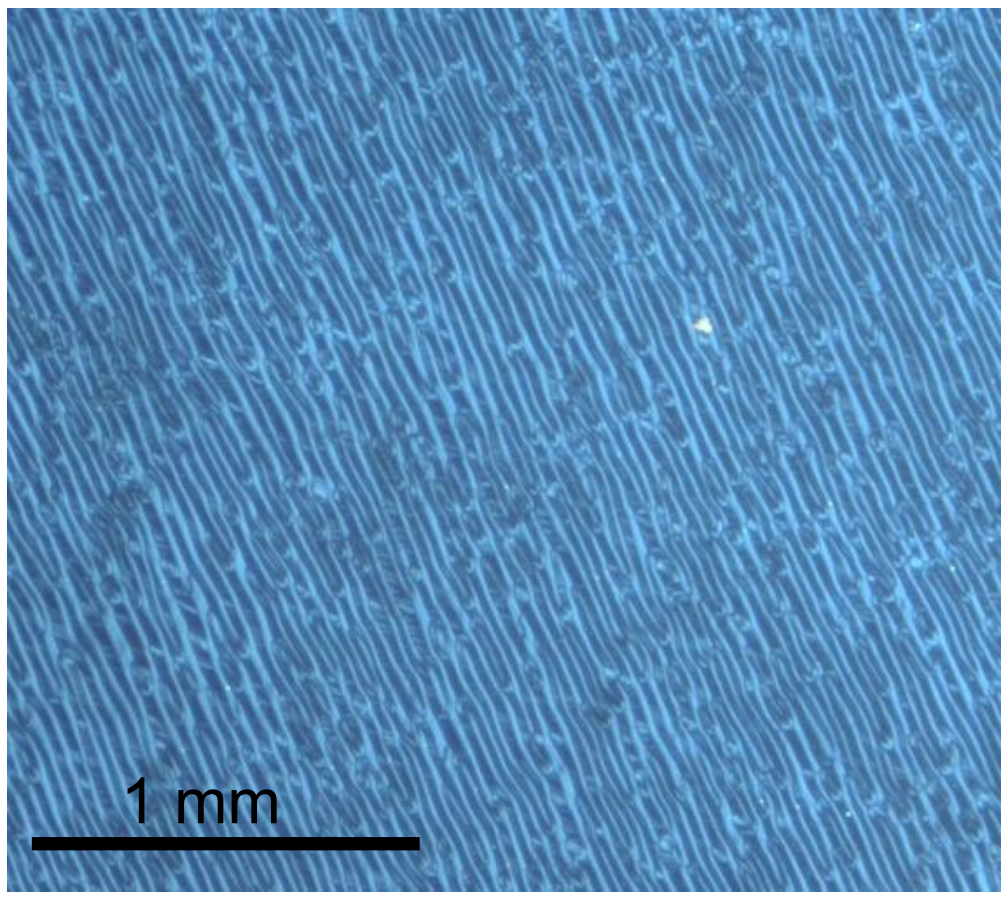

**Figure S4-14:** Cross polarized microscope image taken within the region of optical property mapping in figure S4-13.

# S4-17 Reproduction of Drying Dynamics for Cases 1-5 (Fig. 2 D-G + Case 5) without False Coloring:

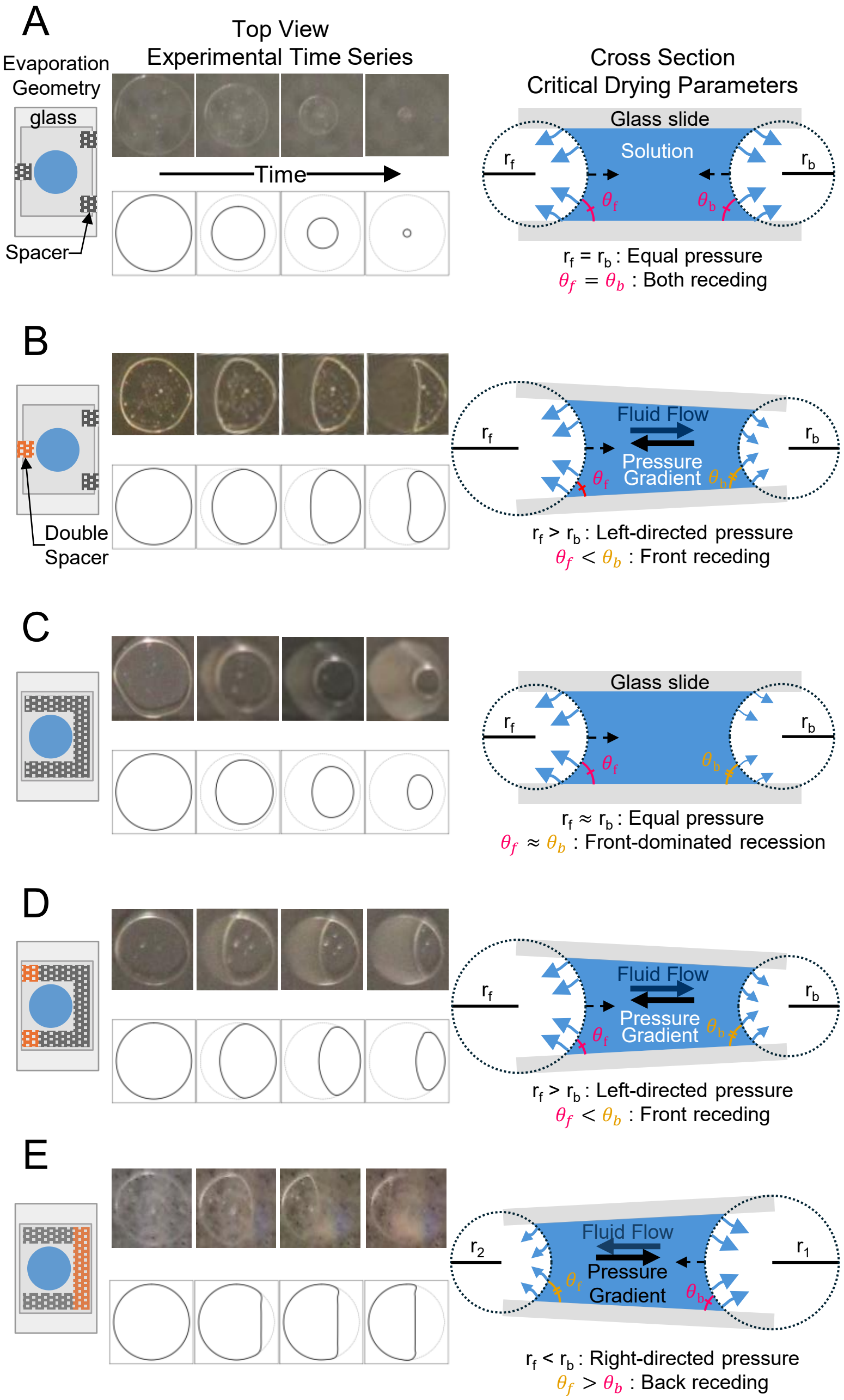

**FIGURE S4-15:** Comparisons between predicted and observed drying of droplets in five configurations: (**A**) Parallel glass slides and free evaporation; (**B**) Canted glass slides and free evaporation; (**C**) Parallel glass slides with evaporation restricted on three sides; (**D**) Canted glass slides with evaporation restricted on three sides. Each configuration is displayed in three parts; (**E**) Back Canted glass slides with evaporation restriction on three sides. (left) a schematic of the spacers/evaporation barriers around a droplet displaying grey for spacers of the same height and orange for taller spacers. (middle) A time series of a droplet drying in the given configuration, with experimental photos (middle top), and simulated droplet shapes (middle bottom). (right) A cross-sectional schematic of the droplet during steady state drying, indicating the radii of curvature for the meniscus on opposite sides, which dictates pressure gradients and fluid flow, and contact angle, which dictates the motion on each side (dashed arrow). The relationship between the steady state meniscus curvature and contact angles is dictated by the difference in local heights and evaporation.